\documentclass[11pt,a4paper]{article}
\usepackage[margin=28mm]{geometry}
\ifdefined\pdftexversion
  \usepackage[T1]{fontenc}
\fi
\usepackage{amsmath,amsthm,amssymb}
\usepackage[hidelinks]{hyperref}
\hypersetup{pdfauthor={Xukun Wang and Hu Tan},pdftitle={The Arithmetic of Nontermination in Linear Constraint Loops},bookmarksnumbered=true}
\newcommand{\Q}{\mathbb{Q}}
\newcommand{\Z}{\mathbb{Z}}
\newcommand{\R}{\mathbb{R}}
\newcommand{\N}{\mathbb{N}}
\newcommand{\C}{\mathbb{C}}
\newcommand{\NT}{\mathrm{NT}}
\newcommand{\NP}{\mathrm{NP}}
\newcommand{\coNP}{\mathrm{coNP}}
\newcommand{\poly}{\operatorname{poly}}
\newcommand{\one}{\mathbf{1}}
\newcommand{\levels}{\mathcal{M}}
\DeclareMathOperator{\supp}{supp}
\DeclareMathOperator{\im}{im}
\newtheorem{theorem}{Theorem}
\newtheorem{proposition}[theorem]{Proposition}
\newtheorem{corollary}[theorem]{Corollary}
\newtheorem{lemma}[theorem]{Lemma}
\numberwithin{equation}{section}
\title{The Arithmetic of Nontermination in Linear Constraint Loops}
\author{%
  Xukun Wang\\
  \small School of Mathematical Sciences,\\
  \small Soochow University,\\
  \small Suzhou 215006, China\\
  \small\href{mailto:xukunwang@suda.edu.cn}{\texttt{xukunwang@suda.edu.cn}}
  \and
  Hu Tan\\
  \small Academy of Mathematics and Systems Science,\\
  \small Chinese Academy of Sciences,\\
  \small Beijing 100190, China\\
  \small\href{mailto:tanhu2020@amss.ac.cn}{\texttt{tanhu2020@amss.ac.cn}}%
}
\date{}
\begin{document}
\maketitle
\begin{abstract}
We prove that rational nontermination is in NP for loops defined by a single rational system $Ax+Bx'\ge h$ with a free initial state, in arbitrary dimension $d$. A short certificate yields an infinite rational execution even when none satisfies an eventual linear recurrence over $\Q$.

Call a positive integer $m$ admissible if some infinite execution stays on $m^{-1}\Z^d$. Deciding whether any such $m$ exists is in NP, as is nontermination over the reals. Testing a prescribed $m$ is EXPSPACE-hard even when every larger denominator admits a constant execution.

From integer matrices $A,B$ alone we compute $M$ and $B_0$. For each integral $h$, if the denominator spectrum is nonempty, it contains $M$ and has computable gcd $g$. For $m\ge B_0$, admissibility is then equivalent to $g\mid m$. The integer thresholds $h$ admitting infinite integer executions form a semilinear set if $d\le3$ or the row spaces of $A,B$ intersect in dimension at most two. Decidability of integer nontermination remains open.
\end{abstract}
{\footnotesize\tableofcontents\par}
\clearpage
\section{Introduction}
For any fixed number of steps, a linear constraint loop with rational data admits a real path if and only if it admits a rational one: the constraints on the path define a rational polyhedron. For infinite executions this equivalence fails, even in two variables (see~\eqref{eq:strip} with $c=0$). How, then, can we certify the existence of an infinite rational execution? We give polynomial-size certificates in arbitrary dimension.

A loop is given by a single closed rational transition polyhedron
\[
  P_h=\{(x,x')\in\R^{2d}: Ax+Bx'\ge h\}.
\]
Here $A,B\in\Q^{q\times d}$ and $h\in\Q^q$. For a state domain $D\subseteq\R$ we write $\NT_D(P_h)$ if there is a sequence $x_0,x_1,\ldots$ in $D^d$ with $(x_n,x_{n+1})\in P_h$ for every $n\ge0$. Both the initial state and the choice among possible successors are free. The matrices and right-hand side are given explicitly in binary, and the dimension is part of the input.

Ben-Amram, Genaim, Ouaknine and Worrell ask whether termination of such loops is decidable over $\R$, $\Q$ and $\Z$~\cite[Sect.~3.2, Open Problem~2]{survey}. We use their convention of weak inequalities~\cite[Remark~2.1]{survey}. For deterministic affine updates, Braverman proved decidability over the rationals~\cite[Theorem~1]{braverman}. For nondeterministic loops over the reals, Karimov, Ouaknine and Worrell proved decidability in arbitrary dimension and obtained witnesses built from exponential terms with polynomial coefficients~\cite[Theorem~1]{kow}.

The real witnesses need not take rational values. Nor can we simply require a rational recurrence. For a deterministic affine update, adjoining a constant coordinate and applying Cayley--Hamilton gives a linear recurrence for each coordinate. With a choice of successors, a loop can admit an infinite integer execution even though no infinite rational execution satisfies an eventual linear recurrence with constant rational coefficients (Section~\ref{sec:rational}).

\paragraph{Short certificates.}
Every finite rational path has a common denominator. Must one denominator suffice for an entire infinite execution? The loop $x\ge1$, $2x'=3x$ has the rational execution $x_n=(3/2)^n$, but a common denominator $m$ for any infinite execution would make $mx_0$ a positive integer divisible by $2^n$ for every $n$. By contrast, $2(x'-x)=1$ admits exactly the even denominators: the increment $1/2$ must lie on the grid, and starting at zero then suffices.

Call $m\in\Z_{>0}$ \emph{admissible} if $\NT_{m^{-1}\Z}(P_h)$ holds. The set of all such $m$ is the \emph{denominator spectrum} $\levels(P_h)$. Deciding whether it is nonempty is in $\NP$; testing membership is $\mathrm{EXPSPACE}$-hard.

\begin{theorem}\label{thm:endpoints}
Each of the following problems is in $\NP$: $\NT_{\R}(P_h)$, $\NT_{\Q}(P_h)$ and nonemptiness of $\levels(P_h)$. In each case an accepting certificate effectively generates a single infinite execution. In the third case it also yields an admissible denominator. For the rational problem, at time $n$ the numerators and denominators of the generated states have $O(n+1)$ bits for each fixed accepted instance.
\end{theorem}

For real states we bound the bit length of an exponential-polynomial witness (Section~\ref{sec:real}). For rational states, rounding each state separately could break an exact equation. We solve the equations first, separating an autonomous linear orbit from a sequence of free inputs. One input may affect several inequalities at different times. The certificate checks that the same inputs can cancel all terms that grow too fast in any of these inequalities. We choose a rational initial state for the autonomous orbit and round only the free inputs (Section~\ref{sec:rational}).

The certificate for a common denominator need not specify one. For the homogeneous equations alone in a chosen branch, we compute in polynomial bit time the lattice of integer starts admitting infinite integer continuations. In lattice coordinates we certify a rational execution with enough slack for rounding after scaling (Section~\ref{sec:grids}). The polynomial time bound applies to verification; recovery of the initial state and denominator is a separate construction.

\paragraph{One denominator for all right-hand sides.}
Fix integer matrices $A,B$ and vary the integer vector $h$. Multiplying every state by $m$ gives a bijection between executions on $m^{-1}\Z^d$ at threshold $h$ and integer executions at threshold $mh$. Thus the spectrum records which positive integer multiples of $h$ are feasible integer thresholds. Can we choose a denominator before we know $h$?

\begin{theorem}\label{thm:grids}
From $A,B$ one can compute positive integers $M$ and $B_0$ such that for every integral $h$,
\[
 \levels(P_h)\ne\varnothing\quad\Longleftrightarrow\quad M\in\levels(P_h).
\]
For each nonempty spectrum one can compute $g=\gcd\levels(P_h)$. For every $m\ge B_0$, the denominator $m$ is admissible if and only if $g\mid m$, and in this case an execution on the requested grid can be generated effectively.
\end{theorem}

Adding integer executions adds their thresholds. This explains why each nonempty spectrum contains all sufficiently large multiples of its gcd, but gives neither an algorithm for the gcd nor a uniform threshold. Section~\ref{sec:spectrum} obtains both by decomposing the threshold space into polyhedral regions and computing the lattice of differences of feasible thresholds face by face.

The full set of feasible integer thresholds is semilinear if $d\le3$ or if the row spaces of $A$ and $B$ intersect in dimension at most two (Theorem~\ref{thm:three}). For prescribed values of $Ax_n+Bx_{n+1}$, only linear forms common to both row spaces carry information about the initial state into the recurrence. The proof gives effective bounds on periods along affine lines but leaves the base points of the semilinear description undetermined.

\paragraph{Prescribing a denominator.}
How hard is it to resolve the exceptions below the uniform threshold? A single exceptional denominator can encode the entire integer nontermination problem.

\begin{theorem}\label{thm:unit}
For any input loop $P$ and positive integer $a$ in binary one can construct in polynomial time a loop $Q$ in one more dimension with
\[
 \levels(Q)=\begin{cases}
 \{m\in\Z:m\ge a\}&\text{if }\NT_{\Z}(P),\\
 \{m\in\Z:m>a\}&\text{otherwise}.
 \end{cases}
\]
Deciding $\NT_{\Z}$ is $\mathrm{EXPSPACE}$-hard, even if every $m\ge2$ has an explicit constant execution and arbitrarily long finite integer executions exist. The unrestricted problem belongs to $\Sigma^0_2$.
\end{theorem}

When $a=1$, both spectra have gcd one and contain every denominator from two onwards. Testing whether one is admissible is exactly the original integer question. Ben-Amram, Genaim and Masud obtained an $\mathrm{EXPSPACE}$ lower bound for termination with a prescribed initial marking by simulating a Petri net~\cite{bgm}. Here a run may start in the middle of a simulation. Section~\ref{int:budgetproof} uses a freely chosen but fixed budget to force every infinite integer execution to contain a complete simulation from the required start.

Decidability over $\Z$ remains open. Section~\ref{sec:finite} shows that we can decide whether arbitrarily long integer paths exist if the start may vary with the length. From a fixed integer start, paths of every length imply an infinite execution, even for arbitrary prescribed sequences of thresholds and residues modulo a fixed integer. The difficulty is deciding whether one start suffices: even for a fixed loop the minimum initial norm needed for $n$ steps can diverge more slowly than $\log^* n$.

\paragraph{Related work.}
For deterministic affine updates, Tiwari treats strict guards over the reals~\cite[Theorem~5]{tiwari}. Braverman allows both strict and weak guards over the reals and rationals and discusses nondeterministic extensions~\cite[Theorem~1 and Sect.~6]{braverman}. Hosseini, Ouaknine and Worrell decide termination from all integer starts for affine updates and guards with integer coefficients~\cite[Theorem~16]{hosseini}.

For real states in dimension at most two, Guilmant, Lefaucheux, Ouaknine and Worrell characterize nontermination for a class of convex relations including all polyhedra~\cite[Definition~1 and Theorem~2]{guilmant}. Goliasova and Karimov describe how to test planar witnesses using a fixed number of real variables~\cite[Sect.~2]{goliasova}. Karimov, Ouaknine and Worrell obtain a recurrent translate of a cone with at most $d$ generators and deduce a polynomial-time test for each fixed $d$~\cite[Theorem~3 and the following discussion]{kow}. Our certificate bound allows $d$ to vary. The real proof also identifies rows whose slacks have finite sum on every execution, a property we use to obtain a uniform margin for rounding on a grid.

Termination differs from the existence of a particular proof of termination. For integer loops, existence of a linear ranking function~\cite[Theorems~3.1 and~3.12]{ranking} and existence of a multiphase-linear ranking function with a depth bound given in unary~\cite[p.~12 and Theorem~5.6]{benamram} are both $\coNP$-complete. Larraz et al. use reachable quasi-invariants with additional conditions ensuring that execution can continue~\cite[Sects.~3--4]{larraz}. Over the reals, Leike and Heizmann prove soundness of geometric nontermination arguments for linear lasso programs and completeness for stem-free deterministic affine loops with nonnegative real spectrum~\cite[Proposition~6 and Theorem~11]{leike}. Section~\ref{sec:fields} distinguishes the field of the states from that of the coefficients describing a recurrent set. Section~\ref{sec:dense} treats dense additive subgroups of $\Q$ containing one.

Carelli asks whether the shortest integer cycle can be bounded in terms of dimension alone~\cite[Question~12]{carelli}. Section~\ref{sec:cycles} gives bounded two-variable loops with any prescribed shortest cycle length $a\ge2$ using $O(\log a)$ bits. Even in one variable, Carelli's polynomial-time termination test is conditional on the Reachability Conjecture for weak Collatz systems~\cite[Conjecture~16, Proposition~18 and Theorem~20]{carelli}. We return to an open instance in the conclusion.

\section{Linear Constraint Loops}
\subsection{Executions over Different State Domains}

Let $\N=\{0,1,\ldots\}$. For a loop with $d\ge1$ state variables and $q\ge0$ inequalities we take $A,B\in\Z^{q\times d}$ and $h\in\Z^q$, clearing denominators in each row by a positive multiplier. This takes polynomial bit time. The input lists the state variables explicitly, even if $q=0$, and encodes the numerical entries in binary. Its bit length $N$ thus bounds both $q$ and $d$. We measure verification time in bit operations as a function of the combined length of the input and the proposed certificate, including malformed strings. An equality stands for two weak inequalities. For a state domain $D\subseteq\R$ containing zero, write $P=P_h$ and define
\[
 \NT_D(P)\quad\Longleftrightarrow\quad
 \exists x:\N\to D^d\quad \forall n\in\N:\ Ax_n+Bx_{n+1}\ge h .
\]
All vector inequalities are componentwise. A path of length $n$ consists of $n+1$ states linked by $n$ transitions. We use \emph{execution} and \emph{run} for an infinite path unless a finite length is specified. Neither a stem nor a prescribed start is part of the input. The complement of $\NT_D$ is termination from every initial state under all successor choices. Changing $D$ does not change the coefficients. If $q=0$, each problem in Theorem~\ref{thm:endpoints} needs only an empty certificate: use the zero execution and denominator one.

For a fixed input we have the implications
\[
 \NT_{\Z}(P)\ \Longrightarrow\ \levels(P)\ne\varnothing
 \ \Longrightarrow\ \NT_{\Q}(P)\ \Longrightarrow\ \NT_{\R}(P).
\]
The loop $2(x'-x)=1$ refutes the first converse, and $x\ge1$, $2x'=3x$ refutes the second. For the last one, consider the following family with two state variables and $c\in\Q_{\ge0}$:
\begin{equation}\label{eq:strip}
 x\ge1,\qquad x'=y,\qquad y'=4x-y+u,\qquad 0\le u\le c.
\end{equation}
Here $u=y'+y-4x$ abbreviates a linear expression, not an additional state variable. At $c=0$ the first coordinate satisfies the recurrence with characteristic polynomial $f(X)=X^2+X-4$. Its roots are
\[
 r=(\sqrt{17}-1)/2>1,\qquad s=-(\sqrt{17}+1)/2,\qquad |s|>r.
\]
Every execution then has $x_n=a r^n+b s^n$ and $y_n=x_{n+1}$. If $b\ne0$, one parity eventually violates $x_n\ge1$. Consequently $y_0/x_0=r$ on every infinite execution. Conversely $(x_n,y_n)=r^n(1,r)$ works. Over a subfield $D$ of $\R$, this loop therefore runs forever precisely when $\sqrt{17}\in D$. For every $c>0$ some fixed grid suffices, yet in every infinite rational execution the first coordinate fails to satisfy any eventual linear recurrence over $\Q$ (Section~\ref{sec:rational}).

\subsection{Denominators and Integer Thresholds}\label{sec:ray}

We keep $A,B$ fixed and allow every integral right-hand side. Put
\[
 \mathcal I_{A,B}=\{h\in\Z^q:\NT_{\Z}(P_h)\},\qquad
 \levels(P_h)=\{m\in\Z_{>0}:\NT_{m^{-1}\Z}(P_h)\}.
\]
For $m\ge1$ integral, the substitution $X_n=mx_n$ is a bijection between grid executions and integer executions at threshold $mh$. Thus
\begin{equation}\label{eq:ray}
 m\in\levels(P_h)\quad\Longleftrightarrow\quad mh\in\mathcal I_{A,B}.
\end{equation}
This identifies the denominator spectrum with the positive multipliers that take $h$ into the feasible set. The multiplier is fixed for the entire execution; different multipliers may use different executions. In particular $m$ need not be the least denominator of the execution it admits.

Adding two integer executions term by term adds their thresholds. This makes $\mathcal I_{A,B}$ an additive monoid, since the zero execution works at zero. In particular the spectrum is closed under addition. Any nonempty additive subset of the positive integers contains all sufficiently large multiples of its gcd. Indeed, modulo any one member $a$ the represented residues form a nonempty subsemigroup of a finite group, hence the subgroup generated by the gcd. Adding copies of $a$ to one representative of each residue gives the claim. For a spectrum this argument does not tell us when we have seen all the residues. Theorem~\ref{thm:grids} makes the conclusion effective even as $h$ varies.

\subsection{Proof Outline}

The real proof separates inequalities whose slacks can be made uniformly positive on one execution from those whose slacks have finite sum on every execution. It does not assume any growth bound on the states. The same parameter controls the polynomial degrees in this proof and the dimension of the recurrence used later for integer paths:
\[
 U_*=\operatorname{row}A\cap\operatorname{row}B,\qquad \kappa=\dim U_* .
\]
Here $\operatorname{row}$ denotes the real row space. A form in $U_*$ can be read both from $Ax$ and from $Bx$. In coordinates adapted to these row spaces, only $\kappa$ columns of $A+tB$ need contain both constant and linear terms.

To obtain rational states we cannot simply round each state independently: even a small error can break an exact recurrence. Instead we solve the exact equations on a suffix, separating an autonomous linear orbit from a sequence of free inputs. The certificate checks that one choice of free coefficients cancels all faster terms simultaneously in the affected rows. Only the free sequence is rounded. The same separation lets us test which initial directions admit a continuation over other fields.

With restricted division, the exact equations impose lattice conditions. To avoid accumulation of rounding errors we match the autonomous quotient exactly and drive errors in the remaining coordinates to zero in a bounded number of steps. A dense subgroup permits errors decreasing with time. A fixed grid instead needs a constant margin, obtained from the summability result. The two procedures yield different arithmetic tests.

Finally we retain the threshold as a constant coordinate. A lattice of differences describes necessary divisibility on each face of a cone. One fixed translation then suffices to turn every point of the cone in that lattice into an attainable threshold. This explains uniformity on rays. To study the remaining exceptions we distinguish paths of increasing length from a single infinite execution and, in Section~\ref{sec:semilinear}, rays through the origin from general affine lines.

\section{Real Executions and Summable Slacks}\label{sec:real}
A finite sum of \emph{modes}, terms of the form $r^n p(n)$ with $p$ a vector polynomial, can certify the existence of a real execution. To control rounding, however, we also need bounds that apply to \emph{every} execution. Both results follow by eliminating inequalities in decreasing order of growth rate.

\begin{theorem}\label{thm:real}
For $P_h$ given by $q$ weak linear inequalities with rational coefficients, $\NT_\R(P_h)$ holds if and only if some suffix of a finite sum
\begin{equation}\label{real:modes}
              w_n=\sum_r r^n\sum_{j=0}^{m_r}\binom nj v_{r,j}
\end{equation}
is an execution, where the distinct rates $r\ge1$ are real algebraic, $m_r\in\N$ and $v_{r,j}\in\Q(r)^d$. Existence is decidable, and on success one can construct a list of modes with
\[
   \#\{r\}\le 1+\operatorname{rank}[A\ B]\le q+1,\qquad m_r\le\kappa.
\]
The list before shifting can be chosen with $\poly(N)$ bits and verified in polynomial bit time in the combined length of the input and the list.

More generally, for real algebraic coefficients in a specified number field $K\subseteq\R$, existence and construction remain effective with the same bounds on the number of rates and the degrees, now with $v_{r,j}\in K(r)^d$. The bit bounds above concern rational input.
\end{theorem}

\subsection{Positive Dependencies among Transition Inequalities}
Write $S$ for the forward shift, $(Sv)(n)=v(n+1)$. We work over $K$, taking $K=\Q$ for rational data. Add a \emph{unit coordinate} $e$ and define the matrix pencil $H(t)$ with $k=d+1$ columns by
\[
 \begin{gathered}
 H_i(t)=(A_i+tB_i,-h_i),\quad 1\le i\le q,\\
 H_+(t)=(0,t-1),\qquad H_-(t)=(0,1-t),\qquad H_\circ(t)=(0,1).
 \end{gathered}
\]
The slack sequence of row $i$ is $H_i(S)(x,e)$. The opposite rows impose $Se=e$. On a given execution take $e=1$; in constructing an execution it is enough to make the last slack, the \emph{marker}, a positive constant and divide by it. Homogenization lets us add witnesses.

We describe the elimination for any pencil over $K$, with or without a marker. A \emph{circuit} is a minimal dependent set of rows over $K(t)$. In its dependence $\sum_{i\in C}\ell_i(t)H_i(t)=0$, clear denominators and divide the coefficients by their polynomial gcd. The resulting \emph{primitive} coefficients cannot all vanish at any one point. A zero row forms a singleton circuit.

Choose a lower bound $r_0>0$. Cut the half-line $[r_0,\infty)$ at $r_0$ and at all real roots above $r_0$ of the primitive circuit coefficients. Their signs are constant on each open interval between cuts, including the unbounded interval. Call a circuit \emph{positive} there if its coefficients have the same strict sign. Start with all rows in $I$ and visit the intervals in decreasing order. For an interval with lower endpoint $r$, perform two steps:
\begin{enumerate}
\item Retain the union $J$ of the circuits contained in $I$ that are positive on the interval.
\item At $r$ retain a row $i\in J$ if some such circuit $C$ contains $i$ with $\ell_i(r)\ne0$. Test all rows simultaneously and use the retained set as $I$ for the next interval.
\end{enumerate}
For the homogenized loop use $r_0=1$ and accept if the marker has been removed by the end. To see why removal is useful, interpret $I$ as the rows on which all faster terms already chosen have zero slack. A term at the next rate may have either sign outside $I$; inside $I$ it must have zero or eventually positive slack. Only strictly slower rates may subsequently be added.

\paragraph{An open interval.}
The retained rows are forced to equality on a cone. We also need explicit directions making the other rows strict, both here and for the integer paths of Section~\ref{sec:finite}.

\begin{lemma}\label{real:minors}
Let $H(t)=H_0+tH_1$ have $k$ columns over $K$, and let $\mathcal J$ be an open interval on which no nonzero minor vanishes. Let $I_0$ be the union of the positive circuits on $\mathcal J$ and $I_+$ the remaining rows. For every $r\in\mathcal J$, $I_0$ consists exactly of the rows vanishing throughout the cone $H(r)v\ge0$. Moreover:
\begin{enumerate}
\item There is a polynomial row $p$ over $K$ with $pH_{I_0}=0$, $p$ entrywise positive on $\mathcal J$ and $\deg p\le\operatorname{rank}H_1$.
\item For each $j\in I_+$ there is a polynomial column $w^j$ over $K$ of degree at most $k-1$ with $H_{I_0}w^j=0$. Every entry of $Hw^j$ is zero or a signed minor strictly positive on $\mathcal J$, and the $j$th entry is nonzero.
\end{enumerate}
For integral data one can take $p,w^j$ integral. At a finite nonzero endpoint of $\mathcal J$ the order of vanishing of each $p_i$ and each nonzero entry of $\sum_j Hw^j$ is at most the largest order among nonzero minors.
\end{lemma}
\begin{proof}
Fix $r\in\mathcal J$. Every submatrix has its generic rank there. Positive dependence forces zero output on its support. Conversely, if row $i$ vanishes throughout the cone, Farkas' lemma~\cite[Corollary~7.1d]{schrijver} expresses $-H_i(r)$ as a nonnegative combination of other rows: a term using $i$ itself can be moved to the left. Choose independent support by eliminating dependencies. Adjoining $i$ gives a positive circuit, with a singleton for a zero row.

On a circuit of rank $b$ choose $b$ independent columns. The signed minors omitting one row at a time give a dependence on all columns, since the chosen columns span over $K(t)$. For each positive circuit orient the dependence to have positive coefficients at $r$. Their signs persist throughout $\mathcal J$, and division by the common factor changes at most the overall sign. For a singleton use coefficient one. Summing the undivided dependences, extended by zeros, gives $p$. Multilinearity in the columns bounds the degree by $\operatorname{rank}H_1$: a term selecting more linear columns vanishes.

For $j\in I_+$ choose $b=\operatorname{rank}H(r)$ independent columns spanning its image. In these coordinates the cone is pointed and gives all original outputs. Some extreme ray has positive output on row $j$ by generation of the cone by its extreme rays. Its active rows have rank $b-1$, since otherwise a perturbation in their common kernel in both directions would contradict extremality. Take the cofactors of $b-1$ independent active rows on the selected columns of $H(t)$, orient the vector along the ray at $r$ and insert zeros on unused columns. The empty minor is one. Each output is a signed $b$-minor, hence identically zero if zero at $r$ and otherwise positive on $\mathcal J$. In each sum of signed minors used above, all nonzero summands are positive on $\mathcal J$. Their first nonzero terms in the distance to either endpoint cannot cancel, so the order bound persists.
\end{proof}

\paragraph{Which columns contribute to a zero?}
Let $\kappa(H)=\dim(\operatorname{row}H_0\cap\operatorname{row}H_1)$. Extend a basis of this intersection separately to bases of the two row spaces. Complete their union to a basis of all linear forms and let $P$ invert the matrix of these basis rows. In $H(t)P$ only the $\kappa(H)$ shared columns can have both constant and linear terms. Every other column is constant or $t$ times a constant. Hence every nonzero minor of $H(t)P$ has the form
\begin{equation}\label{real:shared}
           t^j f(t),\qquad \deg f\le\kappa(H).
\end{equation}
Here $j$ counts the selected columns of the form $t$ times a constant outside the shared columns. This bounds the order of vanishing at any nonzero point, not the total degree. For rational data scale $P$ to be integral. A direction found for $H(t)P$ maps back by $P$, so this use of adapted coordinates requires no inverse on integer states.

Circuit dependences are unchanged. Since all determinants for one circuit use the same columns, they share the power $t^j$ in~\eqref{real:shared}. Each primitive coefficient therefore has degree at most $\kappa(H)$. If it vanishes, the remaining rows of the circuit become dependent, since the other coefficients cannot all vanish. Thus a change of sign requires a rank drop of a row submatrix.

In each open interval of the sweep choose a rational $t$ avoiding the zeros of the nonzero minors. The positive circuits are constant on the interval. Applying Lemma~\ref{real:minors} locally to the incoming rows, we obtain the mode $t^n\sum_{j\in I\setminus J}w^j(t)$ with positive output on $I\setminus J$ and zero output on $J$.

\paragraph{An endpoint.}
At an endpoint $r$, a term $r^n v$ with constant $v$ need not suffice. We extract a polynomial factor from a pole of the optimal value of a linear program. The following elementary fact will also be useful for bounding certificate size.

\begin{lemma}\label{real:basis}
For $M(t)y=b(t)$, $y\ge0$, with real polynomial data, the signs of the minors of $[M(t)\mid b(t)]$ determine feasibility. If it is feasible in a one-sided neighborhood, a single basis gives a rational-function solution throughout a smaller such neighborhood. For a linear objective with polynomial coefficients and finite optimum there, one may choose an optimal basis after shrinking the interval.
\end{lemma}
\begin{proof}
The feasible polyhedron is pointed since $y\ge0$. If nonempty, it has a vertex, and a finite optimum is attained at a vertex~\cite[Sect.~8.5 and Theorem~8.5]{schrijver}. The columns indexed by a vertex's positive entries are independent: a dependence would allow a small perturbation in either direction. For a proposed support, independence and consistency are rank tests. Cramer's rule gives the coordinates as minor quotients, with all other coordinates zero. There are finitely many choices. Their feasibility signs and the comparisons of their objective values stabilize on either side of the point, since each uses signs of finitely many polynomials.
\end{proof}

For the rows $J$ just retained on the interval define, for $t>r$ near $r$,
\[
      M_j(t)=\sup\{H_j(t)v:H_i(t)v\ge-1\ (i\in J)\}.
\]
Zero is feasible. Every $j\in J$ belongs to a positive circuit in $J$, so the optimum is finite for $t$ just above $r$. The dual minimizes $\sum_i y_i$ over $y_i\ge0$ with $\sum_i y_iH_i(t)=-H_j(t)$. The dual need not use $j$: divide the other coefficients by $1+y_j$ and then set $y_j$ to zero. Choose an optimum with independent support. Just to the right of $r$ all row submatrices have their generic ranks. Thus for a nonzero row $H_j(t)$ the candidates are exactly the positive circuits in $J$ through $j$, with ratios $\ell_i(t)/\ell_j(t)$ on their other rows. A candidate has bounded cost precisely if $\ell_j(r)\ne0$: otherwise some numerator has a nonzero value at $r$, and the ratios are positive, so their sum has a pole. The singleton zero row has cost zero. Consequently $M_j$ stays bounded on the retained rows and has a pole on each row removed at $r$.

\paragraph{From a pole to a mode.}
Use the coordinates of~\eqref{real:shared}, split unrestricted variables and add slacks. Lemma~\ref{real:basis} gives a basic optimizer for each removed $j$ just to the right of $r$. Expansion along the slack columns leaves a signed minor of $H(t)P$, since splitting only duplicates columns up to sign. By Cramer's rule the coordinates have pole order at most $\kappa(H)$ at $r>0$, also after mapping back by $P$.

The following rule converts these functions to sequences. Discard the regular part at $r$ and extend the assignment
\begin{equation}\label{real:pole}
       (t-r)^{-j-1}\ \longmapsto\ r^{n-j}\binom nj\qquad(j\ge0)
\end{equation}
linearly. Multiplication by $t$ becomes $S$: subtracting $r$ on either side lowers $j$ by one, giving zero at $j=0$. Thus applying a polynomial row before the conversion gives the same result as applying its shift operator afterwards. A function bounded below as $t\downarrow r$ gives either zero or a mode with positive leading coefficient, since the coefficient of its highest pole must be positive.

Apply~\eqref{real:pole} to each optimizer. Every row in $J$ has output bounded below by $-1$ before conversion; a retained row is also bounded above, so its mode vanishes. For a removed row $i$, the pole order of any output is at most the pole order of $M_i$, and its own optimizer attains that order. Adding the modes gives a single rate-$r$ term whose output on every removed row $i$ has positive leading coefficient and degree exactly one less than the pole order of $M_i$. This simultaneous attainment will also be used in Appendix~\ref{semi:proofs}.

\paragraph{Counting rates and degrees.}
Each step removing a row strictly decreases the rank of the concatenated matrix $[H_0\ H_1]$ on the current rows. Indeed the mode just constructed vanishes on all retained rows but not on the removed ones, so no removed row is a constant linear combination of retained rows. For the homogenized loop the initial rank is $\operatorname{rank}[A\ B]+2$: the marker and the unit equation span the two coordinate forms $e,e'$. The opposite rows of the equation form a positive circuit with constant coefficients and never disappear. Thus at most $1+\operatorname{rank}[A\ B]$ steps contribute modes. Also $\kappa(H)=\kappa+1$, since both row spaces acquire the unit direction. The conversion~\eqref{real:pole} lowers pole order by one to give the polynomial degree, so all degrees are at most $\kappa$.

Every mode has constant unit coordinate, necessarily zero away from rate one. If the marker is removed, the unit at rate one is positive. The Laurent coefficients at $r$ lie in $K(r)$ and the unit lies in $K$. After adding the modes, each removed row is eventually positive by dominance of its first nonzero term, and each surviving row vanishes. Divide a common suffix by the unit to obtain an execution. It remains to exclude executions of arbitrary shape when the marker survives.

\subsection{Summability at a Critical Growth Rate}
We first record how to sum the outputs $u=H(S)x$ of a real pencil without summing the states. For a polynomial row $p$ with $pH=0$, the identity $p(t)H_0=-tp(t)H_1$ gives, for $t>0$ and $m\ge1$,
\begin{equation}\label{real:partial}
 \sum_{n=0}^{m-1} t^{-n}p(t)u_n
       = t^{1-m}p(t)H_1x_m-tp(t)H_1x_0.
\end{equation}
Put $U(z)=\sum_{n\ge0}u_nz^n$. Substituting $t=1/z$ and taking the limit coefficient by coefficient gives the formal Laurent identity
\begin{equation}\label{real:series}
          p(1/z)U(z)=-z^{-1}p(1/z)H_1x_0.
\end{equation}
Indeed the term containing $x_m$ starts at degree at least $m-1-\deg p$. In particular, whenever the output series converges absolutely at $1/t$,
\begin{equation}\label{real:abel}
           U(1/t)+tH_1x_0\in\im H(t)
\end{equation}
except possibly at finitely many $t>0$ depending only on $H$. To see this, use polynomial rows forming a basis of the left kernel over $\R(t)$. Away from finitely many zeros of nonzero minors they span the specialized left kernel, and by~\eqref{real:series} each annihilates the displayed vector.

Now write $u_i(n)$ for entry $i$ of $u_n$ and assume only $u_i(n)\ge0$. For the homogenized loop take $e=1$. On the unbounded interval orient each positive circuit so its coefficients $\ell_i(t)$ have positive leading terms $a_i t^{d_i}$. For one such circuit put $W_n=\sum_i a_i u_i(n+d_i)$ and $d_*=\max_i d_i$. If $d_*=0$, the identity $\sum_i\ell_i(S)u_i=0$ gives $W_n=0$. Otherwise for $n\ge d_*$ it gives
\[
 W_n\le \sum_i\sum_{j<d_i}\frac{|[t^j]\ell_i|}{a_i}\,W_{n-d_i+j},
\]
since $a_i u_i(n+j)$ occurs in the indicated earlier $W$. Induction gives an exponential bound on $W$, hence on each participating output. Thus for a retained row $i$ the series $U_i$ has positive radius, even when the state series does not. In~\eqref{real:series} we use only the circuit rows, restricting $H$ and $U$ to their support.

Convergence of these series at $s$ is weaker than convergence beyond $s$, even in the presence of an identity with positive coefficients to the \emph{left}. For example, put $s=1$ and let $U(z)=\sum_{n\ge0}z^n/(n+1)^3$. The series $V(z)=(U(1)-U(z))/(1-z)$ has nonnegative coefficients and $V(1)=\sum_{n\ge0}n/(n+1)^3<\infty$. The sum $U(z)+(1-z)V(z)=U(1)$ extends analytically across one, but $U$ has radius exactly one. The coefficient $1-z$ changes sign beyond the boundary. The next lemma uses precisely the side on which this example fails.

\begin{lemma}\label{lem:boundary}
Let $s>0$ and let $U_i$ be finitely many power series with nonnegative coefficients and radii at least $s$. Suppose the $p_i$ are real analytic near $s$ and strictly positive immediately to its right, and $\sum_i p_i U_i$ agrees just to its left with a function analytic at $s$. If $U_i(s)<\infty$ whenever $p_i(s)=0$, all radii exceed $s$.
\end{lemma}
\begin{proof}
Factor $p_i(z)=(z-s)^{a_i}c_i(z)$, where the sign on the right gives $c_i(s)>0$. We first remove the zeros of the weights without losing nonnegativity of the series. Terms with $a_i>0$ tend to zero from the left by hypothesis. The others have bounded sum and weights bounded away from zero, so monotonicity gives $U_i(s)<\infty$ for them as well.

If any $a_i>0$, subtract $\sum_{a_i=0}c_i(z)U_i(s)$ from the identity and divide by $z-s$. The analytic side remains regular at $s$. Each positive order drops by one; at order zero the new series is the divided difference of $U_i$ at $s$. Its coefficient of $z^j$ is $\sum_{n>j}s^{n-1-j}[z^n]U_i\ge0$, and it converges for $0<z<s$. Thus every weight still vanishing at $s$ multiplies an unchanged series, so the argument iterates. It suffices to treat $\sum_i c_i V_i=H$ with $H$ analytic and $c_i(s)>0$: undoing a divided difference only multiplies by $z-s$ and adds a constant.

Only the weighted sum is known to extend across $s$. We therefore bound \emph{finite} Taylor sums, uniformly in their order. For $z<s$ close to $s$ take $c_i(z)\ge a>0$ and uniform Cauchy bounds $|H^{(j)}(z)|/j!,|c_i^{(j)}(z)|/j!\le CL^j$. For $0<\delta<1/L$, Leibniz's rule gives
\[
 T_m=\sum_i\sum_{j=0}^m V_i^{(j)}(z)\frac{\delta^j}{j!},\qquad
 aT_m\le \frac{C}{1-L\delta}+\frac{CL\delta}{1-L\delta}T_m .
\]
Indeed the undifferentiated weights contribute at least $aT_m$; the terms involving derivatives of order $j>0$ of the weights contribute at most $C(L\delta)^jT_m$ in absolute value since all derivatives of the $V_i$ are nonnegative. Fix $\delta$ small enough to absorb these terms, then choose $z$ with $z+\delta>s$. By the binomial theorem and nonnegative summation, $\lim_m T_m$ is the sum of the original power series of the $V_i$ at $z+\delta$. Its finiteness proves the claim.
\end{proof}

\paragraph{Growth on intervals and summability at endpoints.}
Put $R_i=\limsup_n u_i(n)^{1/n}$. We prove by induction that on an interval with lower endpoint $r$ the retained rows have $R_i\le r$; those also retained at $r$ satisfy $U_i(1/r)<\infty$. For a positive circuit on the unbounded interval, $R=\max_i R_i$ is finite by the bound on $W$. If $R$ were inside the interval, the oriented weights in~\eqref{real:series} would be strictly positive at $1/R$. Lemma~\ref{lem:boundary} would give radii strictly larger than $1/R$, a contradiction.

At $r$, the coefficients of a circuit positive just above $r$ in $t$ are positive just \emph{below} $1/r$ in $z$. For each $j$ with $\ell_j(r)\ne0$ its term is bounded by the whole sum, and the coefficient stays bounded away from zero. Thus all rows retained at $r$ are summable at $s=1/r$. Consider the next interval $(r',r)$. A circuit positive on this new interval has coefficients positive just \emph{above} $s$ in $z$. Apply Lemma~\ref{lem:boundary} even if some of them vanish at $s$: now every participating rate is strictly below $r$. The interior argument just given excludes a maximum in $(r',r)$, and the endpoint argument at $r'$ finishes the induction. If the marker survives the point $1$, this would make $\sum_n e_n=\sum_n1$ finite. No real execution then exists.

\paragraph{Stopping at a prescribed rate.}
Call a sequence \emph{subexponential} if its norm is $O_\epsilon((1+\epsilon)^n)$ for every $\epsilon>0$. We isolate what the two induction statements give for a sweep with an arbitrary positive lower bound. Here $u^-$ denotes the coordinatewise negative part, $\max(0,-u)$.

\begin{lemma}\label{real:cut}
Let $H$ be a real algebraic pencil. For a real algebraic $r>0$ run the unmarked sweep with lower bound $r_0=r$. Just before processing $r$, let $I$ be the remaining rows. A sum of modes at rates strictly above $r$ gives eventually positive outputs on all deleted rows and zero on $I$. For $u=H(S)x$ with $\limsup_n\|u_n^-\|^{1/n}\le r$ one has
\begin{equation}\label{real:rate}
                 \limsup_{n\to\infty}|u_i(n)|^{1/n}\le r\qquad(i\in I).
\end{equation}
For $i\in I$ let $k_i+1$ be the pole order of the endpoint optimum $M_i$ on $I$, taking $k_i=-1$ for a bounded optimum. If $u$ is eventually nonnegative, then
\begin{equation}\label{real:critical}
           U_i((1-\epsilon)/r)=O(\epsilon^{-k_i-1})\qquad(\epsilon\downarrow0).
\end{equation}
For such $u$, after processing $r$ every remaining row satisfies $\sum_n r^{-n}u_i(n)<\infty$. Moreover, there is a single sequence $x$ for which $u=H(S)x$ satisfies $u_i(n)\ge r^n$ at every time on the rows removed up to and including $r$, with all remaining outputs zero.
\end{lemma}
\begin{proof}
The mode construction and the two induction statements for nonnegative outputs did not use the marker. For eventual nonnegativity take a suffix, which affects neither the growth rates nor convergence at $1/r$. For the simultaneous lower bound shift the sum of modes through $r$ to a common suffix and scale by a positive constant.

For~\eqref{real:rate} apply the induction to $u+u^-$. Each circuit identity acquires the right-hand side $\sum_i\ell_i(S)u_i^-$, which has an exponential majorant for the initial estimate on $W$. The extra term in~\eqref{real:series} is analytic for $0<|z|<1/r$. This covers every reciprocal rate used before processing $r$. Subtracting $u^-$ preserves the bound.

For~\eqref{real:critical} take $t=r/(1-\epsilon)$. By~\eqref{real:rate} and~\eqref{real:abel} applied to $H_I$, its image at $t$ contains $U_I(1/t)+t(H_1)_I x_0$ for all sufficiently small $\epsilon>0$. The vector is bounded below uniformly since only finitely many outputs have negative entries. Dividing by a fixed positive constant makes it feasible for the endpoint programs with lower bounds $-1$. The optima bound its components from above, and $t-r$ is of order $\epsilon$.
\end{proof}

\subsection{Short Certificates for Real Nontermination}
For $q=0$ accept just the empty certificate. Otherwise check declared lengths against the explicit arrays before using them. For~\eqref{real:modes} verify the bounds of Theorem~\ref{thm:real}, distinct rates $r\ge1$ encoded by dense minimal polynomials and rational isolating intervals, and power-basis coordinates for the vectors. For each row $i$, inspect the listed rates together with $1$. In descending order of $r$ and then $j$, the coefficients of $r^n\binom nj$ in the slack are
\[
       A_i v_{r,j}+r B_i(v_{r,j}+v_{r,j+1})-\one_{\{r=1,\,j=0\}}h_i.
\]
Set missing $v_{r,j}$ to zero, testing $(1,0)$ even when $1$ is unlisted. Accept the row if the first nonzero coefficient is positive or all vanish. This certifies a common suffix, not a prescribed prefix.

To find a sufficient shift, divide each nonzero slack by its leading scale $r^n\binom nj$. Lower degrees at the same rate contribute $O(1/n)$. A smaller rate contributes $O(n^m\theta^n)$ for a degree bound $m$ and $0<\theta<1$ the ratio of rates. All constants can be bounded by algebraic comparisons, and the successive ratio of $n^m\theta^n$ has a computable upper bound strictly below one on an effective suffix. Thus one can make the total error smaller than any given positive gap simultaneously on all rows. The same estimates apply in absolute value for complex bases of smaller modulus.

For the bit bounds we return to rational data. After clearing denominators, a minor of order $a$ of a polynomial matrix with entry degrees at most $s$ and coefficient $\ell_1$-norms at most $M$ has degree at most $as$ and coefficient norm at most $a!M^a$. Thus all minors of a polynomial-size dense matrix have polynomial bit length, even if there are exponentially many of them.

\begin{lemma}\label{real:samples}
Let a finite family of nonzero integer polynomials have degrees and coefficient bit lengths bounded by a polynomial in $N$. Its real roots admit defining irreducible polynomials and isolating intervals of polynomial bit length. In any open interval cut out by the roots, one can choose any prescribed polynomial number of distinct rational samples of polynomial bit length. The bounds do not depend on the family size.

For a real algebraic number $r$ of polynomial encoding length, a feasible polynomial-size system of linear equations and weak inequalities over $\Q(r)$ has a solution of polynomial bit length in that field.
\end{lemma}
\begin{proof}
Take the product of any two polynomials in the family, allowing repetition. Its primitive irreducible factors and its primitive squarefree part have polynomial bit length by polynomial-time factorization~\cite[Theorem~3.6]{lll}. Cauchy's root bound gives magnitude at most $2^{\poly(N)}$. Since the squarefree part has nonzero integral discriminant, the product formula for the discriminant gives separation at least $2^{-\poly(N)}$ for each pair of distinct roots. Only two polynomials enter this estimate. A dyadic mesh finer than the separation divided by one plus the requested sample count suffices. Beyond the extreme roots one can use consecutive integers.

For the linear system use standard form and the minor quotients of Lemma~\ref{real:basis}. Write each entry as a rational polynomial in $r$ in the power basis and clear denominators by rows. The determinant estimate above bounds the polynomials before reduction. Reduction modulo the defining polynomial and division in the field use polynomial bit time: multiplication by $r$ is a rational companion matrix and inversion is a rational linear solve.
\end{proof}

Circuit coefficients are signed minors divided by their common factor, hence short by the factor height bound. Apply Lemma~\ref{real:samples} to them, the nonzero minors and $t-1$. This gives short endpoints and generic rational samples even for exponentially many cuts.

For each rate at which rows are removed, keep their leading degrees. Impose zero output on the rows retained at that step. For each removed row impose zero coefficients above its leading degree and a coefficient of at least one at that degree. Scaling the mode by a positive constant makes these conditions feasible. They are polynomially many linear constraints on the vectors of the homogenized mode, with degree bounded by $\kappa$. Lemma~\ref{real:samples} gives short coefficients in $\Q(r)$ independently at each rate. The unit is positive at rate one and zero elsewhere, so its value is a rational of polynomial bit length; dividing through by it preserves the bit bounds in every field.

For pairwise comparisons, isolate the real roots of the product of the two defining polynomials~\cite[Algorithm~10.55]{basu}. To test the sign of a polynomial at a specified root, first test vanishing by reduction modulo its minimal polynomial. Otherwise refine the isolating interval until it avoids the roots of the test polynomial and evaluate at a rational point inside. The pairwise separation bound makes polynomially many bits sufficient. No compositum or suffix index is part of checking the certificate. This proves Theorem~\ref{thm:real}, including the real clause of Theorem~\ref{thm:endpoints}.

The sweep is effective without a certificate: enumerate minimally dependent row supports of size at most $k+1$, compute their primitive coefficients and isolate their real roots. At fixed $d$ there are polynomially many such supports and all degrees are bounded in terms of $d$, giving a deterministic polynomial-time decision in that case.

\paragraph{From divergent slack sums to a uniform margin.}
On a fixed grid with integral rows, an inequality that is strict infinitely often contributes an infinite sum of slacks. The preceding argument allows us to replace all such intermittent contributions at once. The replacement here is real; the grid will be recovered in Section~\ref{sec:grids}.

\begin{corollary}\label{cor:constant}
Let a homogeneous system of weak linear inequalities with real algebraic coefficients on successive states be given, and mark any subset of its rows. There is a real execution on which the sum of slacks diverges on each marked row if and only if there is a real execution with slack at least one on each marked row at every time. The latter condition is decidable, and on success one can construct such an execution with effectively given real algebraic entries.
\end{corollary}
\begin{proof}
At $r=1$ Lemma~\ref{real:cut} gives finite sums on the surviving rows and simultaneous unit margins on the deleted rows. The converse is immediate, and Theorem~\ref{thm:real} applies to the unit bounds.
\end{proof}

\section{Short Certificates for Rational Nontermination}\label{sec:rational}

The real certificate gives a sum of algebraic modes. A loop may admit an infinite integer execution but no rational execution satisfying an eventual linear recurrence over $\Q$, regardless of the order or the length of the exceptional prefix. To prove the rational clause of Theorem~\ref{thm:endpoints} we will instead certify which modes must cancel before rounding the free inputs.

\subsection{When Linear Recurrences Do Not Suffice}

In one variable any infinite real execution implies the existence of a rational one generated by a single rational affine map. If $P$ meets the diagonal, take a rational fixed point. Otherwise the set of displacements $\{y-x:(x,y)\in P\}$ is a polyhedron missing zero, so after reflecting the state line if necessary, $y-x\ge\delta$ for some $\delta>0$. An infinite path then forces the source projection to contain a right half-line. There the least successor is the maximum of finitely many rational affine lower bounds on $y$ (at least one exists by the displacement bound). Eventually one bound attains the maximum throughout. From any rational start that far to the right, its iterates stay there.

In two variables the strip~\eqref{eq:strip} behaves differently at every finite width $c\ge0$. To separate exponential growth from bounded errors, we use an identity also needed in Sections~\ref{sec:fields}, \ref{sec:finite} and~\ref{sec:semilinear}. For an invertible matrix $D$ and vector sequences satisfying $Y_{n+1}=DY_n+u_n$, telescoping $D^{-n}Y_n$ gives, under absolute convergence,
\begin{equation}\label{rec:reverse}
 \xi=\lim_{n\to\infty}D^{-n}Y_n=Y_0+\sum_{j\ge0}D^{-j-1}u_j,
 \qquad Y_n=D^n\xi-\sum_{j\ge0}D^{-j-1}u_{n+j}.
\end{equation}
If $\|D^{-j}\|=O(R^{-j})$ and $\|u_n\|=O((1+n)^k a^n)$ with $0<a<R$ and $k\ge0$, both series converge and the tail in the second formula is $O((1+n)^k a^n)$ by $1+n+j\le(1+n)(1+j)$.

For $(t,t')=(r,s)$ or $(s,r)$, the strip gives $Y_{n+1}=tY_n+u_n$ for $Y_n=x_{n+1}-t'x_n$. Since $|t|>1$ and $u_n$ is bounded, subtracting the two expressions for $Y_n$ from~\eqref{rec:reverse} and dividing by $r-s$ gives $x_n=a r^n+b s^n+O(1)$. Since $s<-r$, the guard rules out $b\ne0$ by parity. A bounded execution of this closed loop would imply a fixed point~\cite[Lemma~8]{leike}, impossible since at a fixed point $u=-2x<0$. Thus every infinite execution has $x_n=a r^n+O(1)$ with $a>0$.

A sequence satisfies an \emph{eventual linear recurrence over $\Q$} if some nonzero polynomial in the forward shift $S$ with rational coefficients annihilates a suffix. For a rational sequence this makes its generating function rational over $\Q$: multiplication by the reversed recurrence polynomial leaves a polynomial. Hence the poles occur in full conjugacy classes. But for any integers $k\ge1$, $j\ge0$ the generating function of $(x_{kn+j})_{n\ge0}$ differs from $ar^j/(1-r^kz)$ by a function analytic in $|z|<1$. It has a pole at $r^{-k}$ and none at its conjugate $s^{-k}$. Thus even along an arithmetic progression the first coordinate of a rational execution cannot satisfy such a recurrence.

\paragraph{An exact criterion for bounded errors.}
What matters is the larger conjugate, not irrationality itself. Let $f\in\Q[X]$ be monic of degree $d\ge1$ with $f(1)<0$. Use the state $(x_n,\ldots,x_{n+d-1})$, equate the overlaps of consecutive states and bound the residual $f(S)x$ by imposing, for $c\in\Q_{\ge0}$,
\[
                 x_n\ge1,\qquad 0\le (f(S)x)_n\le c\qquad(n\ge0).
\]

\begin{proposition}
An infinite rational execution satisfying some eventual linear recurrence over $\Q$ exists if and only if some irreducible factor of $f$ over $\Q$ has a real root $r>1$ with $|s|\le r$ for every root $s$ of that factor. When this holds the residual can be zero. Without the recurrence requirement, a rational execution exists if and only if this condition holds or $c>0$. For $c>0$ every positive integer $m\ge\|f\|_1/c$ is admissible, where $\|f\|_1$ is the sum of the absolute coefficients.
\end{proposition}
\begin{proof}
Suppose a rational execution satisfies an eventual linear recurrence over $\Q$. Let $X(z),U(z)$ be the generating functions of $x$ and $f(S)x$, respectively. The rational function $X$ has radius of convergence $0<R\le1$ since $x_n\ge1$. Shifting gives
\[
           f(1/z)X(z)=U(z)+J(z)\qquad(0<|z|<R)
\]
with $J$ a Laurent polynomial of initial terms. If $R=1$, the left side tends to $-\infty$ as $z\uparrow1$, whereas $U\ge0$ there and $J$ is bounded. Thus $R<1$. Lemma~\ref{lem:boundary} with weight one forces a pole at $R$. As $U$ is analytic in the open unit disk, $f(1/R)=0$. A conjugate of $1/R$ of larger modulus would put a conjugate pole inside $|z|<R$.

Conversely use the homogeneous recurrence of the indicated factor. Its roots are simple, so by Vandermonde inversion their amplitudes depend continuously on the initial window. Near the window of $2r^n$ choose a rational one with the amplitude at $r$ exceeding the sum of the other absolute amplitudes by more than one. This gives $x_n\ge r^n$ even at tied moduli, and divisibility gives $f(S)x=0$.

For $c=0$ the constraint itself is a recurrence. For $c>0$ monicity and $f(1)<0$ give some real root $t>1$, with no restriction on its conjugates. Put $b=c/(2f(1))$. The sequence $(2-b)t^n+b$ starts at two, increases and has residual $c/2$. Rounding each term once to the nearest point of $m^{-1}\Z$ changes it by at most $1/(2m)$ and the residual by at most $\|f\|_1/(2m)\le c/2$. The rounded windows therefore agree on their overlaps and satisfy all rows.
\end{proof}

The criterion can be checked by rational factorization and algebraic root comparison. For $X^2+X-4$ the bound permits $m=1$ for $c\ge6$; at width eight we round $4r^n-2$. In general we must first identify what can be rounded: a choice made for one row may be constrained by another several steps later.

\subsection{Exact Equations and Free Coordinates}\label{sec:common}

We separate the choices that preserve every equality from the initial data that must evolve autonomously. Section~\ref{sec:lattices} will also use the space of starts computed below.

As in Section~\ref{sec:real}, put $v=(x,e)$ and $H_i(X)=(A_i+XB_i,-h_i)$. A branch selects any subset of original rows to impose as identities. Together with $e'=e$ they form $G(X)=G_0+XG_1$. Mark all remaining inequalities and the marker $e\ge0$; write $J$ for their indices. We allow zero units when adding runs and divide by a positive unit to recover the original loop.

For an execution over any subfield of $\R$, set $e=1$ and select precisely the rows whose slacks eventually vanish. On a common suffix these identities hold throughout, and each marked slack is positive infinitely often, possibly at different times. We call this the \emph{tail equality branch}.

\begin{lemma}\label{com:source}
For a linear relation $E\subseteq\Q^k\times\Q^k$ given by homogeneous linear equations, the starts of paths of length $k$ form the space $V$ of starts of infinite paths. The successors in $V$ of $v\in V$ form the coset $Tv+N_0$, where $N_0=\{w\in V:(0,w)\in E\}$. One can compute $V,N_0$ and a linear selector $T:V\to V$ in polynomial bit time. The description holds over every extension field.
\end{lemma}
\begin{proof}
The spaces of starts of length-$j$ paths decrease from $V_0=\Q^k$ by $V_{j+1}=\operatorname{pr}_1(E\cap(V_j\times V_j))$. Equality persists, so $V_k=V_{k+1}$ and every point there can continue indefinitely. Lift a basis to edges in $V_k\times V_k$ to obtain $T$; differences of successors give exactly $N_0$.

Compute $V_k$ directly by projecting the system of $k$ consecutive edges in $k(k+1)$ coordinates. This and the lifts take a fixed number of rational eliminations of polynomial size, with polynomial bit bounds by minors. The eliminations commute with field extension.
\end{proof}

\begin{lemma}\label{com:minor}
For each branch one can compute in polynomial bit time a \emph{chart} of the form
\begin{equation}\label{eq:chart}
  a'=Ta,\qquad v=Ca+P(S)u,\qquad s_i=L_i a+Q_i(S)u\quad(i\in J).
\end{equation}
Here $T\in\Q^{p\times p}$ is invertible, $C,L_i$ are rational matrices, $P,Q_i$ are polynomial matrices over $\Q$ with $f$ columns, and $s_i$ is the marked slack of $v$. Over any subfield $D\subseteq\R$, every choice of \emph{seed} $a_0\in D^p$ and free input $u:\N\to D^f$ gives a solution of the identities, and every solution is so represented after at most $\operatorname{rank}_{\Q(X)}G-p$ shifts. For $b=\dim(\im G_0\cap\im G_1)$ one may take
\[
               p\le b,\qquad \deg P\le b,\qquad \deg Q_i\le b+1.
\]
\end{lemma}
\begin{proof}
Choose a column basis $I$ of $G$ over $\Q(X)$ and put $f=d+1-|I|$. For each $j\notin I$ take the primitive dependence on the unique circuit in $I\cup\{j\}$, making its $j$th entry monic. These columns in index order form $P$: we have $GP=0$, and $\deg P\le b$ by the circuit bound following~\eqref{real:shared} applied to $G^{\mathsf T}$.

Outside $I$, the rows of $P$ form a diagonal matrix with nonzero diagonal entries. A nonzero polynomial of degree $m$ in $S$ is onto on one-sided $D$-streams: choose the first $m$ values freely and solve successively for the term at lag $m$. Thus from any solution we can subtract $P(S)u$ to leave a solution supported on $I$.

Write $M=M_0+XM_1$ for the basis columns. On the space $V$ of Lemma~\ref{com:source} for $M(S)w=0$ the successor is unique. Indeed, choose a nonsingular square submatrix using all columns of $M$ and let $g$ be its determinant. The adjugate identity gives $g(S)w=0$. A nonzero successor of zero in $V$ could follow arbitrarily many zeros, whereas $\deg g$ initial zeros force $w=0$. Equivalently $M_1$ is injective on $V$.

Let $T_0$ denote this update. Its images of $V$ stabilize at a space $U$ after at most $\dim V-\dim U$ shifts. On $U$ the update is invertible and
\[
 M_1 U=M_1 T_0U=M_0 U\subseteq\im G_0\cap\im G_1.
\]
Injectivity now gives $p=\dim U\le b$, and $\dim V\le |I|$ gives the shift bound. Take $T=T_0|_U$ in a rational basis and let $C$ embed this basis in the full space. Both summands of $v$ solve the identities. Substitution gives $L_i=H_{i,0}C+H_{i,1}CT$ and $Q_i=H_iP$ for $H_i=H_{i,0}+XH_{i,1}$. In particular the unit equation gives $(X-1)P_e=0$ and $C_eT=C_e$, so the unit equals $C_e a_0$ throughout. Empty bases are allowed.

For a definite chart, evaluate $G$ at integers from zero to the smaller matrix dimension. The maximum rank is generic by the degree bound on minors. At the first maximizing sample take pivot columns in index order; use reduced echelon bases throughout. Interpolating signed minors and removing common factors takes polynomial bit time by Section~\ref{sec:real}. Clearing one denominator bounds the bit lengths of powers of $T_0$ through $\dim V$ by a polynomial.
\end{proof}

For each scalar stream $y$ with last lag $k$, store the window $y^{(0)},\ldots,y^{(k)}$. Opposite rows impose $(y^{(j)})'=y^{(j+1)}$ for $j<k$, so $y^{(j)}(n)=y(n+j)$. Only the first $k$ slots occur as successor coordinates in these equations. This will bound degrees independently of coefficient heights and field degrees.

\subsection{Rounding with a Positive Margin}

A marked slack need not stay away from zero, or even be positive at consecutive times. We first replace the run to obtain room for rounding. We will then need to vary the autonomous seed without losing that room.

\begin{lemma}\label{lem:margin}
For a homogeneous system $s=H(S)y\ge0$ of polynomial rows with real algebraic coefficients, one can compute a rational $0<\rho<1$, a set $F$ of rows and one feasible real execution with $s_i(n)\ge\rho^n$ on $F$ at every time. Let $\tilde\kappa=\kappa(\widetilde H)$ for the window pencil $\widetilde H$ of this system. The modes of this execution have positive real algebraic rates and polynomial degrees at most $\max(0,\tilde\kappa-1)$. On every feasible execution all slacks outside $F$ vanish from time $\tilde\kappa$ on.
\end{lemma}
\begin{proof}
Extend $s$ by zero entries for the window equations. In each primitive circuit identity of $\widetilde H$, write the nonzero coefficients as $\ell_i(t)=a_i t^{m_i}+\sum_{j>m_i}a_{ij}t^j$, where $a_i\ne0$ and $m_i\le\tilde\kappa$ by the circuit bound following~\eqref{real:shared}. Choose rational $0<\rho<1$ so small that for all these finitely many polynomials
\[
          \sum_{j>m_i}|a_{ij}|\rho^{j-m_i}<|a_i|.
\]
This fixes each sign on $(0,\rho]$ and will also force vanishing, not just summability.

Apply Lemma~\ref{real:cut} with $r_0=\rho$, including the cuts between $\rho$ and $1$, and process the endpoint $\rho$. The removed rows $F$ have the simultaneous margin; opposite window rows cannot be removed. Interval modes have degree zero and endpoint modes degree at most $\tilde\kappa-1$ by~\eqref{real:pole}, unchanged by shifting and scaling.

Each survivor belongs to a positive circuit of survivors, since the interval step retains their union and no coefficient vanishes at $\rho$. Orient it with $a_i>0$. On any feasible run, $U_i=\sum_{n\ge0}\rho^{-n}s_i(n+m_i)$ is finite by Lemma~\ref{real:cut}. In the weighted sum of $\sum_i\ell_i(S)s_i=0$, each further shift drops nonnegative terms and contributes a power of $\rho$. Hence
\[
  \sum_i a_i U_i\le \sum_i\sum_{j>m_i}|a_{ij}|\rho^{j-m_i}U_i.
\]
Our strict bounds force every $U_i=0$, so $s_i$ vanishes from $m_i\le\tilde\kappa$ on.
\end{proof}

\paragraph{Directions of extendible initial states.}
Only the autonomous track and marked rows of~\eqref{eq:chart} matter here. Allow any system
\[
        a'=Ta,\qquad s_i=L_i a+Q_i(S)u\ge0\quad(i\in J)
\]
with $T\in\Q^{p\times p}$ invertible and real algebraic row data. Opposite rows may constrain $u$. Restrict $a$ to a $T$-invariant real subspace $W$ given by linear equations with real algebraic coefficients.
Let $C_W$ be the cone of seeds with infinite real continuations in $W$. We need only $L=\operatorname{span}_{\R}C_W=C_W-C_W$. Shifting gives $TC_W\subseteq C_W$, hence $TL=L$ by invertibility, but need not give $TC_W=C_W$.

\begin{lemma}\label{lem:directions}
For an eigenvalue $\lambda$ of $T$ let $\mathcal E_\lambda=\ker_{\C}((T-\lambda I)^p)$ be its generalized eigenspace. Given a linear form $\ell$ with complex algebraic coefficients, one can test whether it is nonzero on $L_{\C}\cap\mathcal E_\lambda$ by a real nontermination query. Here the subscript $\C$ denotes complexification. One can compute real algebraic equations for $L$ and feasible real runs in $W$ whose seeds span $L$. These runs have effectively evaluable algebraic coordinates and grow at most exponentially.
\end{lemma}
\begin{proof}
A direction in the span need not itself be feasible. We ask for a real
center $(b,u_b)$ whose slacks dominate a complex perturbation $(z,u_z)$.
To test the direction by a weak inequality throughout a run, remove the
factor $\lambda^n$ from the perturbation and $r^n$, $r=|\lambda|$, from the center. The query is
\begin{equation}\label{com:probe}
 \begin{gathered}
 b'=Tb/r,\quad b\in W,\qquad z'=Tz/\lambda,\quad z\in W_{\C}\cap \mathcal E_\lambda,\\
 \Re(\ell z)\ge1,\qquad \beta_i\ge |\Re\zeta_i|+|\Im\zeta_i|\quad(i\in J),
 \end{gathered}
\end{equation}
where $\beta_i=L_i b+Q_i(rS)u_b$ and $\zeta_i=L_i z+Q_i(\lambda S)u_z$.
In particular lag $j$ of the perturbation carries $\lambda^j$, including its phase.
Splitting real and imaginary parts and taking all four sign pairs gives weak real linear rows. With windows, Theorem~\ref{thm:real} applies.

Given a solution, restore the factors on both tracks of each pair:
\[
 Y(n)=r^n(b(n),u_b(n)),\qquad Z(n)=\lambda^n(z(n),u_z(n)).
\]
These satisfy the original dynamics with outputs $r^n\beta_i(n)$ and $\lambda^n\zeta_i(n)$. Since the first bounds the modulus of the second, $Y\pm\Re Z$ and $Y\pm\Im Z$ are four feasible real runs in $W$. Half-differences of their seeds put
$\Re z_0,\Im z_0$ in $L$, and $\Re(\ell z_0)\ge1$. Taking a modal solution
gives these runs effectively. Before restoring the factors all bases are
positive real; afterwards the runs still grow at most exponentially.

Conversely, let $v\in L_{\C}\cap\mathcal E_\lambda$ with $\ell v\ne0$.
Write $\Re v,\Im v$ as differences of feasible seeds and choose their four full extensions $Y_1,\ldots,Y_4$. Put
\[
 Y=\sum_jY_j,\qquad Z=Y_1-Y_2+\mathrm{i}(Y_3-Y_4).
\]
Nonnegativity gives $s_i(Y)\ge |\Re s_i(Z)|+|\Im s_i(Z)|$ pointwise. The autonomous part of $Z$ is $T^n v$, so after removing $\lambda^n$ the form $\ell$ gives a polynomial
\[
 g(n)=\lambda^{-n}\ell T^n v
     =\sum_{j=0}^{p-1}\binom{n}{j}\lambda^{-j}\ell(T-\lambda I)^j v,
 \qquad g(0)\ne0.
\]
Choose $\gamma\in\C$ making the leading coefficient of $\gamma g$ real and at least two. Use
\[
 (b,u_b)(n)=2|\gamma|r^{-n}Y(n),\qquad
 (z,u_z)(n)=\gamma\lambda^{-n}Z(n).
\]
Rotation increases the sum of absolute real and imaginary parts by at
most a factor of two. Thus the dynamics and domination hold everywhere,
and $\Re(\gamma g(n))\ge1$ eventually. Shifting the \emph{scaled} streams
together to this suffix gives $\Re(\ell z)\ge1$ at every time without prescribing a start.

Finally $TL=L$ implies
\[
 L_{\C}=\bigoplus_\lambda (L_{\C}\cap\mathcal E_\lambda)
\]
since the primary projections are polynomials in $T$. In each summand start with the zero space.
Test a basis of the annihilator of the current space in $\mathcal E_\lambda^*$, extending the forms to ambient coordinates.
A successful query supplies a new $z_0$ outside the current space; adjoin it and repeat.
If all tests fail, the space is the whole summand. At most $p$ successes suffice.
The four runs per success together have seeds spanning $L$ by the half-differences above, giving its equations by algebraic linear algebra.
\end{proof}

\paragraph{Rounding a shared sequence.}

\begin{lemma}\label{lem:rounding}
Suppose a real run of~\eqref{eq:chart} has $a_0\in K^p$ for a subfield $K\subseteq\R$ and satisfies $s_i(n)\ge\eta\delta^n$ for all $i\in J$ and $n\ge0$, with $\eta>0$ and $0<\delta<1$. Keeping the autonomous track exact, one can replace the free stream by a dyadic stream and obtain a $K$-valued execution of the original loop. The construction is effective given an explicitly embedded number field $K$, the seed, an effectively evaluable real algebraic free stream and positive rational lower bounds for $\eta,\delta$. In this case, if the reference streams grow at most exponentially, the coordinates in any fixed basis of $K$ over $\Q$ have numerators and denominators of $O(n+1)$ bits at time $n$ for fixed data.
\end{lemma}
\begin{proof}
Write $Q_i(X)=\sum_j Q_{ij}X^j$ and $C_*=1+\max_{i\in J}\sum_j\|Q_{ij}\|_1$. Choose integers $b,g\ge0$ with $2^{-b}<\eta/(2C_*)$ and $2^{-g}\le\delta$. Round each $u(t)$ once to the nearest vector on the mesh $2^{-b-gt}$, using a fixed tie rule. All windows use that same vector. Since lags are forward, the error in row $i$ at time $n$ is at most
\[
 \sum_j\|Q_{ij}\|_1\frac{\eta\delta^{n+j}}{2C_*}<\tfrac12\eta\delta^n.
\]
The chart preserves all identities for arbitrary inputs. With $T^na_0$ unchanged, the reconstructed $v_n$ lies in $K^{d+1}$ and its constant unit is positive. Divide by that unit. For the effective construction each output requires only finitely many algebraic comparisons and operations. If the margin starts at time $n_0$, restart with $T^{n_0} a_0$ and prefactor $\eta\delta^{n_0}$.

The linear mesh exponent and exponential growth give linear bit lengths for the dyadic entries. In a fixed basis of $K/\Q$, $T$ acts separately on each rational component. Clearing one denominator of $T$ gives component denominators dividing a fixed integer times an $n$th power, and numerators at most exponential in $n$. Reconstruction and division by the fixed unit are fixed rational linear maps on finitely many such components and lags.
\end{proof}

\subsection{Verification and Reconstruction of an Execution}

Moving to a rational seed may introduce conjugate modes absent from a real witness. The certificate specifies a leading term for each marked slack. At each exponential base, a single vector polynomial for the free input must cancel all terms growing strictly faster than the specified leading terms in their respective rows. At the same modulus and degree, the positive leading coefficient can absorb small oscillations.

\paragraph{Certificate format.}
For $q=0$ the verifier accepts just the empty certificate, which specifies the zero execution. Suppose henceforth that $q>0$. From the branch bits compute~\eqref{eq:chart} by Lemma~\ref{com:minor}. With $p$ autonomous coordinates and $f$ free streams, write $\tau_j$ for the last lag of stream $j$ in the marked rows, zero if absent. Set
\[
 \tau=\max(0,\tau_1,\ldots,\tau_f),\qquad Q_i(X)=\sum_{\nu=0}^\tau Q_{i\nu}X^\nu,
 \qquad H=3\Bigl(p+\sum_{j=1}^f \tau_j\Bigr).
\]
Only the autonomous coordinates and the first $\tau_j$ slots of each window occur as successor coordinates. Thus $H$ bounds the rank of the matrix of successor coefficients even in~\eqref{com:probe}, with one real center and two real copies for the perturbation. Since $p,f\le d+1$ and $\tau\le d+2$, we have $H\le3(d+1)(d+3)$.

Write $F_\xi=\Q(\xi)$ at the indicated embedding. The certificate $F$ has four parts; polynomial arrays include trailing zeros.
\begin{center}
\begin{tabular}{@{}l@{\quad}p{0.72\linewidth}@{}}
\hline
Part & Data and size \\ \hline
Branch & $q$ bits in input order: $1$ imposes equality, $0$ marks the row. Always impose $e'=e$ and mark $e\ge0$. \\
Rates & A strictly increasing list of at most $|J|$ positive real algebraic numbers. Every entry must be used. \\
Leading terms & For each $i\in J$, including the marker, a rate index specifying $r_i$ and an integer $0\le k_i\le H$. \\
Local vectors & At each listed $r$, a seed $d_r\in F_r^p$ and $H+1$ vectors in $F_r^f$ giving the coefficients of the free input polynomial $U_r^*$ in the binomial basis. \\ \hline
\end{tabular}
\end{center}
Encode a rate by a dense primitive irreducible integer polynomial and a rational isolating interval. Use power-basis coordinates for field elements. The verifier finds the full spectrum of $T$, using isolating rectangles for nonreal roots. It processes each base in
\[
                 \Xi=\operatorname{spec}(T)\cup\{r_i:i\in J\}
\]
once, even when a listed rate is an eigenvalue. Unlisted eigenvalues require no supplied vectors.

\paragraph{Joint cancellation at one base.}
Fix $\xi\in\Xi$. For an eigenvalue let $\Pi_\xi$ project onto the generalized eigenspace
$\mathcal E_\xi$ of Lemma~\ref{lem:directions} along the others. This requires only $F_\xi$: write
$\det(XI-T)=(X-\xi)^m g(X)$ with $g(\xi)\ne0$. By B\'ezout, compute a polynomial
equal to one modulo $(X-\xi)^m$ and zero modulo $g$; evaluating it at $T$ gives $\Pi_\xi$.
Since $T$ is invertible, the binomial formula gives
\begin{equation}\label{rat:aut}
 D_\xi(a;n)=\sum_{j=0}^{p-1}\binom{n}{j}\xi^{-j}(T-\xi I)^j\Pi_\xi a,
 \qquad T^n\Pi_\xi a=\xi^n D_\xi(a;n).
\end{equation}
Off the spectrum set $\Pi_\xi=0$ and $D_\xi=0$. For a seed $a$ and free input $\xi^n U(n)$, where
$U(n)=\sum_{j=0}^H\binom{n}{j}u_j$, the row polynomial multiplying $\xi^n$ is
\begin{equation}\label{rat:row}
 h_{i,\xi}(a,U;n)=L_i D_\xi(a;n)
                  +\sum_{\nu=0}^\tau \xi^\nu Q_{i\nu}U(n+\nu).
\end{equation}
Write $[j]$ for the coefficient of $\binom{n}{j}$, suppressing the argument $n$. Compare pairs lexicographically, modulus first, and impose
\begin{equation}\label{rat:cancel}
 [j]h_{i,\xi}(a,U_\xi)=0
 \qquad\bigl(i\in J,\ 0\le j\le H,\ (|\xi|,j)>(r_i,k_i)\bigr).
\end{equation}
The strict comparison matters. The recurrence $z_{n+2}=2z_n$ with $z_n\ge1$ admits $z_{2m}=z_{2m+1}=2^m$. Cancelling the tied term at $-\sqrt2$ would force $z_1=\sqrt2\,z_0$, excluding every guarded rational start.

Stack~\eqref{rat:cancel} as
\[
                  A_\xi a+B_\xi\mathbf u_\xi=0,
\]
where $\mathbf u_\xi$ contains the $f(H+1)$ coefficients of a \emph{single} $U_\xi$.
Eliminating it row by row could admit incompatible inputs. Instead let $N_\xi$ have rows
forming a basis for the left kernel of $B_\xi$ over $F_\xi$. The equations
$N_\xi A_\xi a=0$ express joint solvability. For a \emph{rational} seed we can
equate each power-basis component separately. Write $R_\xi$ for the resulting rational matrix and put
\[
                   V=\bigcap_{\xi\in\Xi}\ker_{\R}R_\xi .
\]
At a listed rate $r$, require $d_r\in V$, $\Pi_r d_r=d_r$ and~\eqref{rat:cancel} for $(d_r,U_r^*)$. Test also
\begin{equation}\label{rat:positive}
 [k_i]h_{i,r}(d_r,U_r^*)\ge1 \qquad (i\in J\text{ with }r_i=r).
\end{equation}
One positive scaling of the pair $(d_r,U_r^*)$ suffices to turn strict positivity into this normalization.

\noindent\begin{minipage}{\linewidth}
\smallskip\hrule\smallskip
\textbf{Procedure $\mathsf{Check}_{\Q}(P,F)$}\quad Reject on any failed check.
\begin{enumerate}
\setlength{\itemsep}{1pt}
\item Read the branch, compute the chart~\eqref{eq:chart} and $H=3(p+\sum_j \tau_j)$. Check all four parts, including encodings, dimensions, embeddings, rate order and use, indices and degrees.
\item Form $\Xi$ from all roots of $\det(XI-T)$ and the listed rates, without duplicates.
\item For each $\xi\in\Xi$, stack~\eqref{rat:cancel} using~\eqref{rat:aut} and~\eqref{rat:row}. Eliminate the shared free coefficients by the left kernel and expand in the power basis to obtain $R_\xi$. Set $V=\bigcap_\xi\ker_{\R}R_\xi$.
\item For each listed $r$, check $d_r\in V$ and $\Pi_r d_r=d_r$, with $\Pi_r=0$ off the spectrum. Check~\eqref{rat:cancel} and~\eqref{rat:positive} on $(d_r,U_r^*)$.
\item Accept. No initial state, cutoff or rounding precision is required.
\end{enumerate}
\hrule\smallskip
\end{minipage}

\begin{proposition}\label{rat:sound}
For every loop $P$ of bit length $N$ and every string $F$ of length $L$,
the verifier $\mathsf{Check}_{\Q}(P,F)$ above takes $\poly(N+L)$ bit operations.
If it accepts, one can compute from $P,F$ the terms of a single sequence $x^F:\N\to\Q^d$
such that $Ax^F_n+Bx^F_{n+1}\ge h$ for every $n\in\N$. For fixed $P,F$, the numerators and denominators at time $n$ have $O(n+1)$ bits.
\end{proposition}
\begin{proof}
\emph{Verification cost.}
Check declared lengths against the explicit arrays before using them.
After clearing denominators, dense factorization over $\Q$~\cite[Theorem~3.6]{lll}
and complex root isolation with multiplicities and refinement~\cite[Theorem~5]{msw}
check the embeddings and recover the spectrum in polynomial bit time. To compare moduli, use
\[
                \Delta(t)=\det(t^2 I_{p^2}-T\otimes T).
\]
For each eigenvalue $\xi$, $|\xi|$ is a root since $\xi\bar\xi$ is an eigenvalue of $T\otimes T$.
Refine the isolator of $\xi$ to identify this positive root among the distinct roots of $\Delta$.
The separation bound of Lemma~\ref{real:samples} makes polynomially many bits of precision sufficient.
Comparison with a listed rate is now a univariate root comparison, including equality.

All remaining calculations use one field at a time. The B\'ezout solve, powers in~\eqref{rat:aut} and shifts
$\binom{n+\nu}{j}=\sum_{\ell=0}^j\binom{\nu}{j-\ell}\binom{n}{\ell}$
have polynomial dimensions and exponents. Clearing common denominators in powers and applying the minor and field bounds of Lemma~\ref{real:samples} to the successive solves (projection, free coefficients, rational kernel) gives polynomial bit lengths. The same arithmetic works at complex embeddings for equality; signs are tested only at the specified real embeddings. Thus the bit cost is polynomial in $N+L$.

\emph{Which perturbations lift?}
For $a\in\Q^p$ the component test above gives
\begin{equation}\label{rat:kernel}
 a\in V\quad\Longleftrightarrow\quad
 \forall\xi\in\Xi\ \ \exists\mathbf u_\xi\in F_\xi^{f(H+1)}:
                      A_\xi a+B_\xi\mathbf u_\xi=0.
\end{equation}
For these rational seeds, solvability over $\C$ is equivalent by rank.
For real seeds in $V$ we need only complex solutions: solve on a rational basis of $V$ and extend by real linearity.
This gives continuous lifts $a\mapsto\mathcal L_\xi(a)$ to free polynomials on $V$.
Take real lifts at real bases and conjugate lifts at conjugate nonreal bases, which have the same forbidden pairs $(i,j)$ in~\eqref{rat:cancel}.

The space $V$ is invariant. Replacing $(a,U_\xi(n))$ by $(Ta,\xi U_\xi(n+1))$
replaces $h_{i,\xi}(n)$ by $\xi h_{i,\xi}(n+1)$. In each row~\eqref{rat:cancel} requires
vanishing, a degree bound or nothing, all preserved by this shift.
Hence $T$ preserves the rational points of $V$ by~\eqref{rat:kernel}.
A rational basis and invertibility give $TV=V$, so every primary projector preserves $V_{\C}$.

\emph{One seed for all the rows.}
Put $a^*=\sum_r d_r\in V$, summing over the listed rates, and set $U_\xi^*=0$ elsewhere.
By the projector checks, $\Pi_r a^*=d_r$ at each listed rate, and all unassigned spectral projections vanish.
Thus the local tests hold together at $a^*$: the assigned coefficients are at least one,
the faster ones vanish, and all tied coefficients at other bases vanish since those bases are negative or nonreal and hence unlisted.

For $a\in V$ take
\[
 U_\xi=U_\xi^*+\mathcal L_\xi(a-a^*),\qquad
 c_{i,\xi,j}=[j]h_{i,\xi}(a,U_\xi).
\]
The lifts preserve every cancellation \emph{exactly}. By continuity the finitely many strict gaps
\begin{equation}\label{rat:gap}
 \gamma_i:=c_{i,r_i,k_i}-
   \sum_{\substack{\xi\in\Xi,\ |\xi|=r_i\\ \xi\ne r_i}}
             |c_{i,\xi,k_i}|>0 \qquad(i\in J)
\end{equation}
hold in a relative neighborhood of $a^*$ in $V$. Enumerate rational combinations of a rational basis of $V$ and test~\eqref{rat:gap} by algebraic comparisons. Density guarantees a single rational $a$ passing every test.

Use $T^n a$ and $u(n)=\sum_{\xi\in\Xi}\xi^n U_\xi(n)$ as reference streams.
The latter is real by complex conjugation but need not be rational: only the autonomous orbit
must already have the conjugacies of a rational seed. In particular the positive local witnesses need not be Galois conjugate. Irrespective of phase, the leading terms in row $i$ together contribute at least $\gamma_i r_i^n\binom n{k_i}$.

Choose rational $0<\delta<\min(1,\min_i r_i)$. The suffix estimates of Section~\ref{sec:real}, applied also to $\delta^n$ as a slower term, give a common $n_0$ beyond which each slack is at least $\delta^n$. Restart with $T^{n_0}a$ and apply Lemma~\ref{lem:rounding} with $K=\Q$ and $\eta=\delta^{n_0}$. These finite sums of modes grow at most exponentially, giving the asserted bit bound for $x^F$. The seed search, cutoff and any composita used here are outside the verifier.
\end{proof}

\paragraph{A certificate for the strip.}
Take~\eqref{eq:strip} with $c=8$. Order the five inequalities as $x\ge1$, $x'-y\ge0$, $y-x'\ge0$, $y'+y-4x\ge0$ and $4x-y-y'\ge-8$. The branch is $(0,1,1,0,0)$. At the first maximizing sample $X=0$ the pivot columns are $y,e$, so write $w=x$ for the free stream and reserve $u$ for the residual in~\eqref{eq:strip}. The chart is
\[
  T=(1),\quad (x,y,e)=(w,Sw,a),\quad u=\psi(S)w,\quad
  (s_i)_{i\in J}=(w-a,u,8a-u,a),
\]
where $\psi(X)=X^2+X-4$. Thus $p=f=1$, $\tau_1=2$ and $H=9$. List $1$ and $r$ using $X-1$ on $(0,3/2)$ and $\psi$ on $(3/2,2)$, respectively. The four leading pairs in marked order are $(r,0),(1,0),(1,0),(1,0)$. The local vectors and resulting constant row coefficients are
\[
\begin{array}{c|cc|rrrr}
 \xi & d_\xi & U_\xi^* & [0]h_{1,\xi} & [0]h_{4,\xi} & [0]h_{5,\xi} & [0]h_{\circ,\xi} \\ \hline
 1 & 1 & -2 & -3 & 4 & 4 & 1 \\
 r & 0 &  4 &  4 & 0 & 0 & 0
\end{array}
\]
The other nine coefficients of each free polynomial are zero. Here $\Xi=\{1,r\}$ and $V=\R$: the zero free polynomial solves the faster-term equations for every seed at both bases. For the supplied vectors, $\psi(r)=0$ cancels the fast term in both residual rows. The $-3$ is slower than the assigned term in row one. All four assigned coefficients are at least one. Thus the verifier accepts even though the center $x_n=4r^n-2$ still needs rounding. Appendix~\ref{app:certs} contrasts this with incompatible cancellations.

\subsection{Existence of Polynomial-Size Certificates}

The seed of a rational execution may have unknown bit length. We use the space spanned by its shifts to prove feasibility, but include neither the seed nor this space in the certificate.

\begin{proposition}\label{rat:complete}
There is a polynomial $b$ such that every loop $P$ of bit length $N$ with
$\NT_{\Q}(P)$ admits an accepting certificate of length at most $b(N)$.
Consequently rational nontermination is in $\NP$ and universal rational termination is in $\coNP$.
\end{proposition}
\begin{proof}
Take the tail equality branch of a rational execution with unit one. Represent a suffix by~\eqref{eq:chart} with rational seed $a_0$ and put
\[
                 W=\operatorname{span}_{\R}\{T^j a_0:j\ge0\}.
\]
This rational invariant space equals the span $L$ of its extendible seeds: every generator starts a suffix. Each marked row is positive infinitely often.

\emph{Choosing leading terms that allow perturbations.}
Apply Lemma~\ref{lem:margin} with $a\in W$. The given suffix excludes eventual vanishing of any marked row,
so take a modal run with all marked slacks at least $\rho^n$. For each successful query of Lemma~\ref{lem:directions}
in $W$, add its center with the factor $|\lambda|^n$ restored. Keep the perturbations separate.
Their seeds $z_0$ form bases of $W_{\C}\cap\mathcal E_\lambda$ for the respective eigenvalues.

Call the sum $Y$ and its seed $a^c\in W$. All bases of $Y$ are positive real. For each window pencil $\widetilde H$ used in the margin construction or in~\eqref{com:probe}, $\kappa(\widetilde H)$ is at most the rank of its successor matrix, hence at most $H$. The equations for $W$ use only current coordinates. Thus Lemma~\ref{lem:margin} and Theorem~\ref{thm:real} bound the degrees in both constructions by $H$, independently of the heights of the equations for $W$. Choose $(r_i,k_i)$ from the leading term of each slack $s_i^Y$, whose leading coefficient is positive. Form $\Xi$ and $V$ for these choices.

\emph{Why $W\subseteq V$.}
Consider one successful query at $\lambda$ with seed $z_0$. Before restoring the factors, $z(n)=\lambda^{-n}T^n z_0=D_\lambda(z_0;n)$ is polynomial. If $U$ is the polynomial at base one in $u_z$ (zero if absent), the base-one part of $\zeta_i$ in~\eqref{com:probe} is exactly $h_{i,\lambda}(z_0,U;n)$ by~\eqref{rat:row}. Since $Y$ includes this query's center and all other summands have nonnegative slack,
\[
          |\lambda|^n|\zeta_i(n)|\le |\lambda|^n\beta_i(n)\le s_i^Y(n).
\]
If $[j]h_{i,\lambda}(z_0,U)\ne0$, the leading pair of $\zeta_i$ is at least $(1,j)$. All its bases are positive real, so division by its leading scale gives a nonzero limit even for complex coefficients. Thus $|\zeta_i(n)|$ eventually dominates a positive multiple of $\binom nj$. Comparing with $s_i^Y(n)=O(r_i^n\binom n{k_i})$ gives $(|\lambda|,j)\le(r_i,k_i)$. The same $U$ solves~\eqref{rat:cancel} in every row.

The successful seeds span $W_{\C}\cap\mathcal E_\lambda$, so by linearity the equations are solvable over $\C$ throughout that space. For rational $a\in W$, the projector preserves $W_{\C}$ and~\eqref{rat:aut} uses only $\Pi_\lambda a$. Solvability for $a$ thus follows and descends by rank to $F_\lambda$. Off the spectrum the zero polynomial suffices. Applying~\eqref{rat:kernel} to a rational basis of $W$ proves the inclusion.

\emph{Local positivity.}
At each listed $r$ take $d_r=\Pi_r a^c\in W\subseteq V$ and the free polynomial of $Y$ at $r$, using zero for absent components. These reproduce the $r$-part of every slack by uniqueness of modal expansions: a high enough power of $S-r$ kills that mode and is invertible on all other bounded-degree modes. Thus~\eqref{rat:cancel} holds and scaling gives~\eqref{rat:positive}. This proves real feasibility, not yet a size bound.

\emph{Short rates and vectors.}
Fix the assignments, degrees and weak order of listed rates and spectral moduli. At a listed rate $t$ outside the spectrum the seed is zero. With the forbidden pairs fixed, the local tests reduce to a standard-form system $M(t)y=b$, $y\ge0$, of polynomial size in $N$ alone: by~\eqref{rat:row} its entries have degree at most $\tau$ and use binomial shifts through lag $\tau$ and degree $H$.

Cut $[0,\infty)$ at zero, at the positive roots of all nonzero minors of the augmented matrices of these systems and at the positive roots of $\Delta$ from Proposition~\ref{rat:sound}. Keep rates on cuts and replace the others in order by distinct rational samples in the same intervals. The determinant bounds of Section~\ref{sec:real} and Lemma~\ref{real:samples} give short encodings even for exponentially many cuts. Feasibility persists by Lemma~\ref{real:basis}. The cuts preserve even ties with nonreal spectral moduli. Thus the tests at eigenvalues are unchanged, and other bases impose no seed restriction, so $V$ is unchanged.

The characteristic polynomial already gives short encodings for the eigenvalues. The one-field eliminations in Proposition~\ref{rat:sound} now give polynomial-size rational equations for $V$ in terms of $N$. Include these and $\Pi_r d_r=d_r$ in each local system. Lemma~\ref{real:samples} supplies short $(d_r,U_r^*)$ in $\Q(r)$. There are at most $|J|$ listed rates and at most $p+|J|$ bases in all. Thus a polynomial $b(N)$ bounds the entire certificate; the verifier need not enumerate the cuts.

Guessing at most $b(N)$ bits and applying Proposition~\ref{rat:sound} proves the rational clause of Theorem~\ref{thm:endpoints}. Universal termination is the complement.
\end{proof}

\section{Nontermination over Subfields of the Reals}\label{sec:fields}

The modes of Theorem~\ref{thm:real} give one number field that suffices.
A field missing some of those modes may support a different execution.
We seek a finite list that works simultaneously for every subfield $D\subseteq\R$,
without access to $D$ during construction. The transition coefficients remain rational.
Containment refers to the specified embeddings: each listed field lies in
$\R$ but need not be totally real.

\subsection{A Finite Family of Number Fields}

In a branch of~\eqref{eq:chart} with $a\in W$, let $L$ be the span of extendible seeds from Lemma~\ref{lem:directions}. Every $a_n$ of a feasible track belongs to $L$ because it starts a suffix. The key is to retain all $D$-valued tracks by considering only finitely many intersections with $D$.

\begin{lemma}\label{fld:intersection}
Let $E/\Q$ be a finite Galois extension in $\C$ containing the coefficients
of equations $A_L a=0$ for $L\subseteq\R^p$. For each intermediate
field $K\subseteq\R$ of $E/\Q$ one can compute a basis of $U_K=\operatorname{span}_{\R}(L\cap K^p)$ consisting of vectors in $K^p$. If $D\subseteq\R$ is any subfield and $K=E\cap D$, then
\begin{equation}\label{fld:preserve}
                  U_K\cap D^p=L\cap D^p.
\end{equation}
Moreover, $TL=L$ for the rational invertible $T$ of~\eqref{eq:chart}
implies $TU_K=U_K$.
\end{lemma}
\begin{proof}
Expand $A_L=\sum_\nu\gamma_\nu A_\nu$ in an $E/K$-basis, with $A_\nu$ over $K$.
On $K^p$ the equations are exactly $A_\nu a=0$ for all $\nu$.
The stacked matrix has a kernel basis over $K$ spanning its real kernel,
which is therefore $U_K$. Both $T$ and $T^{-1}$ preserve $L\cap K^p$,
hence also this span.

For $K=E\cap D$, the Galois correspondence for the compositum gives
\[
 \operatorname{Gal}(ED/D)\simeq\operatorname{Gal}(E/K),\qquad [ED:D]=[E:K].
\]
Indeed the restriction image fixes exactly $E\cap D$ in $E$ since $ED/D$ is Galois.
The $D$-span of the $\gamma_\nu$ is $ED$ (it is a finite-dimensional domain), so the degree equality makes them a $D$-basis.
The same component equations are therefore exact on $D^p$, proving~\eqref{fld:preserve} even for transcendental extensions.
\end{proof}

Normality matters. The cubic $X^3-4X+1$ has no rational root and has discriminant $229$,
positive and nonsquare. Two distinct roots $\alpha,\beta$ generate distinct
real cubic fields since together they generate the degree-six splitting field.
Their intersection is $\Q$. Yet $(1,\alpha,\alpha^2)$, injective on $\Q^3$,
annihilates $(\beta^2-4,\beta,1)^\top$ by the divided difference of the cubic.
Expanding over the intersection using only $\Q(\alpha)$ would therefore lose
a solution over $\Q(\beta)$.

\begin{theorem}\label{thm:fields}
From the closed rational relation $P$ one can compute a finite list of
number fields $K_j\subseteq\R$ with specified embeddings, each with an algorithm producing one infinite
execution in that field. For each entry the coordinates at time $n$, expressed in a fixed rational basis of the field, have numerators and denominators of $O(n+1)$ bits. Simultaneously for all subfields $D\subseteq\R$,
\begin{equation}\label{fld:criterion}
 \NT_D(P)\quad\Longleftrightarrow\quad
        K_j\subseteq D\text{ for some table entry }K_j .
\end{equation}
\end{theorem}
\begin{proof}
\emph{Restricting the seed space.}
For each tail equality branch start at $(W,K_0)=(\R^p,\Q)$.
At a node $(W,K_0)$ compute $L$ and spanning runs by Lemma~\ref{lem:directions}.
Take the normal closure $E$ over $\Q$ of the field generated by $K_0$ and the coefficients of equations for $W,L$.
Keep the given embedding in $\C$; $E$ itself need not be real.

Enumerate the intermediate fields of $E/\Q$ by intersections of principal subfields~\cite[Theorems~2.1 and~2.8]{vanhoeij}.
Retain those $K$ containing $K_0$ and lying in $\R$, testing both conditions on embedded bases.
For each compute $U_K$ by Lemma~\ref{fld:intersection}.
If $U_K=L$ (including $L=0$), stop at a leaf. Otherwise recurse at $(U_K,K)$. Dimension strictly drops since $U_K\subsetneq L\subseteq W$. Recomputing the span is essential: by invariance the new feasible seeds are $C_W\cap U_K$, which need not span $U_K$.

\emph{Which branch retains a given run?}
Given a $D$-execution, take its tail equality branch and represent a suffix over $D$ by Lemma~\ref{com:minor}.
Whenever $K_0\subseteq D$ and the track lies in $W$, the candidate $K=E\cap D$ retains every $a_n$ by~\eqref{fld:preserve}. Thus this run reaches a leaf with $K\subseteq D$ and each marked row still positive infinitely often.

\emph{Producing a run at a leaf.}
Apply Lemma~\ref{lem:margin} to the homogeneous system $a'=Ta$, $a\in W$, $s_i\ge0$ for $i\in J$, including the current restriction when choosing $\rho$. Discard the leaf if any marked row, including the unit, is forced to vanish eventually. This cannot discard the leaf just reached by a $D$-execution.

Otherwise take the resulting run $Y^*$ with all marked slacks at least $\rho^n$ and seed $d^*\in L$. We cannot round $d^*$ directly: a nearby seed might have no continuation. Instead choose runs $Y^1,\ldots,Y^m$ from Lemma~\ref{lem:directions} whose seeds $d_1,\ldots,d_m$ form a basis of $L$. The runs $Y^*+\sum_j t_jY^j$ preserve the margin on the relatively open set of seeds
\begin{equation}\label{fld:open}
          d^*+\left\{\sum_{j=1}^m t_jd_j:t_j>0\right\}\subseteq L .
\end{equation}
Since $L=U_K$, rational combinations of its basis in $K^p$ are dense in $L$. Enumerate them until one belongs to~\eqref{fld:open}, solving for the unique $t_j$ by algebraic linear algebra. This includes the empty sum for $L=0$.

The chosen seed $a_0$ gives $T^n a_0\in K^p$. The free stream need not lie in $K$: it is effectively algebraic at each time and grows at most exponentially by Lemmas~\ref{lem:margin} and~\ref{lem:directions}. Apply Lemma~\ref{lem:rounding} with $\eta=1$, $\delta=\rho$ and record $K$ with the resulting generator. This gives the linear bit bound. Every recorded field suffices by inclusion, and the coverage argument proves necessity.
\end{proof}

The table is empty exactly when there is no real execution. Exact inclusion tests remove duplicates and strict supersets; abstractly isomorphic fields at distinct embeddings need not coincide.

\paragraph{Restriction to rational seeds.}
For any system of Lemma~\ref{lem:directions}, follow only $K=\Q$ in the restriction step and omit the margin test. Expansion over $\Q$ suffices without subfield enumeration. The resulting rational invariant space $L$ contains every rational feasible seed and is spanned by feasible real seeds whose orbits stay in $L$. For instance, $a\ge0$ with $a'=a$ has feasible seeds $[0,\infty)$ but span $\R$.

\subsection{Detecting a Real Algebraic Number}

\begin{proposition}\label{fld:detector}
Given a real algebraic number $\alpha$ with a specified embedding, one can
construct a deterministic rational update with a closed rational polyhedral
guard such that, for its relation $P_\alpha$ and every subfield $D\subseteq\R$,
\[
                    \NT_D(P_\alpha)\quad\Longleftrightarrow\quad\alpha\in D.
\]
\end{proposition}
\begin{proof}
For rational $\alpha$ a rational fixed point suffices. Otherwise make the desired conjugate the \emph{slowest} expanding mode. Choose rational $b<\alpha$ with $\alpha-b$ less than half the distance to the nearest other conjugate, then scale by a rational $\sigma>0$ so that
\[
             1<\lambda=\sigma(\alpha-b)<|\gamma|
                 \quad\text{for every other conjugate $\gamma$ of $\lambda$}.
\]
Root isolation makes the choices effective. Take $T$ to be the companion matrix of the monic minimal polynomial of $\lambda$, of degree $d$, with ones on the superdiagonal. At the simple eigenvalue $\lambda$ take the right eigenvector $v=(1,\lambda,\ldots,\lambda^{d-1})^\top$ and normalize a real left eigenvector $\ell$ by $\ell v=1$.

For $X'=TX$ we want the growth of $\ell X$ to bound that of the whole state. In the section $X_1=1$ choose a rational box containing $v$ in its relative interior on which $\ell X>0$ and $X_2>1$, checked at the vertices. Require $X_1\ge1$ and $X/X_1$ in this box by rows $b_j^- X_1\le X_j\le b_j^+ X_1$ for $2\le j\le d$. Compactness gives $\|X\|\le c\ell X$ throughout the guard, using Euclidean norms.

The same guard controls bounded perturbations, as needed in Appendix~\ref{app:recurrent}. If $X_{n+1}=TX_n+e_n$ stays in the guard with $\|e_n\|\le C$, geometric summation gives
\[
   \|X_n\|\le c\ell X_n\le c\lambda^n\bigl(\ell X_0+C\|\ell\|/(\lambda-1)\bigr).
\]
For each other left eigenvector $L_\gamma$ the faster growth rate forces $\gamma^{-n}L_\gamma X_n\to0$. Thus~\eqref{rec:reverse} gives
\begin{equation}\label{fld:transverse}
 L_\gamma X_0=-\sum_{j\ge0}\gamma^{-j-1}L_\gamma e_j,
 \qquad |L_\gamma X_0|\le \frac{C\|L_\gamma\|}{|\gamma|-1}.
\end{equation}
By separability these rows have common real kernel $\R v$. Their restriction to a complement is injective, so the distance of $X_0$ to this line is bounded independently of $X_0$.

In particular $C=0$ forces $X_0=X_{0,1}v$. A $D$-execution therefore gives $\lambda=X_{0,2}/X_{0,1}\in D$, hence $\alpha=b+\lambda/\sigma\in D$. Conversely $X_n=\lambda^n v$ is an execution over $\Q(\alpha)$.
\end{proof}

\subsection{Which Fields Can a Loop Distinguish?}

Write $D_{\mathrm{alg}}=D\cap\overline{\Q}$ inside $\C$. Every table entry is algebraic, so $\NT_D(P)\Leftrightarrow\NT_{D_{\mathrm{alg}}}(P)$. In fact
\[
 \bigl(\forall P\;[\NT_{D_1}(P)\Rightarrow\NT_{D_2}(P)]\bigr)
       \quad\Longleftrightarrow\quad (D_1)_{\mathrm{alg}}\subseteq(D_2)_{\mathrm{alg}}.
\]
Inclusion suffices by Theorem~\ref{thm:fields}; if it fails, apply Proposition~\ref{fld:detector} to any element of the difference. Thus two real subfields give identical answers precisely when their algebraic parts agree. For example, $\Q(t)$ for real transcendental $t$ gives the rational answers: $t$ is algebraic over the field generated by any nonconstant rational function of $t$, so no such function is algebraic over $\Q$.

For fixed $D$, deciding $\NT_D$ is equivalent to deciding membership in $D$ for a real algebraic number given by an integer polynomial and isolating interval. Test one embedded primitive element per table entry and take the disjunction. Conversely the detector reduces membership to a single loop instance. For an explicitly embedded number field, test whether adjoining the designated root increases the degree. Without effective membership, the table alone gives no decision procedure for $D$.

One least field cannot in general replace the disjunction in~\eqref{fld:criterion}. Given finitely many detectors $A_jX_j+B_jX'_j\ge h_j$, take disjoint state blocks and impose the single conjunction
\[
        e'_j=e_j,\quad e_j\ge0,\quad A_jX_j+B_jX'_j\ge h_j e_j\quad(\text{all }j),\qquad \sum_j e_j=1.
\]
Some unit stays positive throughout any run, so division by that unit recovers its block's execution. Conversely use unit one for an active block and zero for all other blocks and units. Thus one loop can test for $\sqrt2\in D$ \emph{or} $\sqrt3\in D$: each quadratic field admits a run but their intersection $\Q$ does not.

\paragraph{Coefficients of recurrent sets.}
Fix the state domain to be $\Z$. A \emph{recurrent set} is a nonempty set $E\subseteq\Z^d$ such that each $x\in E$ has some successor in $E$~\cite[Sect.~5.1, Proposition~1]{gupta}. With no prescribed start, the states of any infinite execution form such a set. Ben-Amram et al. ask about the existence of polyhedral recurrent sets~\cite[Definition~6.2 and Open Problem~11]{survey}. For integer states we ask which subfields $D\subseteq\R$ suffice to describe such a set. A $D$-polyhedron is the set of real solutions of a finite system of weak linear inequalities with coefficients and right-hand sides in $D$. Its \emph{integer trace} is its intersection with $\Z^d$.

\begin{theorem}\label{thm:coefficients}
Given any real algebraic number $\alpha$ with a specified embedding, one can construct a rational loop with an infinite integer execution such that, for every subfield $D\subseteq\R$, the following are equivalent:
\begin{enumerate}
\item $\alpha\in D$;
\item the integer points of some $D$-polyhedron form a recurrent set;
\item the integer points of some finite union of $D$-polyhedra form a recurrent set.
\end{enumerate}
\end{theorem}

The distinction can already be seen in~\eqref{eq:strip} with $c=2$. Write $b=-s=r+1$ and
\[
    I=\left[\frac{-2}{b^2-1},\frac{2b}{b^2-1}\right].
\]
The integer states admitting an infinite execution are exactly those with $x\ge1$ and $y-rx\in I$. To see necessity, put $d_n=y_n-rx_n$. Then $d_{n+1}=-b d_n+u_n$. By Section~\ref{sec:rational}, $x_n=a r^n+O(1)$, so $d_n$ is bounded. Equation~\eqref{rec:reverse} gives $d_n=-\sum_{j\ge0}(-b)^{-j-1}u_{n+j}$, which lies in $I$ by summing the positive and negative terms separately. Conversely $I$ has length $2/(b-1)>1$ and $-bI=I\cup(I-1)\cup(I-2)$. Thus some $u_n\in\{0,1,2\}$ keeps $d_{n+1}$ in $I$ whenever $d_n\in I$. The lower endpoint of $I$ exceeds $-1/2$ and $r>3/2$, so $x'=y>x$. The strip contains $(1,2)$ and is recurrent.

Every recurrent subset is infinite and stays at bounded distance from a line of irrational slope. If it were Presburger-definable, it would be semilinear (Section~\ref{sec:semilinear}) and hence contain a nonconstant arithmetic progression. No such progression of integer points stays in this strip. No finite automaton reading the coordinates synchronously in any integer base $k\ge2$ can recognize a recurrent subset. Appendix~\ref{app:recurrent} proves this stronger assertion, the contrasting polynomial-time result for one variable, and Theorem~\ref{thm:coefficients}. It also gives a three-variable deterministic loop for which no finite union of polyhedra works even with real coefficients.

\section{Executions with Restricted Denominators}

The field construction solves a recurrence by division and normalizes a positive constant unit. Neither operation need preserve an additive subgroup $G\subseteq\Q$ containing $1$. We retain the homogeneous rows of Section~\ref{sec:common} with integral coefficients:
\[
 A_iX+B_iX'-h_i e\ge0,\qquad e'=e,\qquad e\ge0.
\]
For an integer $m\ge1$, putting $X_n=mx_n$ identifies executions in $m^{-1}G$ with homogeneous executions in $G$ at the prescribed level $e=m$. Again impose the eventually vanishing rows as equations on a suffix and mark the others, including the unit. We begin with the equations alone.

\subsection{Integer Solutions of the Transition Equations}\label{sec:lattices}

Consider $E:\ A_0v+B_0v'=0$ in $k$ coordinates with rational matrices. The relevant control problem is to find the largest controlled invariant submodule contained in a given submodule~\cite{assan}. Under the update $(v,w)\mapsto(w,u)$ with integer control $u$, the edges admitting infinite continuation form the largest submodule of integer $E$-edges in which each edge has a successor. We compute its projection onto the first state.

By Lemma~\ref{com:source} the successors in the rational source space $V$ are $T_0v+N_0$. Put
\[
 C_0=\sum_{j=0}^{k-1} T_0^j N_0,\qquad \pi_0:V\to V/C_0,\qquad D_0\pi_0=\pi_0 T_0.
\]
By Cayley--Hamilton, $C_0$ is the smallest $T_0$-invariant subspace containing $N_0$. Changing the selector adds a map into $N_0$, so neither $C_0$ nor the induced map $D_0$ changes. In particular the projected orbit is forced.

\begin{lemma}\label{lem:feedback}
Suppose that the possible successors in a rational vector space of dimension at most $s$ are $Tv+N$, with $T$ rational and $N$ a rational subspace. For $C=\sum_{j<s}T^jN$ of dimension $c$, one can compute in polynomial bit time a rational linear selector $F$ with $F^c C=0$. If $N=\im R$, one may write $F=T+RK$ with $K$ rational.
\end{lemma}
\begin{proof}
In $C$ take the nested subspaces of points that can reach zero in $j$ steps, for $0\le j\le c$. They start at zero and end at $C$: by Cayley--Hamilton on $C$ we have $\sum_{j<c}T^jN=C$, so the possible endpoints from $v\in C$ are $T^cv+C=C$. Extend a basis along this filtration. For each new vector choose a successor one step lower, and extend linearly. On a complement of $C$ keep $T$. Lifting the columns of $F-T$ through $R$ gives $K$. To control bit lengths, compute each subspace directly by projecting the $j$-step equations with terminal state zero. Choose the nested bases from the resulting lists of columns, and solve for the successors independently. As in Lemma~\ref{com:source}, minor bounds give polynomial bit cost.
\end{proof}

\begin{lemma}\label{lat:orbit}
For a rational square matrix $D$, let $f$ be the product of the monic irreducible factors of $\chi_D$ over $\Q$ that have integer coefficients, with full multiplicities and empty product one. For a rational vector $y$, the orbit $(D^n y)_{n\ge0}$ has a common denominator if and only if $f(D)y=0$.
\end{lemma}
\begin{proof}
With a common denominator the orbit generates a free abelian group of finite rank on which $D$ acts by an integer matrix. The minimal annihilator of $y$ divides both the monic integer characteristic polynomial of that action and $\chi_D$, hence divides $f$ by Gauss's lemma. Conversely the monic integer recurrence given by $f$ propagates any common denominator of the first $\deg f$ terms. For $f=1$ the kernel is zero.
\end{proof}

\begin{proposition}\label{prop:lattice}
Take $f$ from Lemma~\ref{lat:orbit} for $D_0$ and put $W=\pi_0^{-1}\ker f(D_0)$ inside $V$. The integer starts of infinite integer $E$-paths form a lattice $L$ of rational span $W$. For a column basis $H$ of $L$, in coordinates $v=Hz$ the edges with both endpoints in $L$ are precisely
\begin{equation}\label{eq:integer-chart}
 z'=Tz+Ru,\qquad z\in\Z^s,\quad u\in\Z^b,
\end{equation}
where $s=\operatorname{rank}L$, $T\in\Z^{s\times s}$ and the columns of $R\in\Z^{s\times b}$ form a basis of the successors of zero in lattice coordinates. One can compute $H,T,R$ in polynomial bit time. Over $\Q$ or $\R$ the same parametrization, with coordinates and controls in that field, describes all edges between points in the span of $L$.
\end{proposition}
\begin{proof}
Testing successively longer paths from all integer states need not stabilize: for $2v'=3v$ the length-$j$ starts form $2^j\Z$. We first remove the obstruction on the forced quotient. Along any integer execution the vectors $D_0^n\pi_0v_0=\pi_0v_n$ have a common denominator because $\pi_0$ is rational. Applying Lemma~\ref{lat:orbit} to each suffix puts every state in $J_0=W\cap\Z^k$.

The point of this restriction is that \emph{one finite-index subgroup} of $J_0$ already admits infinite paths. The selector of Lemma~\ref{lem:feedback} preserves $W$. Its restriction $F$ to $W$ acts nilpotently on $C_0$ and by the selected primary components on the quotient, so $\chi_F(X)=X^{\dim C_0}f(X)$ is integral. Put $r=\dim W$. Extend $F$ by zero on a rational complement and let $m$ be the $r$th power of a common denominator of the extension. For $v\in mJ_0$ the first $r$ terms of $F^nv$ are integral, hence so are all terms by Cayley--Hamilton. Thus $mJ_0\subseteq L$, in particular $L$ spans $W$.

Now the length-$j$ starts within $J_0$ satisfy
\begin{equation}\label{eq:predecessors}
 J_{j+1}=\operatorname{pr}_1\bigl(E\cap(J_j\times J_j)\bigr).
\end{equation}
Each strict descent at least doubles $[J_0:J_j]$, which is bounded by $[J_0:mJ_0]=m^r$. At equality every remaining state has a successor in the same group, so $L=J_{r\lceil\log_2 m\rceil}$.

To compute $L$, use Lemma~\ref{com:source}, rational elimination and polynomial-time factorization~\cite[Theorem~3.6]{lll} to obtain $W$. The powers through $T_0^k$ and $D_0^k$ have polynomial bit length by clearing a common denominator. Lemma~\ref{lem:feedback} then gives $F$ and hence $m$ with polynomially many bits. The depth bound lets us project a single integer kernel, that of the path equations to this depth with all states in $W$, onto the first state.

Kannan and Bachem give polynomial-time algorithms for Smith and Hermite normal forms with their multipliers~\cite{kb}. For the full-row-rank Hermite form and the solution of integer linear systems we use Schrijver~\cite[Corollaries~5.3a and~5.3b]{schrijver}. For an integer matrix $D$, select a maximal independent set of rows and compute a unimodular right multiplier $U$ for this submatrix. The same columns vanish in $DU$. The corresponding columns of $U$ form an integer kernel basis, and the nonzero columns of $DU$ form an image basis. In the resulting image basis $H$ of $L$, choose one successor per basis vector and a basis of the successors of zero, all in $L$. Their coordinates give $T$ and $R$ in~\eqref{eq:integer-chart}, since two successors differ by a successor of zero. Clearing denominators gives the rational assertion, and rational edges span the real edge space.
\end{proof}

For example, $2x'=y,\ y'=2x$ gives an involution over $\Q$, but a viable integer state needs even $y$. In $2x'=3x+y$ with $y'$ free, the viable lattice is $x+y\equiv0\pmod2$: writing $y=x+2z$ gives $x'=2x+z$ with $z'$ arbitrary. Applying a spectral restriction to the $3/2$ in one choice of update before removing controllable directions would lose valid executions.

\paragraph{Which divisions are available?}
For an additive subgroup $G\subseteq\Q$ containing $1$ and a prime $p$, define the height of $p$ in $G$ and the set of primes of infinite height by
\[
 h_G(p)=\sup\{j\in\N:1/p^j\in G\},\qquad S_\infty(G)=\{p\text{ prime}:h_G(p)=\infty\}.
\]
Write $\supp c$ for the prime divisors of a positive integer $c$. For example, the rationals with squarefree denominators form a dense group with no prime of infinite height.

For any additive $G\subseteq\Q$ containing one, a reduced fraction $a/b$ lies in $G$ precisely when $v_p(b)\le h_G(p)$ for every prime $p$, where $v_p$ is the prime exponent. Indeed, B\'ezout gives $1/b$ from $a/b$ and $1$. From reciprocals of finitely many denominators it gives the reciprocal of their least common multiple: the quotients of this multiple by the denominators have gcd one. Thus a finite list of elements of $G$ always has a common denominator $d$ with $1/d\in G$. Bounded denominators give $G=m^{-1}\Z$ for their least common multiple; otherwise $G$ contains arbitrarily fine grids and is dense. For an integer lattice $J$ write $JG$ for the sums of basis vectors of $J$ with coefficients in $G$. The definition is independent of the integer basis. For a rational subspace $U\subseteq\Q^k$, clearing one allowed denominator gives $U\cap G^k=(U\cap\Z^k)G$. We identify a rational subspace with its real extension when working over $\R$.

Choose a positive integer $a$ clearing $D_0$ in the chosen quotient coordinates, taking $a=1$ in dimension zero. For each $c\mid a$ with $\gcd(c,a/c)=1$ form the weighted relation $E_c:\ cA_0v+B_0v'=0$.
The correspondence $v_n\mapsto c^n v_n$ sends $E$-paths to $E_c$-paths, so $V,C_0$ are unchanged and the forced map is $cD_0$. Let $W_c,L_c$ be the space and lattice of Proposition~\ref{prop:lattice} for $E_c$.

\begin{lemma}\label{lem:weighted}
Let $c$ be the product of the full prime powers of $a$ at primes of $S_\infty(G)$. The $G$-valued sources of infinite $E$-paths in $G^k$ are exactly $L_cG$. For any other enumerated $c$ with $\supp c\subseteq S_\infty(G)$, every point of $L_cG$ still has such a path.
\end{lemma}
\begin{proof}
If the primes of $c$ have infinite height, division by $c$ preserves $G$ by the height criterion. The integer selector of $L_c$ extends by addition to $L_cG$. Iterating it and dividing the $n$th term by $c^n$ gives the required $E$-path.

Conversely take a $G$-path $(v_n)$ and the product $c$ over all eligible primes. Put $b_n=\pi_0 v_n=D_0^n b_0$. We claim that the sequence $(c^n b_n)_{n\ge0}$ has a common denominator. Indeed let $d$ clear $b_0$. At primes not dividing $a/c$, the expression
\[
                 c^n b_n=\frac{(aD_0)^n(d b_0)}{d(a/c)^n}
\]
bounds the denominator exponents by those of $d$. Every prime $p\mid a/c$ has finite height by the choice of $c$. At such a prime use $b_n=\pi_0 v_n$: its denominator exponent is at most $h_G(p)+v_p(D_*)$, where $D_*$ clears a fixed rational extension of $\pi_0$ to the ambient space. This proves the claim. No common denominator for the unprojected path is needed. By Lemma~\ref{lat:orbit} on the weighted quotient $cD_0$, all $w_n=c^n v_n$ lie in $W_c$.

Let $j$ be the stabilization depth of~\eqref{eq:predecessors} for $E_c$. Clear a single allowed denominator $d$ of $w_0,\ldots,w_j$. This gives a length-$j$ integer path in $W_c$, so $dv_0=dw_0\in J_j=L_c$. Since $1/d\in G$, we have $v_0\in L_cG$.
\end{proof}

In particular, for the product $c$ over all eligible primes, every state of an actual $G$-path belongs to the \emph{same} $L_cG$, by applying the lemma at each suffix. For $G=\Z$ the only eligible choice is $c=1$.

\subsection{Tracking a Real Execution}\label{sec:tracking}

Fix a choice of tail equalities $E$, including $e'=e$, and a weight $c$ from Section~\ref{sec:lattices}. Use the basis $H$ of $L_c$ and the matrices $T,R$ of~\eqref{eq:integer-chart} for the weighted relation. In \emph{unweighted} time, in coordinates $v=Hz$, the equations read
\begin{equation}\label{eq:unweighted}
 z'=T_c z+R_c u,\qquad T_c=T/c,\quad R_c=R/c,\qquad e=\ell z,\quad \ell T_c=\ell,\quad \ell R_c=0.
\end{equation}
Indeed, $(Hz,cHz')$ is an $E_c$-edge, so Proposition~\ref{prop:lattice} applies over the reals in $\im H$. The unit of the weighted system multiplies by $c$; the row $\ell$ of $H$ reads the unweighted unit. We use $s$ for the number of columns of $H$; rank zero is discarded since no positive level is possible.

Write each marked slack as $s_i(z,z')=p_i z+q_i z'$. Let $C=\sum_{j=0}^{s-1}T_c^j\im R_c$ be the controllable subspace, let $\pi$ be a rational projection with kernel $C$ onto quotient coordinates, and let $D\pi=\pi T_c$. Since $\ell C=0$, the level depends only on these coordinates. They are also the coordinates in which a rounding error cannot be corrected by future choices of $u$.

\paragraph{Quotient values with infinite continuations.}

We first allow the level to be zero. The argument also applies to systems without a level coordinate.

\begin{lemma}\label{track:restriction}
For a rational update $z'=T_cz+R_cu$ in dimension $s$ with homogeneous rational weak inequalities on $(z,z')$, one can compute a rational subspace $V_*$ containing $C$ and invariant under $T_c$ with the following properties:
\begin{itemize}
\item Every infinite rational execution has a suffix in $V_*$.
\item One can construct finitely many real executions in $V_*$ with algebraic entries and at most exponential growth whose projected starts span $\pi V_*$.
\end{itemize}
If some execution in $V_*$ satisfies all the inequalities strictly at every step, the starts of such strict executions span $V_*$ itself. A basis of starts with algebraically evaluable, at most exponentially growing continuations is then computable.
\end{lemma}
\begin{proof}
Every projected execution enters $U=\im D^s$ by time $s$, and $D$ is invertible there. Use $a=\pi z$ as the autonomous variable, with $a'=D|_U a$ in a rational basis, and $(z,u)$ as auxiliary streams. Impose $a=\pi z$ and $z'=T_cz+R_cu$ by opposite rows. Apply the rational restriction following Theorem~\ref{thm:fields} to these rows and the given inequalities. It yields an invariant rational $L\subseteq U$ containing all rational projected starts in $U$ and spanned by projected starts of the real runs of Lemma~\ref{lem:directions}. Thus $V_*=\pi^{-1}L$ has both properties, and $D\pi=\pi T_c$ gives invariance.

For the last assertion obtain a strict reference $z^*$ in $V_*$ by Lemma~\ref{lem:margin}, imposing membership in $V_*$ by equations. Adding it to the weak spanning runs gives strict runs; together with $z^*$ their starts still span modulo $C$. For each member $a$ of a rational basis of $C$, follow the equations from $a$ to zero in $\dim C$ steps by Lemma~\ref{lem:feedback} and then stay there. This path lies in $C$ and has only finitely many nonzero readings. Adding a sufficiently large positive multiple of $z^*$ makes it strict. Its start and $z_0^*$ span $a$. All choices require only finitely many algebraic comparisons, and we can now select a basis.
\end{proof}

For~\eqref{eq:unweighted} apply the lemma with the marked inequalities and put $\Lambda=V_*\cap\Z^s$. Here integrality is in the actual lattice basis $H$. If $\ell$ vanishes on $V_*$, discard the branch. Otherwise compute the positive generator $g$ of $\ell(\Lambda)$ by taking the gcd on a lattice basis. In particular $\ell(V_*\cap G^s)=gG$ for every additive group under consideration.

\paragraph{Why recomputation matters.}
Consider the integer-coefficient update with guards
\[
 \begin{gathered}
 x\ge-1,\quad w,v\ge0,\qquad x'=y,\quad y'=4x-y,\quad p'=p,\\
 w'=w+2p-1,\qquad v'=v-2p+1+x.
 \end{gathered}
\]
Use the update as equalities. Its homogenization is total on the integer lattice and invertible over the reals, with no controls. For weak viability, $X\ge-e$ forces $Y=rX$ and $X\ge0$, with $r$ as in~\eqref{eq:strip}. The viable span is exactly this hyperplane: the relatively open set with $e,W,V>0$ and $0<2P-e<X$ there is viable, writing capitals for the numerator coordinates. Rational points in the span have $X=Y=0$, but still allow $e=1$. On this restriction, viability forces both opposite drifts $2P-e$ and $e-2P$ to be nonnegative, hence $2P=e$. Now the unit image is $2\Z$. Every positive even level works and no odd one does. Every finite length $j$ is possible even at odd levels $m$: take $(X,Y,P,W,V)=(0,0,m,1,jm)$ initially.

\paragraph{Tracking from a given start.}
The preceding restriction concerns the existence of suitable initial states. Once we have a real path $y$ of the equations, the error estimate is the same for dense groups and grids. Choose an initial state $Z_0$ in the required domain with $d_0=Z_0-y_0\in C$, so its forced orbit agrees with that of $y$. Obtain real controls $u_n$ for $y$ by a rational right inverse on $\im R_c$. For $\nu=\dim C$, choose $K$ by Lemma~\ref{lem:feedback} so that $F=T_c+R_c K$ satisfies $F^\nu C=0$. At each time approximate $u_n+Kd_n$ by a single allowed vector $U_n$, where $d_n=Z_n-y_n$. Set
\begin{equation}\label{eq:controller}
 Z_{n+1}=T_c Z_n+R_c U_n,\qquad d_{n+1}=F d_n+R_c\eta_n,\qquad \eta_n=U_n-u_n-Kd_n.
\end{equation}
All errors stay in $C$, so the equations and level are exact. If $\nu=0$ there is no error. Otherwise for $0<\rho\le1$, if $\|\eta_n\|_\infty\le\epsilon\rho^{n+1}$, expansion of the recursion gives
\begin{equation}\label{eq:tracking}
 \|d_n\|_\infty\le\rho^n\left(
 \|d_0\|_\infty\max_{0\le j<\nu}\rho^{-j}\|F^j\|_\infty
 +\epsilon\sum_{j=0}^{\nu-1}\rho^{-j}\|F^jR_c\|_\infty\right).
\end{equation}
Indeed only the last $\nu$ control errors can contribute, and the initial error disappears by time $\nu$. We use induced matrix norms. The change in row $i$ is bounded by the right-hand side of~\eqref{eq:tracking} times $\|p_i\|_1+\rho\|q_i\|_1$. All constants can be bounded by explicit rationals. For a dense group we can make $\epsilon$ arbitrarily small and take $\rho<1$. For the integers we take $\rho=1$ and enlarge the margin instead.

\begin{corollary}\label{track:exact}
Let $T,R$ be integral, $C=\sum_{j<s}T^j\im R$, and let $y$ be a real path of $z'=Tz+Ru$ in dimension $s$. If $(y_0+C)\cap\Z^s\ne\varnothing$, there exists an integer path $Z$ with $\sup_n\|Z_n-y_n\|_\infty$ bounded by a computable constant depending only on $T,R$. An integral $y_0$ can be kept exactly. The errors in any given finite list of rational linear forms on consecutive states are also uniformly bounded.
\end{corollary}
\begin{proof}
The case $s=0$ is immediate. Take $Z_0=y_0$ if $y_0$ is integral. Otherwise round $y_0$ in the affine lattice $(y_0+C)\cap\Z^s$. This is a translate of $C\cap\Z^s$, which spans $C$ by rationality, so rounding basis coefficients bounds $\|d_0\|_\infty$ by half the sum of the basis norms. Use nearest integer controls in~\eqref{eq:controller} and apply~\eqref{eq:tracking} with $T_c=T$, $R_c=R$, $\rho=1$, $\epsilon=1/2$.

To compute the path it suffices that the $y_n$ be effectively given as real algebraic vectors and that one integer point in $y_0+C$ be available. Indeed, this point fixes the translate for the initial rounding, and all subsequent nearest-integer choices use exact algebraic comparisons. For algebraic $y_0$ the point itself can be found by writing $z-y_0\in C$ as rational linear equations in $z$ with algebraic right sides. Feasibility at an integer $z$ forces those right sides to be rational, and integer linear algebra then gives a solution.
\end{proof}

\subsection{Dense Additive Subgroups of the Rationals}\label{sec:dense}

We can now separate the prime powers needed indefinitely from those needed to choose an initial value. The list below is computed before the group is specified.

\begin{theorem}\label{thm:dense}
From $P$ one can compute a finite list $\mathcal T$ of pairs of positive integers such that, simultaneously for every dense additive subgroup $G\subseteq\Q$ containing $1$,
\[
 \NT_G(P)\quad\Longleftrightarrow\quad
 \exists (c,g)\in\mathcal T:\quad \supp c\subseteq S_\infty(G)\quad\text{and}\quad 1/g\in G.
\]
Given a successful pair and membership access to $G$, one can generate a single infinite execution in $G^d$.
\end{theorem}

\begin{proof}
For each choice of the tail equalities and each weight $c$ compute the restricted space $V_*$, lattice $\Lambda$ and positive generator $g$ as in Section~\ref{sec:tracking}, omitting discarded branches. Apply Lemma~\ref{lem:margin} to the restricted real system, with the marked rows including the unit. Record $(c,g)$ exactly when one real reference in $V_*$ has all marked slacks at least $\rho^n$ for the $0<\rho<1$ computed there. No step asks about $G$.

Suppose first there is a run in $G$. Use unit one and take a suffix on which every eventually vanishing slack is identically zero. For these equations take the product $c$ over all eligible primes in Lemma~\ref{lem:weighted}. Every state has coordinates in $G^s$ in the basis $H$ of $L_c$. After the initial restriction to the invertible quotient, all these rational coordinates survive each subsequent restriction. The states lie in $V_*\cap G^s=\Lambda G$, so $1\in gG$, i.e., $1/g\in G$. Every marked row is positive infinitely often. Lemma~\ref{lem:margin} therefore ensures that the pair is recorded, even if all positive slacks on some row have finite sum.

Conversely suppose a recorded pair passes both tests. By the strict case of Lemma~\ref{track:restriction} there are weak runs whose starts form a basis of $V_*$. Add positive combinations of them to the reference, as in~\eqref{fld:open}. The resulting starts form a relatively open subset of $V_*$, and every marked slack is at least $\rho^n$. Scale this entire set of runs by one positive algebraic number $\tau$ so that one of the starts has unit one. This is possible since the unit is marked. The intersection with $\ell z=1$ is now relatively open in that slice and the margin is $\tau\rho^n$.

The slice contains $w/g\in\Lambda G$ for any $w\in\Lambda$ with $\ell w=g$. Translates of $w/g$ by $G$-combinations of a basis of $\Lambda\cap\ker\ell$ are dense in the slice. Choose one in the open set and take the corresponding real reference. Thus tracking starts with $d_0=0$: there is no initial error even in the forced coordinates.

In~\eqref{eq:controller} approximate each corrected control by a vector in $G^b$ within $\epsilon\rho^{n+1}$. By~\eqref{eq:tracking} one sufficiently small $\epsilon>0$ bounds every row error by $\tau\rho^n/2$ at all times. Only integer linear combinations and division by $c$ enter the update, so it preserves $G^s$; the feedback is used only to choose the controls. The integral map $H$ recovers the states and the exact unit one.

Given the successful pair, membership queries suffice to make these choices effective. Enumerate the allowed rational coefficients in the initial slice and test the open conditions by algebraic comparisons. For each control tolerance find $1/m\in G$ smaller than the tolerance and round on $m^{-1}\Z$ with a fixed tie rule. Density guarantees termination of both searches.
\end{proof}

\paragraph{What denominator restrictions can express.}

Two elementary examples explain the two tests. The equation $b(x'-x)=1$ tests membership of $1/b$. For a prime $p$, the update $p x'=(p+1)x$ with $x\ge1$ tests $h_G(p)=\infty$: the $p$-valuation of a nonzero initial value decreases by one per step, and if the height is infinite one may start at one. These requirements can also substitute for one another. The single equation $3x'=5x+1$ admits an execution precisely when $1/2\in G$ or $h_G(3)=\infty$. In the first case take the fixed point $-1/2$; in the second take $x_n=(5^n-3^n)/(2\cdot3^n)$, whose numerator before division by two is even. Necessity follows from $2x_n+1=(5/3)^n(2x_0+1)$.

\begin{corollary}\label{cor:primes}
For nonempty sets $S$ of primes put $R_S=\Z[1/p:p\in S]$. For each loop, $\NT_{R_S}(P)$ is equivalent to a computable finite disjunction of conditions $F\subseteq S$ with $F$ finite. Conversely every such disjunction is realized by a deterministic loop. In particular the set of single primes $p$ for which $\NT_{\Z[1/p]}(P)$ holds is finite or consists of all primes.
\end{corollary}
\begin{proof}
In Theorem~\ref{thm:dense} take $F=\supp(cg)$ for each pair. Conversely for requirements $F_i$ put $a_i=\prod_{p\in F_i}p$, using the empty product one. Take
\[
 a_i x_i'=(a_i+1)x_i,\qquad x_i\ge0,\qquad \sum_i x_i\ge1.
\]
Some initial coordinate must be positive. Each prime dividing its $a_i$ must be allowed by the valuation argument above. Conversely start an allowed coordinate at one and all others at zero. An empty disjunction is realized by the empty relation. For singletons, an empty requirement admits all primes, and otherwise only singleton requirements can be met.
\end{proof}

The linear bit bound is not confined to rings. For any fixed group $G$ with $S_\infty(G)\ne\varnothing$ and any fixed loop admitting a $G$-execution, there is one with numerator and denominator bit lengths $O(n+1)$ at time $n$. Pick $p\in S_\infty(G)$ and choose integers $b_0,j\ge0$ so that the nested control grids $p^{-b_0-jn}\Z$ have mesh $p^{-b_0-jn}\le\epsilon\rho^{n+1}$ for all $n$. If $d$ clears the initial coordinates, induction in~\eqref{eq:controller} shows that all denominators at time $n$ divide $d c^n p^{b_0+jn}$. The real reference grows at most exponentially and the errors decay.

\paragraph{Multipliers over a dense group.}
For fixed dense $G$ the levels $m\ge1$ admitting an execution in $m^{-1}G$ form either the empty set or all positive multiples of one integer. Indeed $h_{m^{-1}G}(p)=h_G(p)+v_p(m)$, so each pair $(c_i,g_i)$ passing the infinite-height test contributes the multiples of
\[
 d_i=\prod_{p\mid g_i} p^{\max(0,v_p(g_i)-h_G(p))},
\]
with exponent zero at infinite height. If any pairs qualify, let $\delta=\gcd_i d_i$. Adding numerator executions gives closure under addition, hence all large multiples of $\delta$ occur (Section~\ref{sec:ray}). Some $d_i=\delta$: otherwise no $d_i$ divides $\delta(1+k\prod_i(d_i/\delta))$ for any $k\ge1$. A single execution at $\delta$ works at every such level, unlike the discrete case.

\paragraph{Effectivity for a fixed group.}
Theorem~\ref{thm:dense} and the two elementary tests show that for a fixed dense $G$, loop nontermination is Turing-equivalent to the pair of predicates $1/b\in G$ and $h_G(p)=\infty$. Decidability of ordinary membership alone need not suffice. For a computable dense group, the loop problem is in $\Pi^0_1$: substitute $\forall j\ (1/p^j\in G)$ and use closure under finite unions and intersections. This bound is attained. At the $i$th prime set the height to $t+1$ if the $i$th Turing machine on blank input first halts at step $t\ge0$, and to infinity otherwise. The fractions respecting these heights form an additive group, since addition only takes a divisor of the least common multiple of two denominators. It is dense because every height is positive. Finite height-threshold queries need only bounded simulation, but the prime-growth update tests nonhalting. Thus $\NT_G$ is $\Pi^0_1$-complete for this single computable dense group.

\paragraph{A loop that runs over every dense group but on no fixed grid.}

Replace the fixed upper bound by a shrinking one in~\eqref{eq:strip}:
\[
 x\ge1,\qquad x'=y,\qquad 0\le y'+y-4x\le w,\qquad 0\le w'\le w/2.
\]
On a fixed grid $w$ must eventually be zero. The resulting suffix would start on the irrational eigenline of~\eqref{eq:strip} at width zero, which is impossible. For a direct construction in a dense $G$ put $\theta=1/4$, $f(t)=t^2+t-4$, $r=(\sqrt{17}-1)/2$ and
\[
 t_n=3r^n+\frac{\theta^n}{2f(\theta)}.
\]
At time $n$ choose $d_n\ge64\cdot4^n$ with $1/d_n\in G$. Round $t_n$ and $\theta^n$ on the grid of mesh $1/d_n$ to obtain $x_n,w_n$, and set $y_n=x_{n+1}$. Each error is at most $\theta^n/128$. Hence $x_n\ge1$ and $0<w_{n+1}\le w_n/2$. The residual differs from $\theta^n/2$ by at most $(4+\theta+\theta^2)\theta^n/128$, so it is in $[0,w_n]$. For example, all the $d_n$ can be distinct primes in the group of squarefree denominators.

This example also explains why the linear bit bound above is not automatic for arbitrary dense groups. Choose a computable increasing sequence of primes $p_j$ with $\log p_{j+1}/\log P_j\to\infty$, where $P_j=\prod_{i\le j}p_i$. Give these primes height one and the rest height zero. In any run $0<w_n\le w_0 2^{-n}$. At $n_j=1+\lfloor\log_2(w_0 P_j)\rfloor$ for large $j$, the denominator of $w_{n_j}$ cannot divide $P_j$, so it is at least $p_{j+1}$. Its bit length divided by $n_j+1$ is unbounded.

\subsection{A Common Denominator for All Time}\label{sec:grids}

A fixed grid does not permit arbitrarily small rounding errors. Instead we use the discreteness of the slacks: positive values of a fixed rational linear form on integer states are bounded away from zero. We work first without a unit, so that the argument also applies to varying thresholds in Section~\ref{sec:spectrum}.

\begin{lemma}\label{lem:integer-margin}
In a homogeneous rational system impose some rows as equations and mark the remaining inequalities. Use Proposition~\ref{prop:lattice} for the equations, writing $z'=Tz+Ru$ in lattice coordinates. The following are equivalent:
\begin{enumerate}
\item There is an integer execution on which each marked row is strict infinitely often.
\item In lattice coordinates there is a real execution with rational start and all marked slacks at least one at every step.
\item There is an integer execution with all marked slacks at least one at every step.
\end{enumerate}
\end{lemma}
\begin{proof}
For the first implication let $b_n$ be the lattice coordinates of the given execution. Require the real states to lie in the rational space $\operatorname{span}_{\R}\{b_n:n\ge0\}$. Every marked slack has divergent sum, so Corollary~\ref{cor:constant} gives a real execution in this space with all marked slacks at least one. Write its start as $\sum_j\alpha_j b_{n_j}$ in a basis of actual states. Add to it the sequence
\[
              n\longmapsto\sum_j(\lceil\alpha_j\rceil-\alpha_j)b_{n_j+n}.
\]
This nonnegative combination of suffixes preserves the margins and makes the start integral.

For the second implication let $D$ bound the losses on the marked rows in Corollary~\ref{track:exact}. Multiply the real execution by any integer $k\ge\lceil D\rceil+1$ clearing its initial coordinates. Track from this exact integer start. The equations remain exact and each marked slack is at least $k-D\ge1$. Returning to the original coordinates gives the third condition, which implies the first.
\end{proof}

\paragraph{A certificate without a guessed denominator.}
For a tail equality branch take $c=1$ in~\eqref{eq:unweighted} and consider the auxiliary loop
\begin{equation}\label{eq:grid-query}
     z'-Tz\in\im R,\qquad s_i(z,z')\ge1\quad(i\in J).
\end{equation}
The image condition is given by a basis of the left kernel of $R$. The marked rows include the unit, so $\ell z\ge1$.

\begin{proposition}\label{prop:gridquery}
The spectrum is nonempty if and only if some branch admits an infinite rational execution of~\eqref{eq:grid-query}.
\end{proposition}
\begin{proof}
Clear the denominator of a grid execution and pass to its tail equality branch. The first condition of Lemma~\ref{lem:integer-margin} holds, so the third gives an integer solution of~\eqref{eq:grid-query} in lattice coordinates. Conversely, a rational execution $z$ satisfies condition~(2) of that lemma. As in the proof of $(2)\Rightarrow(3)$, track the scaled path $kz$ from its exact integer start $kz_0$. Since $e=\ell z_0\ge1$ is constant, the resulting integer path has unit $m=ke$. Dividing its physical coordinates by $m$ gives the requested execution on $m^{-1}\Z^d$.
\end{proof}

By Proposition~\ref{prop:lattice} we can form~\eqref{eq:grid-query} in polynomial bit time for a given branch. Guess the branch and a rational certificate for this loop. Propositions~\ref{rat:sound} and~\ref{rat:complete} give polynomial verification time and certificate length, as well as effective recovery of the rational path. Once $z_0$ is recovered, we can choose $k$ and compute $m=k\ell z_0$ without including either integer in the certificate. This proves the remaining assertion of Theorem~\ref{thm:endpoints}.

\section{A Uniform Divisibility Law for Denominator Spectra}\label{sec:spectrum}

Fix $A,B\in\Z^{q\times d}$ and let $h\in\Z^q$ vary. By~\eqref{eq:ray}, the admissible denominators of $P_h$ are the positive integers $m$ for which $mh\in\mathcal I_{A,B}$. Addition preserves feasibility, but subtraction need not. Nevertheless, in each direction admitting a positive multiple, membership in a group of differences will give an exact test for all sufficiently large $m$. We compute the groups, their regions of applicability and a threshold for $m$ independent of $h$.

\subsection{The Cone and Difference Lattice of Feasible Thresholds}

Let $K\subseteq\R^q$ be a rational polyhedral cone, possibly of lower dimension and possibly containing lines. Write
\[
 \mathcal S=\mathcal I_{A,B}\cap K,\qquad
 C=\overline{\operatorname{cone} \mathcal S},\qquad \Gamma=\mathcal S-\mathcal S.
\]
Here $\operatorname{cone} \mathcal S$ consists of finite nonnegative real combinations. Since $\mathcal S$ is an additive monoid, $\Gamma$ is a subgroup of $\Z^q$ and spans the same real space as $C$.

\begin{proposition}\label{spec:cones}
The cone $C$ is rational polyhedral. One can compute $C$, a basis of $\Gamma$, and a threshold $c\in \mathcal S$ such that
\begin{equation}\label{spec:inclusions}
                 c+(C\cap\Gamma)\ \subseteq\ \mathcal S\ \subseteq\ C\cap\Gamma.
\end{equation}
For every threshold in the left-hand set one can generate an infinite integer execution. When $K=\R^q$, the lattice is $\Z^q$ and $C$ consists exactly of the real right-hand sides admitting an infinite real execution.
\end{proposition}

The restriction to $K$ will let us apply the proposition again on a face of $C$. Even the closure in the definition of $C$ matters. Consider the three left-hand sides $2x'-3x$, $3x-2x'$ and $x$.
The threshold $(0,-1,N)$ is feasible for every positive integer $N$: start at $N$ and take $x'=\lceil 3x/2\rceil$. Dividing the thresholds by $N$ and taking a limit gives $(0,0,1)\in C$ for $K=\R^3$. Yet every feasible $(a,b,u)$ satisfies $a+b\le0$, and equality forces $2(x'+a)=3(x+a)$. On an infinite integer execution $x+a$ must then be divisible by every power of two, so $u\le-a$. In a conic combination with $a+b=0$ every summand of positive weight must itself have $a+b=0$. Hence $(0,0,1)$ is not in $\operatorname{cone} \mathcal S$. Restricting first to its nonnegative ray would give just the zero cone.

\paragraph{Keeping the threshold on a suffix.}
To prove Proposition~\ref{spec:cones}, introduce a vector $e$ of $q$ additional state coordinates. On $v=(x,e)$ write $H(v,v')\ge0$ for the homogeneous system
\begin{equation}\label{spec:frozen}
                     Ax+Bx'-e\ge0,\qquad e'=e,\qquad e\in K.
\end{equation}
Use integer rows, including both signs of each equation. The values of $e$ on infinite integer executions are exactly $\mathcal S$. We may discard any finite prefix without changing this value.

Let $J$ be the rows positive infinitely often on some infinite integer execution of~\eqref{spec:frozen}, with a possibly different execution for each row. Write $I$ for the complement. Then
\[
 i\in J\quad\Longleftrightarrow\quad
 \text{\eqref{spec:frozen} with $H_i\ge1$ admits an execution on some fixed grid}.
\]
For $i\in J$ take a witnessing execution. On a suffix impose its eventually vanishing rows as equations and mark all remaining rows. Lemma~\ref{lem:integer-margin} gives an integer execution with $H_i\ge1$ at every step. Conversely clear the common denominator. Both operations may change $e$ but keep it in $K$. Hence Proposition~\ref{prop:gridquery} computes $J$. Sum the strengthened integer witnesses, one for each $i\in J$, using zero for an empty sum. Then $H_J\ge\one$ throughout, and on a common suffix $H_I=0$ by definition of $I$.

\paragraph{Restricting the space of states.}
Apply Proposition~\ref{prop:lattice} now to $H_I=0$. Write $E_0$ for the basis matrix of its lattice of integer states with infinite continuations, and $s$ for its rank. In coordinates $v=E_0 z$ the equations read $z'=T_0z+G_0u$ with integer matrices. By the same proposition this parametrization is exact over the reals in $\im E_0$. Apply Lemma~\ref{track:restriction} to the update with $H_J\ge0$. Use the resulting space $V_*$ to form
\[
             \Lambda=E_0(V_*\cap\Z^s),\qquad w=\operatorname{rank}\Lambda .
\]
Choose a basis matrix $E$ of $\Lambda$. The intersection with the integer lattice is in the coordinates of $E_0$, not the ambient space of~\eqref{spec:frozen}. Since $V_*$ is $T_0$-invariant and contains every input direction, both $T_0$ and the input columns restrict to the lattice in these coordinates. Thus with $v=Ez$ the weak system has the form
\begin{equation}\label{spec:weak}
                  z'=Tz+Gu,\qquad H_J(Ez,Ez')\ge0.
\end{equation}
Call paths of~\eqref{spec:weak} weak paths, taking both states and controls over the specified domain. The update describes exactly $H_I=0$ between points in $\Lambda$ over the integers, and between points in its span over the reals. Every integer execution of~\eqref{spec:frozen} has a suffix of this form. Conversely every integer weak path gives an execution of~\eqref{spec:frozen}.

Let $Q\in\Z^{q\times w}$ read the $e$-coordinates of $Ez$. Both signs of $e'=e$ belong to $I$, so $QT=Q$ and $QG=0$. Thus $\mathcal S$ is precisely the set of $Q$-values of integer weak starts.

\begin{lemma}\label{spec:starts}
For any integer $R\ge0$ one can compute $b\in\Z^w$ such that, for every real weak path $y$ and every $v\in\Z^w$ with $\|v-y_0\|_\infty\le R$, the state $b+v$ starts an integer weak path. The construction is effective given an algebraically evaluable $y$. In particular $\Gamma=Q\Z^w$.
\end{lemma}
\begin{proof}
Let $\delta\ge0$ be an integer bounding the tracking losses on $H_J$ in Corollary~\ref{track:exact}. The simultaneous witness for $J$ has a suffix in~\eqref{spec:weak}. Thus we can construct a real weak path $y^*$ with all these slacks at least $\delta+1$, by scaling and using Theorem~\ref{thm:real} with those lower bounds. By Lemma~\ref{track:restriction} we also have real weak paths whose starts form a basis, say the columns of $V$. All paths used here have effectively evaluable algebraic entries.

As in~\eqref{fld:open}, every point of $y^*_0+V\R_{\ge0}^w$ starts a path with the same margin. Choose $b$ by rounding $y^*_0+kV\one$ coordinatewise for an integer $k>\|V^{-1}\|_\infty(R+1)$. Then the entire closed ball of radius $R$ about $b$ lies in this translate: in basis coordinates the perturbation, including rounding, has norm less than $k$. In dimension zero take $b=0$.

Add to $y$ the path just constructed from $b+v-y_0$. The sum has start $b+v$ and enough slack to track from this exact integer start. For the lattice assertion, apply the result to the zero path with $R=1$. Both $b$ and $b+e_i$ are integer weak starts for each coordinate vector $e_i$, so $Qe_i\in \mathcal S-\mathcal S$. Conversely $\mathcal S\subseteq Q\Z^w$.
\end{proof}

\paragraph{The conserved projection over the reals.}
We next compute the cone
\[
          C_0=\{Qz_0:(z_n)_{n\in\N}\text{ is a real weak path}\}.
\]
We need the projected values themselves, not just their span. We first give a criterion for the rows that cannot grow exponentially. It will apply again to blocks of transitions in Section~\ref{sec:semilinear}.

\begin{lemma}\label{spec:polynomial}
Let $H(t)=H_0+tH_1$ be a real pencil and $b$ a real vector of row thresholds. A sequence $X$ with subexponential outputs $u=H(S)X\ge b$ exists if and only if there is a polynomial sequence $Z(n)$ of degree at most $a=\kappa(H)$ for which every coefficient of $H(S)Z-b$ in the basis $\binom{n}{j}$ is nonnegative. No bound on $X$ is required.
\end{lemma}
\begin{proof}
Suppose $u$ is subexponential. For $t=1+\eta$ with $\eta>0$ sufficiently small,~\eqref{real:abel} puts $\sum_{n\ge0}t^{-n}u_n+tH_1X_0$ in $\im H(t)$. The sum dominates $tb/\eta$. Dividing by $t$ gives feasibility of
\[
                 H(1+\eta)y\ge b/\eta-M\one
\]
with $M\ge\|H_1X_0\|_\infty$. Use the coordinates of~\eqref{real:shared}, valid also over $\R$. Apply Lemma~\ref{real:basis} to $\eta y$ with right-hand side $b-\eta M\one$. As in Section~\ref{sec:real}, the basic determinant vanishes to order at most $a$ at $t=1$, so $y$ has pole order at most $a+1$. Apply~\eqref{real:pole} at $r=1$. The resulting sequence $Z$ has degree at most $a$, and the output after subtracting $b$ is zero or eventually positive in each row. A common shift makes all coefficients in this basis nonnegative: they are forward differences at the new origin, and each nonzero difference of an eventually positive polynomial is eventually positive. Conversely such a polynomial sequence already satisfies the required inequalities and has subexponential outputs.
\end{proof}

\begin{lemma}\label{spec:projection}
The cone $C_0$ is rational polyhedral and computable. For a rational point in it one can generate a real weak path with algebraic entries and that projected value.
\end{lemma}
\begin{proof}
Write the weak system as $F(S)z\ge0$ in the state variables alone, using both signs of $H_I(Ez,Ez')=0$ and the rows on $J$. Apply Lemma~\ref{real:cut} just before the point $1$, and write $R$ for the retained rows. On every weak path the $R$-outputs are subexponential. The sum of faster modes $v$ has zero output on $R$ and eventually dominates every polynomial on each other row. Both signs of each equation are retained, so $Qv_n$ is constant. It must be zero since $v$ has only rates greater than one.

Consequently $y\in C_0$ if and only if the polynomial test of Lemma~\ref{spec:polynomial} succeeds for
\[
                    F_R(S)z\ge0,\qquad Qz=y
\]
with the equality imposed in both directions. Necessity follows from the subexponential bound and the constancy of $Qz$. For sufficiency add $v$ to the polynomial sequence and take a common feasible suffix. This keeps the projection exactly $y$. The test consists of homogeneous rational linear inequalities on $y$ and the polynomial coefficients, so projection gives a rational polyhedral cone, including its boundary. For rational $y$ choose rational coefficients by linear feasibility. A sufficient shift is effective by the mode estimates of Section~\ref{sec:real}.
\end{proof}

\subsection{A Common Translation into the Feasible Set}

To preserve the threshold before translation, we round the start within a fiber of $Q$.

\begin{proof}[Completion of the proof of Proposition~\ref{spec:cones}]
Choose a basis $k_1,\ldots,k_\ell$ of $\ker Q\cap\Z^w$. Apply Lemma~\ref{spec:starts} with
\[
       R=\left\lceil\tfrac12\sum_{i=1}^\ell\|k_i\|_\infty\right\rceil,
                   \qquad c=Qb.
\]
Using the zero path gives $c\in \mathcal S$. Take any $h\in C_0\cap\Gamma$. By Lemma~\ref{spec:projection} compute a real weak path $y$ with $Qy_0=h$. Since $\Gamma=Q\Z^w$, the same fiber contains an integer point $z$. Round the coefficients of $y_0-z$ in the kernel basis to the nearest integers and add the resulting vector to $z$. This gives $v\in\Z^w$ with $Qv=h$ and $\|v-y_0\|_\infty\le R$. Lemma~\ref{spec:starts} now supplies an integer weak path from $b+v$, hence an execution at $c+h$. Neither the radius nor $c$ depends on $h$.

It remains to identify $C_0$ with $C$. We have $C\subseteq C_0$ by closedness. Every rational $y\in C_0$ has a positive multiple in $Q\Z^w=\Gamma$, by clearing a rational lift through $Q$. For arbitrarily large such multiples $ny$ the construction gives $c+ny\in \mathcal S$. Dividing by $n$ and taking a limit puts $y$ in $C$. Rational points are dense in the rational polyhedral cone $C_0$, proving equality and~\eqref{spec:inclusions}.

Finally let $K=\R^q$. The zero execution admits every nonpositive integer threshold, giving $\Gamma=\Z^q$. Every point of $C=C_0$ admits a real execution by construction. Conversely, given a real execution at a real threshold $y$, multiply each state by $n$ and round it once to an integer vector, using the same rounded state on both adjacent transitions. Each row loses at most $\tfrac12(\|A_i\|_1+\|B_i\|_1)$, so $\lfloor ny\rfloor-\Delta\one\in \mathcal S$ for an integer $\Delta$ independent of $n$ bounding these losses. Divide by $n$ and pass to the limit.
\end{proof}

\subsection{A Single Multiplier for All Right-Hand Sides}

In the relative interior of $C$, each integral direction moves away from every facet at a rate bounded below independently of the direction. This makes the translation in~\eqref{spec:inclusions} sufficient for a uniform test. On the boundary we must compute new data. For instance, for the two rows $2(x'-x)$ and $2(x-x')$ the unrestricted cone is $\{(a,b):a+b\le0\}$ and the lattice is $\Z^2$. On its face $a+b=0$ the cone is still the whole face, but the difference lattice there is $2\Z(1,-1)$: the increment is forced to be $a/2$.

\begin{proposition}\label{spec:partition}
One can partition $\R^q$ by finitely many homogeneous rational linear tests and compute an integer $B_0\ge1$ with the following properties. On a rejected part no integer $h$ has a positive multiple in $\mathcal I_{A,B}$. For each other part one obtains a rational space $V$ containing it and a lattice $\Gamma$ of finite index in $V\cap\Z^q$ such that for every integer $h$ in that part,
\begin{align*}
 mh\in\mathcal I_{A,B}&\ \Longrightarrow\ mh\in\Gamma &&(m\ge1),\\
 mh\in\mathcal I_{A,B}&\ \Longleftrightarrow\ mh\in\Gamma &&(m\ge B_0).
\end{align*}
The sufficiency test generates an integer execution at $mh$. One can compute a positive integer $M\ge B_0$ such that $Mh\in\mathcal I_{A,B}$ for every integer $h$ in a nonrejected part.
\end{proposition}
\begin{proof}
Start with $K=\R^q$. At each step compute the data of Proposition~\ref{spec:cones} for the current $K$. All points under consideration belong to $K$. Reject those outside $C$: if $mh$ were feasible for some $m\ge1$, then $mh\in \mathcal S\subseteq C$ and hence $h\in C$.

For points in the relative interior of $C$ use $V=\operatorname{span}_{\R} C$ and the lattice $\Gamma$ just computed. Choose integral linear forms $\ell_1,\ldots,\ell_t$ defining the facets of $C$ in $V$, with $C$ on their nonnegative side. For an integral $h$ in the relative interior, each $\ell_i(h)$ is at least one. Thus
\[
        m\ge\max\bigl(\{1\}\cup\{\ell_i(c):1\le i\le t\}\bigr)
        \quad\Longrightarrow\quad mh-c\in C.
\]
If also $mh\in\Gamma$, then $mh-c\in\Gamma$ since $c\in \mathcal S$. Now~\eqref{spec:inclusions} gives feasibility with an execution. Necessity of $mh\in\Gamma$ holds at every positive level, since $mh\in K$.

For each remaining point take the unique proper face of $C$ containing it in its relative interior and repeat the calculation with that face as the new $K$. We recompute the cone, lattice and translation on the face, rather than intersecting the previous lattice with the span of the face. The dimension strictly decreases, and a linear space has no nonempty proper face and needs no facet tests. This gives a finite partition by rational equalities and inequalities. Take $B_0$ to be the largest of the bounds obtained above.

Each quotient $(V\cap\Z^q)/\Gamma$ is finite. Compute its exponent by Smith normal form, taking exponent one for the trivial group. Choose $M\ge B_0$ divisible by all these finitely many exponents. Then $Mh\in\Gamma$ on each nonrejected part, proving the assertion.
\end{proof}

\paragraph{Finite generation.}
For a rational polyhedral cone $C$ and a lattice $\Gamma$ spanning its ambient rational space, we can compute generators of $C\cap\Gamma$. Indeed, in a basis of $\Gamma$, splitting signs and adding slacks identifies this monoid as a linear image of $\{z\in\N^s:Dz=0\}$ for an integral matrix $D$. Its minimal nonzero solutions form a finite generating set~\cite[Sect.~4.1]{haase}; Presburger decidability~\cite[Theorem~1.2]{gs} tests when enumeration of that set is complete. In contrast, the following use of minimal elements does not require a membership test for $Y$.

\begin{lemma}\label{spec:monoid}
Let $G$ be an integral matrix with $s$ columns, $b$ a positive integer and $Y\subseteq G\N^s$. If $Y+bG\N^s\subseteq Y$, then $Y$ is a finite union of translates of $bG\N^s$.
\end{lemma}
\begin{proof}
For each $r\in\{0,\ldots,b-1\}^s$ the set
\begin{equation}\label{spec:minima}
                \{k\in\N^s:G(r+bk)\in Y\}
\end{equation}
is upward closed, hence a finite union of orthants by Dickson's lemma~\cite[Sect.~4.1]{haase}. Their images are translates of $bG\N^s$ by the vectors $G(r+bk)$ at the minimal $k$. Taking minima in coefficient space avoids any assumption that $G$ gives unique representations.
\end{proof}

We can now decide whether $\mathcal S$ is finitely generated, equivalently whether $\operatorname{cone}\mathcal S$ is closed. Take $G$ whose columns generate $C\cap\Gamma$ as a monoid. Since $K$ is a cone, a column has a positive multiple in $\mathcal S$ precisely when its $M$-multiple lies there, a condition decided by the partition of Proposition~\ref{spec:partition}. If $\operatorname{cone}\mathcal S$ is closed, each column is a finite conic combination of members of $\mathcal S$. The coefficients can be taken rational, so all tests succeed. Conversely, if all succeed, $\mathcal S$ contains $MG\N^s$. By additivity, Lemma~\ref{spec:monoid} applies with $Y=\mathcal S$ and $b=M$. The translation vectors and the columns of $MG$ generate $\mathcal S$. Finally, a finitely generated cone is closed. This test does not compute the translation vectors.

\subsection{The GCD and the Finite Exceptions}\label{sec:gcd}

\begin{proof}[Proof of Theorem~\ref{thm:grids}]
Use $B_0$ and $M$ from Proposition~\ref{spec:partition}. Rejection is equivalent to emptiness of $\levels(P_h)$ by~\eqref{eq:ray}; otherwise $M$ belongs to the spectrum. In the latter case let $g$ be the order of $h+\Gamma$ in $(V\cap\Z^q)/\Gamma$, computed by Smith normal form.
Thus $mh\in\Gamma$ exactly when $g\mid m$. Every admissible denominator is divisible by $g$, and every multiple of $g$ at least $B_0$ is admissible. In particular the spectrum contains $kg$ and $(k+1)g$ for sufficiently large $k$, so its gcd is $g$, regardless of the smaller levels. For $m\ge B_0$ with $g\mid m$, generate the integer execution at $mh$ and divide its states by $m$. No small level needs to be tested.
\end{proof}

For a fixed $h$ only finitely many levels remain in question. There is also a bound on where uncertainty can arise at level one as $h$ varies. In the relative interior used for a nonrejected part, an integral $h$ in its lattice is already feasible unless it lies in one of the strips $1\le\ell_i(h)<\ell_i(c)$. Indeed outside them $h-c\in C\cap\Gamma$. The face $\ell_i(h)=0$ was treated separately by the recursion.

\paragraph{A spectrum with gaps.}
Consider the loop
\[
              x'=x,\qquad 3(y'-y)=1,\qquad 1/12\le x\le1/9.
\]
A level $m$ must be $3n$ for a positive integer $n$, and $X=mx$ must be an integer with $3X\le n\le4X$. These conditions suffice by taking $y_0=0$. They are equivalent to $n=3a+4b$ for $a,b\in\N$: take $a=4X-n$, $b=n-3X$, and conversely $X=a+b$. The values $6,7,8$ are representable and one can add three. Hence
\[
             \levels(P_h)=\{9,12\}\cup\{m\in\Z:m\ge18,\ 3\mid m\}.
\]
Neither the gcd $3$ nor the level $15$ is admissible.

\paragraph{When can the execution be shared?}
A single execution works on every sufficiently large admissible grid of a nonempty spectrum if and only if $g$ itself is admissible. Indeed the two consecutive multiples used above already suffice: the grids at $kg$ and $(k+1)g$ intersect in $g^{-1}\Z^d$ by B\'ezout's identity. Conversely an execution at $g$ works on every admissible grid, and the spectrum then consists of all positive multiples of $g$. In the example with gaps, the choice of execution must therefore depend on the requested level.

\paragraph{Reversing the inequalities.}
Negating states identifies $Ax+Bx'\le h$ with $P_{-h}$. If $\levels(P_h)$ and $\levels(P_{-h})$ are both nonempty, both consist of all positive multiples of $g$. Indeed the monoid $\{m\in\Z:mh\in\mathcal I_{A,B}\}$ contains elements of both signs and hence is a subgroup: for members $u>0$ and $-b<0$, $-u=(b-1)u+u(-b)$, and similarly for $b$. Its positive part has gcd $g$. To realize any $m\in g\Z$, use Proposition~\ref{prop:gridquery} to obtain an integer execution at some $-bh$ with $b>0$. Add $j$ copies to the execution generated at $(m+jb)h$ for $j\ge0$ with $m+jb\ge B_0$.

\paragraph{Restricting the denominator primes.}
Let $G\subseteq\Q$ be a dense additive subgroup containing $1$. There is a $G$-valued execution with a common denominator if and only if the spectrum is nonempty and $1/g\in G$. Indeed, if a common denominator exists, the reduced denominators of all coordinates at all times range over a finite set. Their least common multiple $b$ is admissible, and $1/b\in G$ by the height criterion in Section~\ref{sec:lattices}. Since $g\mid b$, also $1/g\in G$. Conversely $G$ contains $1/d$ for arbitrarily large $d$, and together with $1/g$ it contains $1/\operatorname{lcm}(g,d)$. A sufficiently large such level is admissible.

For nonempty $S$ and a nonempty spectrum, an $R_S$-valued execution with a common denominator exists exactly when $\supp g\subseteq S$: take $gp^j\ge B_0$ with $p\in S$. Corollary~\ref{cor:primes} allows unbounded denominators. For $S=\varnothing$, only level one matters.

\section{Nontermination at a Prescribed Denominator}

Section~\ref{sec:spectrum} leaves finitely many tests $mh\in\mathcal I_{A,B}$ by~\eqref{eq:ray}. We first isolate one such test, then show why it is hard even though the initial state is free.

\subsection{Isolating One Denominator}

Write $H(x,x')=Ax+Bx'$ and $h_i^+=\max\{h_i,0\}$. For a positive integer $a$ in binary, freeze a new coordinate $t$ in a strip whose only level-$a$ point is its upper endpoint:
\begin{equation}\label{eq:isolate}
 \begin{gathered}
 t'=t,\qquad \frac{1}{2a+1}\le t\le\frac{1}{a},\\
 aH(z,z')+(a+1)(1-at)h^+\ge h .
 \end{gathered}
\end{equation}
Here $h^+$ is input data, so clearing denominators gives integer rows in polynomial bit time.

On an edge at level $m$ (on the grid $m^{-1}\Z^{d+1}$), $mt$ is a positive integer at most $m/a$. Hence there is no edge for $m<a$. At $m=a$ the relaxation vanishes: $t=1/a$ and $H(az,az')\ge h$. Thus $X\mapsto(X/a,1/a)$ is a bijection from integer paths of the original loop to level-$a$ paths of~\eqref{eq:isolate}, for every positive finite length and for infinite paths.

For $m>a$ take $j=\lfloor m/(a+1)\rfloor\ge1$. The choice of the lower endpoint ensures
\[
 j(a+1)\le m\le j(a+1)+a\le j(2a+1),\qquad
 \frac1{2a+1}\le\frac jm\le\frac1{a+1}.
\]
Thus $(0,j/m)$ gives a constant execution: the relaxation alone contributes at least $h^+$. This proves the spectrum assertion of Theorem~\ref{thm:unit}.

Both spectra have gcd one. In each, the least admissible denominator is also the least positive threshold for the divisibility law, either $a$ or $a+1$. Computing either minimum would decide integer nontermination; conversely an integer nontermination oracle resolves the finitely many exceptions left by Theorem~\ref{thm:grids}.

At $a=1$, Section~\ref{sec:gcd} shows that sharing an execution on all sufficiently large grids is equivalent to feasibility at level one. Likewise $\Z[1/2]$ and $\Z[1/3]$ separately admit the constant states $(0,1/2)$ and $(0,1/3)$, but a shared execution must lie in their intersection $\Z$.

\paragraph{The first positive layer.}
In~\eqref{eq:isolate} the left-hand side depends on $h$. We now encode \emph{all} thresholds of $H$ on one layer of a new system built from $A,B$ alone. The new thresholds vary independently.

\begin{proposition}
From $A,B$ one can construct in polynomial bit time an integral left-hand side in $d+3$ state coordinates with primitive rows (coefficients of gcd one), a primitive integral linear form $w$ on its threshold vectors $k$, and an integral linear map $\pi$ to $\Z^q$. For every integral $k$, integer paths of every finite length exist if and only if $w(k)\ge0$. For infinite integer executions the following hold:
\begin{itemize}
\item If $w(k)\ge2$, an execution always exists.
\item If $w(k)=1$, an execution exists exactly when $\pi(k)\in\mathcal I_{A,B}$. Projecting the starts of infinite integer executions at $k$ onto the first $d$ coordinates gives exactly the corresponding starts for $P_{\pi(k)}$. The restriction of $\pi$ to this layer has an integral affine right inverse.
\item If $w(k)=0$, existence is equivalent to a cycle in an explicitly computable finite graph.
\end{itemize}
\end{proposition}
\begin{proof}
Two different freedoms will cost one and two units of $w$, respectively: enlarging a box around the original state and relaxing the original rows. To choose the box growth rate we need a bound that keeps the \emph{actual integer start}. By Theorem~\ref{thm:fixed}, for every $g\in\Z^q$ and every start $x_0$ of an infinite integer execution at $g$, we may choose such an execution with
\[
 \|x_j\|_\infty\le C D^j,\qquad C=\|x_0\|_1+\|g\|_\infty+1,\qquad D=\max\{3,K+1\}.
\]
Indeed~\eqref{eq:stepbound} with modulus one bounds the growth factor of $\|x_j\|_1+\|g\|_\infty+1$ by $K+1$. Only $D$ enters the construction, and it is computable in polynomial bit time from $A,B$ alone.

Adjoin signed coordinates $y,v,z$ and put
\[
 U=2y'-(2D+1)y-v,\qquad T=v'-v-y,\qquad S=2z'-3z .
\]
For $k=(a,b,c,f,h,p^+,p^-)$, with four integer scalars, $h\in\Z^q$ and $p^+,p^-\in\Z^d$, use the rows
\[
 \begin{gathered}
 U\ge a,\qquad T\ge b,\qquad S\ge c,\qquad -U-2T-2S\ge f,\\
 H(x,x')+z\one\ge h,\qquad (y+z)\one+x\ge p^+,\qquad (y+z)\one-x\ge p^- .
 \end{gathered}
\]
All rows are primitive; in particular the fourth has coefficients $3,-2$ on $v,v'$. Set
\[
 w(k)=-a-2b-2c-f,\qquad \pi(k)=h+c\one .
\]
The first four rows give a budget on three nonnegative integer excesses:
\[
 (U-a)+2(T-b)+2(S-c)\le w(k).
\]
Negative width forbids even one edge. Center the added variables at the constant solution of zero excess,
\[
 \bar y=-b,\qquad \bar v=(1-2D)\bar y-a,\qquad \bar z=-c,\qquad
 (Y,V,Z)=(y-\bar y,v-\bar v,z-\bar z).
\]

\emph{Relaxation.} The excess $S-c=2Z'-3Z$ distinguishes three possibilities. With zero excess we can keep $Z$ arbitrarily large on any finite interval: take $Z_j=L3^j2^{n-j}$ for $0\le j\le n$. With one unit of this excess available, $Z'=\lceil3Z/2\rceil$ keeps $Z$ large forever since $2Z'-3Z\in\{0,1\}$. In both cases keep $(x,Y,V)=(0,0,0)$ and take $Z_0$ sufficiently large, choosing $L$ a large positive integer in the finite case. This gives every finite length for $w(k)\ge0$ and an infinite execution for $w(k)\ge2$.

In contrast, on an infinite integer execution with $w(k)\le1$ we must have $S=c$, so $2Z'=3Z$ makes $Z_0$ divisible by every power of two. Hence $Z=0$ throughout and the original rows require $H(x,x')\ge\pi(k)$. Since also $T=b$, the box evolves by
\[
 V'=V+Y,\qquad 2Y'=(2D+1)Y+V+\epsilon,\qquad 0\le\epsilon=U-a\le w(k).
\]

\emph{Width one.} Lift any admissible $x_0$ using the execution bounded by $C D^j$ at $g=\pi(k)$. Take $Z=0$, $V_0=0$ and
\[
 Y_0>C+|b+c|+\|p^+\|_\infty+\|p^-\|_\infty .
\]
Spend the available bit $\epsilon\in\{0,1\}$ to make $Y'$ integral. Then $V_j\ge0$ and $Y_j\ge D^jY_0$, so $y_j+z_j=Y_j-b-c$ suffices for both box inequalities. This gives equality of the projected start sets. The right inverse is $g\mapsto(0,0,0,-1,g,0,0)$.

\emph{Width zero.} Now $\epsilon=0$. The matrix on $(Y,V)$ and twice its characteristic polynomial are
\[
 M=\begin{pmatrix}(2D+1)/2&1/2\\1&1\end{pmatrix},\qquad
 2X^2-(2D+3)X+2D .
\]
The discriminant $(2D-1)^2+8$ lies strictly between $(2D-1)^2$ and $(2D)^2$ since $D\ge3$. The monic characteristic polynomial is irreducible over $\Q$ but not integral, so Lemma~\ref{lat:orbit} forces $Y=V=0$. The remaining graph has edges $H(x,x')\ge\pi(k)$ within the finite integer box
\[
 p^++(b+c)\one\le x\le -p^--(b+c)\one .
\]
An infinite path repeats a vertex there, and every cycle lifts with the three constant coordinates.
\end{proof}

Every threshold on the first positive layer thus admits every denominator $m\ge2$, since $w(mk)=m$. On that layer the gap between all finite lengths and an infinite execution is exactly the inverse image of $\Z^q\setminus\mathcal I_{A,B}$ under $\pi$.

\paragraph{One unit of precision.}
Even when every level is admissible, the integer problem can reappear in the value of a linear form. At level $m$ we evaluate the form on the \emph{integer numerators} obtained by multiplying each state by $m$. One unit then corresponds to $1/m$ on the original grid.

\begin{proposition}
Given $A,B$ and $g,h\in\Z^q$, one can construct in polynomial bit time a single loop in $d+3$ coordinates and an integral linear form constant along its executions. At each level $m\ge1$ its minimum value over infinite numerator executions is
\[
 f(m)=-m+2-\one_{\{g+mh\in\mathcal I_{A,B}\}} .
\]
Every integer above this minimum is attained. An execution of value $-m+2$ is explicit for every $m$.
\end{proposition}
\begin{proof}
Adjoin coordinates $r,y,z$ and take the form $-r$. The excess $\delta=m-r$ measures the cost of relaxing the rows. Impose the numerator constraints
\[
 \begin{gathered}
 r'=r,\qquad r\le m,\qquad y\ge m,\qquad z\ge0,\\
 0\le 2y'-3y\le\delta,\qquad 0\le 2(2z'-3z)\le\delta,\\
 H(x,x')+z\one\ge\delta g+mh .
 \end{gathered}
\]
These come from one loop: move $r$ to the left in the upper bounds and write the last rows as $H(x,x')+z\one+rg\ge m(g+h)$.

By the divisibility argument above, $y\ge m>0$ rules out $\delta=0$; for every $\delta\ge1$ take $y_0=m$ and $y'=\lceil3y/2\rceil$. At $\delta=1$ the doubled residual forces $2z'=3z$, hence $z=0$, so precisely the infinite integer executions at $g+mh$ lift. At every $\delta\ge2$ take $x=0$, $z_0\ge0$ at least every entry of $\delta g+mh$, and use the same ceiling update for $z$. This works even for $m=1$ since $r$ may be negative. The constant value is $-m+\delta$.
\end{proof}

Thus $f(m)/m$ tends to $-1$ but never equals it. The midpoint $-m+3/2$ has absolute error $1/2$. Strictly smaller error would decide integer nontermination even if the algorithm could choose and report any level $m\ge1$: set $h=0$ and round the estimate of $f(m)$.

Conversely, let an integral linear form be nonincreasing along integer edges. If its minimum initial value over infinite integer executions is finite, an integer nontermination oracle computes it. A source guard imposing an upper bound tests whether the minimum is at most that bound, since the guard then persists. Testing $\pm 2^j$ for increasing $j\in\N$ gives a bracket for binary search.

\subsection{EXPSPACE-Hardness with a Free Initial State}\label{int:budgetproof}

By~\eqref{eq:ray} and Theorem~\ref{thm:fixed}, the order of quantifiers for a prescribed denominator is
\[
 m\in\levels(P_h)\quad\Longleftrightarrow\quad
 \exists X\in\Z^d\ \forall n\in\N:\ \text{there is a length-$n$ integer path in $P_{mh}$ from $X$}.
\]
Each finite test is an integer linear feasibility problem, decidable in Presburger arithmetic~\cite[Sect.~3.1]{haase}. This proves the $\Sigma^0_2$ assertion of Theorem~\ref{thm:unit}.

For hardness we must enforce initialization despite the existential choice of $X$. In the Petri net simulation of Ben-Amram, Genaim and Masud~\cite[Lemma~8 and Theorem~5]{bgm}, $\Psi_M$ fixes the place counters to the marking $M$; the first firing uses the \emph{next} flags. Dropping $\Psi_M$ could allow an infinite computation from a different marking. In Ben-Amram's ranking-function reduction~\cite[proof of Theorem~4.3, (3)--(6)]{lasso}, a counter decreases by the sum of the simulated counters and reaching the target permits an infinite execution. With a free start one could begin in that final phase. We instead use a finite budget to force a return and an integer cost to force a complete simulation on every return.

\paragraph{A counter system with a free budget.}
Let $Q$ be a finite control set and $E$ a finite set of directed edges. Each edge $e$ carries $d_e\in\Z^k$ and $b_e\in\Z$; a vector $c\in\Z^k$ with $c\ge\one$ is common to all edges. The updates on $x\in\N^k$ and $z\in\Z$ are
\[
 x'=x+d_e,\qquad z'=z+c^\top x+b_e .
\]
A \emph{return} is a positive-length walk restoring the control, $x$ and $z$. In the budgeted version add one integer coordinate $L$ and require
\[
 L'=L,\qquad 0\le z,z'\le L .
\]
The initial budget is neither fixed nor bounded by the input.

To encode the table in one conjunction, store the \emph{next} edge in a selector $\eta\ge0$, $\sum_{e\in E}\eta_e=1$ at each endpoint. With $\mathrm{in}(p),\mathrm{out}(p)$ the edges entering and leaving $p$, impose
\[
 \begin{gathered}
 \sum_{e\in\mathrm{in}(p)}\eta_e=\sum_{e\in\mathrm{out}(p)}\eta'_e\qquad(p\in Q),\\
 x,x'\ge0,\qquad x'-x=\sum_e\eta_e d_e,\qquad z'-z=c^\top x+\sum_e\eta_e b_e .
 \end{gathered}
\]
Integrality selects one edge whose source is the current control; incidence matches consecutive choices. The common $c$ avoids multiplying a selector by an unbounded counter. Infinite walks lift by recording the edges, returns by repeating the first choice at the end, and projection recovers the corresponding walks. For a finite walk it suffices that the last control have an outgoing label: that last choice need not be enabled.

\begin{theorem}\label{thm:budget}
For the explicit binary tables above, existence of a return with unrestricted $z$ and integer nontermination with a free budget are equivalent and $\mathrm{EXPSPACE}$-complete. Hardness holds with $c_i=2$ for all $i$ and $b_e\in\{-1,1\}$ for all $e$. In positive instances there is a return whose length and required budget are both at most doubly exponential in the input size.
\end{theorem}
\begin{proof}
If $E$ is empty both answers are negative. Otherwise translate the $z$-values on a return so that the minimum is zero, take $L$ to be the new maximum and repeat. Conversely, on a budgeted execution every source satisfies
\[
 \|x\|_1\le c^\top x\le L-\min_{e\in E} b_e .
\]
Once $L$ is chosen only finitely many complete states can occur, so an infinite integer execution repeats one.

\paragraph{Hardness.}
A vector addition system with states (VASS) retains just the controls and updates $x'=x+d_e$ on $\N^k$. Coverability asks whether $(s,a)$ can reach $(t,x)$ with $x\ge b$. In variable dimension this is $\mathrm{EXPSPACE}$-hard even with unary encoding~\cite[Sects.~1--2]{vass}. The relevant source of hardness in Lipton's construction is parallel-program acceptance~\cite[Sects.~2 and~5]{lipton}, not exact reachability of a specified marking.

Keep the VASS edges and add two fresh controls $u,v$. At $u$ one may wait unchanged or depart to $s$ adding $a$. From $t$ one may enter $v$ subtracting $b$. At $v$ one may subtract any one coordinate unit vector on a self-loop or return unchanged to $u$. On \emph{all} edges put
\[
 z'-z=2\sum_{i=1}^k x_i+1-2\eta_{\mathrm{wait}} .
\]
Only a wait at $u$ with $x=0$ costs $-1$; every other step costs at least one.

The key observation applies even to finite paths with arbitrary starts. After a block of waits at zero, departure loads exactly $(s,a)$. The next visit to $u$, if any, must pass through $t\to v$, witnessing coverability. A return of total cost zero contains both a wait at zero and a positive step. Reading it cyclically therefore gives such a departure and revisit, without assuming where the return begins.

Conversely, start at $u$ with $x=0$ and $z=0$. Depart, follow a covering computation, subtract $b$, remove the surplus one unit at a time at $v$, and return to $u$ with $x=0$. If the positive costs sum to $H_0$, appending $H_0$ waits at zero restores the full state within budget $L=H_0$. Neither the budget nor the computation length enters the polynomial-time construction.

Every instance produced by this reduction admits an integer path of each length $n\ge1$: wait $n$ times from $u$ with $x=0$, $z=L=n$, for an initial $\ell_1$-norm of $2n+1$ including the selector. If covering fails, any budgeted path from any start has at most one block of waits at zero. That block and the increasing stretches on either side each have length at most $L$ since $0\le z\le L$. Thus \emph{every} start supporting $n$ steps then requires $L\ge n/3$.

\paragraph{The matching upper bound.}
Delete $z,L$ and weight an edge $e$ out of $(p,x)$ by $c^\top x+b_e$. Unlike the long-run average cost question for VASS~\cite{chovass}, restoring $z$ requires a nonempty closed walk of weight \emph{exactly zero}.

Such a walk exists precisely when there is a simple zero-weight cycle or two simple cycles of opposite signs in one strongly connected component. Necessity follows by cycle decomposition. For sufficiency, from a vertex on the negative cycle make a round trip to the positive cycle, repeating it enough to outweigh both connectors. For the resulting closed walks of weights $-a$ and $b$ at the same vertex, $a,b>0$, take $b$ copies of the first and $a$ of the second.

Only the \emph{nonpositive} simple cycles need a direct bound. Put $C=\max\{0,-\min_e b_e\}$. On such a cycle of length $j$ we have $\sum_{i<j}\|x_i\|_1\le Cj$ since $c\ge\one$. At least half its distinct vertices have $\|x_i\|_1\le2C$. Counting these vertices and then using the sum bound gives, also for $C=0$,
\[
 j\le N_0=2|Q|(2C+1)^k,\qquad \|x_i\|_\infty\le R=CN_0 .
\]
Put $F=Q\times\{0,\ldots,R\}^k$ and $J=\max_e\|d_e\|_\infty$ (zero if $k=0$). Accept if either test succeeds:
\begin{enumerate}
\item In the graph induced by $F$, find a simple zero-weight cycle or two simple cycles of opposite signs in one strongly connected component.
\item Find $v$ on a negative simple cycle in $F$ and $y=(p,Y)$ with $R<\|Y\|_\infty\le R+J$ such that $v,y$ are mutually reachable in the \emph{full} VASS graph.
\end{enumerate}
Indeed, a component containing a negative cycle either stays in $F$ or has a first exit along a path from the cycle, giving a pair in test~2. Conversely, mutual reachability in test~2 gives a nonempty closed walk at $y$. A shortest one is simple, hence positive since $y\notin F$. This supplies the opposite sign in the required component. Together with the bound on zero cycles this proves the criterion; the connecting paths need not stay in any prescribed box.

The numbers $N_0,R,J$ have polynomial bit length. The induced graph on $F$ has at most singly exponentially many vertices, so its components and an enumeration of simple cycles one at a time with signed weights fit in exponential space. In test~2 both named configurations have polynomial bit length. To use reversible reachability for vector addition systems, encode the control by a single token and split each edge through a private intermediate control. Move the token there from the source while applying the increment, then move it to the target. This tests the source even on a self-loop. The translation has polynomial size and paths between original tagged configurations correspond in both directions. Thus Leroux's $\mathrm{EXPSPACE}$ test~\cite[Theorem~10.7]{leroux} applies to each pair, which we try sequentially.

\paragraph{Length and budget.}
In test~1 take simple connecting paths. In test~2 use the doubly exponential path bound for reversible reachability~\cite[Corollary~10.6]{leroux} in both directions. The shortest cycle through $y$ is no longer than the round trip. On any of these paths or cycles of length $\ell$ the counters satisfy $\|x\|_\infty\le R+J+\ell J$. Hence the sum of absolute weights is also at most doubly exponential. One plus this sum on the connectors suffices as repetition count for the positive cycle, of weight at least one. Balancing as above uses only a fixed number of further sums and products of these bounds. Both the length and the required budget (the range of the partial weight sums) remain at most doubly exponential.
\end{proof}

The upper bound assumes the table or its specified encoding as input, not an arbitrary transition polyhedron. The lower bound transfers to integer nontermination and integer cycle existence for a single transition polyhedron. Applying~\eqref{eq:isolate} with $a=1$ to the budgeted loop preserves every positive-length integer path on $t=1$, including the arbitrarily long waits, and supplies an explicit constant execution at every $m\ge2$. This completes the proof of Theorem~\ref{thm:unit}.

Since $\mathrm{PSPACE}$ contains $\NP$ and is closed under complement, it contains $\coNP$ as well. The deterministic space hierarchy theorem gives $\mathrm{PSPACE}\subsetneq\mathrm{EXPSPACE}$~\cite[Example~4.6 and Theorem~3.2]{ab}. Hence neither integer nontermination nor its complement admits a sound and complete system of polynomial-size certificates verifiable in polynomial time.

\subsection{Bounded Transition Polyhedra and Shortest Cycles}\label{sec:cycles}

In Theorem~\ref{thm:budget} each budgeted execution stays in a finite set determined by its own initial state. Suppose instead that the whole real transition polyhedron is bounded.

\begin{theorem}\label{thm:bounded}
For bounded $P_h$, each of $\NT_{\R}(P_h)$, $\NT_{\Q}(P_h)$ and $\levels(P_h)\ne\varnothing$ is equivalent to feasibility of $(A+B)x\ge h$ over $\R$. Integer nontermination on this class is $\mathrm{PSPACE}$-complete. Hardness holds for some fixed state dimension and fixed number of rows, even when each integer state has at most one integer successor and the integer graph has at most one simple cycle up to cyclic shift.
\end{theorem}
\begin{proof}
Every execution is bounded. For this closed loop without a stem, the fixed-point lemma of Leike and Heizmann~\cite[Lemma~8]{leike} therefore gives $\NT_{\R}(P_h)$ exactly when $(A+B)x\ge h$ is feasible. The system is rational, so feasibility gives a rational point and hence a constant execution on some grid. Every grid execution is rational and hence real.

For the integer graph take an integer bound $M$ on absolute endpoint coordinates. If $W\ge1$ bounds the absolute input entries including $h$, then $M=(2d)!W^{2d}$ suffices: on a nonempty bounded polyhedron coordinate extrema occur at basic solutions~\cite[Sect.~8.5 and Theorem~8.5]{schrijver}, and Cramer's rule gives this bound. Thus $M$ has polynomial bit length. An infinite integer execution exists exactly when there is a cycle of length at most $(2M+1)^d$. Guess a start in the box, check edges until a positive-length return or this cutoff, and store only the start, current and next states and a binary counter. This takes nondeterministic polynomial space, hence deterministic polynomial space by Savitch's theorem~\cite[Theorem~4.12]{ab}.

For hardness, Appendix~\ref{app:bounded} encodes a fixed polynomial-space decider using one integer for the tape. A clock forces every integer cycle through a reset, and the reset restores the unique initialized state.
\end{proof}

For bounded loops, prescribing $m$ is also $\mathrm{PSPACE}$-complete: use~\eqref{eq:ray} for the upper bound. For hardness at any fixed $m\ge1$, replace $A,B$ by $mA,mB$; the numerator graph is the original integer graph, with the same successor and cycle restrictions.

In contrast, no polynomial in the table size bounds the bit length of the least feasible budget on positive instances of Theorem~\ref{thm:budget}. Otherwise we could guess such a budget and apply the same cycle search using $\|x\|_1\le L-\min_e b_e$ and $0\le z\le L$ on the cycle. This would put an $\mathrm{EXPSPACE}$-hard problem in $\mathrm{PSPACE}$.

\paragraph{Shortest cycles.}
Can the shortest integer cycle, when there is one, be bounded in terms of the dimension alone~\cite[Question~12]{carelli}? In dimension two take any integer $a\ge2$ and put
\[
 r(x,b)=x+1-ab,\qquad D(x,b):\quad 0\le x\le a-1,\quad 0\le r(x,b)\le a-1 .
\]
The entire loop is
\[
 D(x,b),\qquad x'=r(x,b),\qquad D(x',b').
\]
The bounds on $x,r$ bound $b$ as well, so the real relation is bounded and has fixed points with $b=b'=1/a$. At integer endpoints $b=\lfloor(x+1)/a\rfloor$ is forced, so $x$ advances by one modulo $a$ and $b'$ is again unique. Apart from isolated vertices the integer graph is one cycle of length $a$. Thus $O(\log a)$ bits and a constant number of rows suffice to prescribe the shortest cycle length. This answers Carelli's question negatively in the least possible dimension: in one variable the bound is two~\cite[Theorem~14]{carelli}.

The finite box argument above forces a cycle from one sufficiently long integer path. With a free budget even paths of every finite length need not suffice.

\section{Finite Paths and Infinite Integer Executions}\label{sec:finite}

The loop $x\ge1$, $x'=x-1$ admits an integer path of length $n$ from $n$ for every $n\in\N$, but no infinite execution. As in the coverability reduction, the initial state may depend on the length. We first decide whether all lengths are possible. We then show that requiring the \emph{same} integer start at every depth suffices for nontermination, even when that state has infinitely many successors.

\subsection{Arbitrarily Long Paths}

Fix $A,B\in\Z^{q\times d}$ and put
\[
 \mathcal F_{A,B}=\{h\in\Z^q:\ \forall n\in\N\ \exists x_0,\ldots,x_n\in\Z^d\quad
                  Ax_t+Bx_{t+1}\ge h\quad(0\le t<n)\}.
\]
Thus $\mathcal I_{A,B}\subseteq\mathcal F_{A,B}$, and the inclusion can be strict. We use the pencil $H(T)=A+TB$ on the original $d$ coordinates, without a constant coordinate. For the forward shift $S$, the vector $(H(S)x)_t=Ax_t+Bx_{t+1}$ records the left-hand sides (the \emph{row readings}) at time $t$. A subscript $J$ denotes restriction to the rows in $J$.

\begin{theorem}\label{fin:periodic}
From $A,B$ alone one can compute a row set $J$, an integer $\mu\ge1$ and an integer polynomial matrix $L(T)$ with $|J|$ columns, with the following properties.
\begin{enumerate}
\item For every $h\in\Z^q$ and $n\in\N$, deleting the rows outside $J$ preserves existence of an integer path of length $n$ with unrestricted endpoints.
\item The rows of $L$ form a basis of the polynomial left kernel $\{\ell\in\Q[T]^{1\times |J|}:\ell H_J=0\}$ over $\Q[T]$. A threshold $h\in\Z^q$ belongs to $\mathcal F_{A,B}$ if and only if there are sequences $u,z:\Z\to\Z^J$ and $v:\Z\to\Z^d$ with a common positive period satisfying, for all $t\in\Z$,
\begin{equation}\label{fin:compatibility}
 u_t\ge h_J,\qquad (L(S)u)_t=0,\qquad A_Jv_t+B_Jv_{t+1}-u_t=\mu z_t.
\end{equation}
\end{enumerate}
Membership in $\mathcal F_{A,B}$ is decidable. If it fails, one can compute the exact maximum length, possibly zero.
\end{theorem}

A long integer path need not revisit a state. We look instead for repetition of its left-hand sides and its states modulo $\mu$. Deleting groups of rows that can be increased without affecting the others leaves only finitely many such records away from the ends of a path. In the other direction we must lift a periodic record to a path on each finite interval, not to a periodic path: $v$ witnesses only a congruence.

\begin{proof}
Start with all rows in $J$. Whenever $J$ is nonempty, compute a Smith form over $\Q[T]$,
\[
 U H_J V=\operatorname{diag}(f_1,\ldots,f_r,0),
\]
where the right side is rectangular, the $f_i$ are nonzero and $U,V$ have polynomial inverses. Take $L$ to be the last $|J|-r$ rows of $U$. Indeed, $\ell H_J=0$ exactly when the first $r$ entries of $\ell U^{-1}$ vanish, proving the basis assertion.

\paragraph{Deleting rows.}
Test for $\rho\in\R$ and $w\in\R^J$ satisfying
\[
 \rho>0,\qquad w\ge0,\qquad \one^{\mathsf T}w=1,\qquad L(\rho)w=0.
\]
This is an existential formula over the reals~\cite[Theorem~13.15]{basu}. Testing the possible supports of $w$ by the same decision procedure identifies a feasible one if any exists. On success delete that support from $J$ and recompute the Smith form. At most $q$ deletions are possible.

The following consequence of Smith form will also be useful in Appendix~\ref{semi:proofs}. For any polynomial matrix $H_J$ with polynomial left kernel basis $L$, an output $u_n=\rho^n p(n)$ at $\rho\ne0$ with polynomial $p$ lifts to a state sequence of the same form exactly when $L(S)u=0$. Indeed unimodular operations preserve these modes. Each nonzero diagonal polynomial acts onto them: $S-\rho$ acts on $p$ by $\rho$ times forward difference, which is onto by antidifferencing, and a factor nonzero at $\rho$ acts invertibly by triangularity in each bounded degree. Thus only the zero rows impose restrictions. This argument works over $\R$ or $\C$, also when some $f_i(\rho)=0$.

For the deletion take $u_t=\rho^t w$, so $L(S)u=0$. On any prescribed finite interval, scale the resulting real lift so that the left-hand sides are at least one on the support of $w$ and zero on the other current rows. These finite requirements are rational weak inequalities and equalities, so they have a rational solution. Clearing denominators gives an integer sequence with the same properties. Adding a sufficiently large integer multiple to any path on the retained rows restores the deleted inequalities without changing the retained values. Neither endpoint is prescribed. Undoing the deletions in reverse order proves part~1. If $J$ becomes empty, take $L$ empty and $\mu=1$; all lengths are possible and the zero sequences suffice in~\eqref{fin:compatibility}.

\paragraph{Realizing compatible values on finite intervals.}
Suppose $J\ne\varnothing$ and the test fails. Scale $U$ and $V$ by positive integers to make all coefficients integral, updating $L$ and the diagonal accordingly. Both determinants are still nonzero constants. Let $c_i$ be the positive gcd of the coefficients of $f_i$ and put $\mu=\operatorname{lcm}_{1\le i\le r}c_i$, with empty lcm one. This fixes all the data in~\eqref{fin:compatibility} independently of $h$.

Given sequences satisfying~\eqref{fin:compatibility}, put $b=u-H_J(S)v=-\mu z$. Then $L(S)b=0$. We seek an integer correction $V(S)y$ to $v$ that realizes $b$ on $0\le t<n$. Periodicity is not needed for this step.

For any primitive nonzero $g\in\Z[T]$, the equations $(g(S)y)_t=a_t$ on a finite interval are solvable over the integers for every integer right-hand side if the endpoints are free. Indeed, modulo every prime the rows of the coefficient matrix are translates of a nonzero polynomial. They are linearly independent since a polynomial ring over a field has no zero divisors. The matrix has full row rank over $\Q$, and no integer Smith invariant can be divisible by a prime. This proves surjectivity.

Inverting $U(S)$ may look ahead, so we solve the diagonal equations on a longer interval. Let $p\ge0$ bound the entry degrees of $U^{-1}$. For each $i\le r$ solve
\[
       ((f_i/c_i)(S)y_i)_t=(U(S)b)_{t,i}/c_i\qquad(0\le t<n+p).
\]
The right side is integral since $c_i\mid\mu$ and $U$ has integer coefficients. Extend the solutions arbitrarily to integer sequences and set unused coordinates to zero. By the diagonal form and $L(S)b=0$, the sequence $U(S)(H_J(S)V(S)y-b)$ vanishes on $0\le t<n+p$. Applying $U^{-1}(S)$ gives $H_J(S)V(S)y=b$ on $0\le t<n$. Thus $x=v+V(S)y$ realizes $u$ on that interval. Restoring deleted rows preserves these values. The states need not have the residues of $v$, nor be periodic.

\paragraph{A polynomial identity with nonnegative coefficients.}
To prove necessity and decide the test, we claim that one can find a polynomial row $\lambda$ such that
\begin{equation}\label{fin:positive}
 \lambda H_J=0,\qquad \lambda_i\in\N[T]\setminus\{0\}\quad(i\in J).
\end{equation}
The same obstruction that stops deletion also bounds the surviving readings. We need a nonnegative dependence involving shifts of every surviving row, not just a dependence at one rate. Apply the local--global criterion of Einsiedler, Mouat and Tuncel~\cite[Theorem~1.3]{emt} to the row module of $L$ over $\R[T,T^{-1}]$.

For each $t>0$, failure of the deletion test separates zero strictly from the convex hull of the columns of $L(t)$. Thus for each such $t$ some row $c$ gives $cL(t)>0$, the numerical condition. In one variable the only directions are towards zero and infinity. At each end, Lemma~\ref{real:basis} applied to $cL(t)\ge\one^{\mathsf T}$ gives one rational-function choice of $c$ on a whole end interval (use $1/t$ at infinity). Clear denominators by a common square. The resulting polynomial row $cL$ is strictly positive there, so in each component its lowest term at zero, respectively highest term at infinity, has positive coefficient. This verifies the directional condition, with possibly different rows at the two ends.

The criterion gives a row in the module with every component nonzero and all coefficients nonnegative. Shift by a common power of $T$ to remove negative exponents. The row annihilates $H_J$; after scaling it satisfies $\lambda_i(1)\ge1$ for all $i$. At fixed degree these conditions and coefficientwise nonnegativity are rational linear constraints. Searching increasing degrees therefore finds a rational solution, and clearing denominators gives~\eqref{fin:positive}.

\paragraph{Bounding the interior of a path.}
Write $\lambda_i(T)=\sum_j\lambda_{ij}T^j$, $D_0=\max_i\deg\lambda_i$ and $C=-\lambda(1)h_J$. On a path of length $n$ put $u_t=A_Jx_t+B_Jx_{t+1}$. By~\eqref{fin:positive},
\[
 \sum_{i\in J}\sum_j\lambda_{ij}(u_{t+j,i}-h_i)=C
      \qquad(0\le t<n-D_0).
\]
For any solution of~\eqref{fin:compatibility} the same identity holds at all times, since $\lambda$ belongs to the row span of $L$ over $\Q[T]$. Thus $C<0$ rules out both length $D_0+1$ and a periodic solution. Otherwise choose $j_i$ with $\lambda_{i j_i}>0$ for each $i$. Applying the identity at $t-j_i$ bounds the $i$th slack at $t$. Hence for $D_0\le t<n-D_0$ we have
\[
 u_t\in F_h=\prod_{i\in J}\bigl([h_i,h_i+\lfloor C/\lambda_{i j_i}\rfloor]\cap\Z\bigr).
\]
This bound holds everywhere on a periodic solution.

\paragraph{The finite graph.}
Use the alphabet $F_h\times(\Z/\mu\Z)^d$ with symbols $(u_t,\bar v_t)$. Choose a window length $w\ge2$ greater than all entry degrees of $L$. For each window test at its first index $t$ that
\[
 (L(S)u)_t=0,\qquad A_J\bar v_t+B_J\bar v_{t+1}\equiv u_t\pmod\mu.
\]
Each passing window gives an edge from its prefix of length $w-1$ to its suffix of that length. A nonempty cycle gives a periodic pair: choose periodic integer representatives $v$ of its residues and recover $z$ by division in~\eqref{fin:compatibility}. Conversely every periodic solution gives a closed walk by the bound on $u$.

Now take an actual path, trim $D_0$ edges at each end and record the retained values $u_t$ and the source states modulo $\mu$. Every window passes, since $LH_J=0$. There are at most $V_h=(|F_h|\mu^d)^{w-1}$ vertices, so a path of length $2D_0+w-1+V_h$ already gives a cycle of length at most $V_h$. This proves necessity and gives a finite test for membership. On a negative answer, test the original integer systems by binary search below the infeasible length just obtained (or $D_0+1$ if $C<0$). The maximum is exact since length zero is always possible and paths can be truncated.
\end{proof}

\subsection{Compactness at a Fixed Initial State}

The periodic data of Theorem~\ref{fin:periodic} need not realize any particular initial state. We now keep the start, even if it has infinitely many successors. The key is to bound the first successor independently of the requested depth and of all but a short prefix of the thresholds.

\begin{theorem}\label{thm:fixed}
Fix $A,B\in\Z^{q\times d}$ and prescribe any sequence of thresholds $h^{(t)}\in\Z^q$, so edge $t$ requires $Ax_t+Bx_{t+1}\ge h^{(t)}$. From a given $Z\in\Z^d$ an infinite integer execution exists if and only if for every $n\in\N$ there is an integer path of length $n$ from $Z$. This remains true if we prescribe a residue vector modulo a fixed integer $q_0\ge1$ at every time, using the corresponding prefix for each finite path.

More precisely, one can compute a positive integer $K$ in polynomial bit time from $A,B$ alone. Every finite or infinite integer path admits a replacement $X$ of the same length under the same thresholds. It preserves the start and residues and satisfies on each edge
\begin{equation}\label{eq:stepbound}
 \|X_{t+1}\|_1\le K\bigl(\|X_t\|_1+q_0+\eta_t\bigr),\qquad
 \eta_t=\max_{t\le j\le t+3d}\|h^{(j)}\|_\infty ,
\end{equation}
where only edges of the path are included in the maximum.
\end{theorem}
\begin{proof}
If $q=0$, use least nonnegative residue representatives after the start and take $K=d+1$. Otherwise let $D$ be the maximum of two and the absolute entries of $A,B$. Consider a finite path of length $n\ge1$ from $Z$. We will subtract large homogeneous contributions to its first successor. The difficulty is to stop each subtraction without breaking the continuation.

\paragraph{Which contributions can be large?}
Put $s=d+1$ and $\ell=\min\{n,s+2d\}$. Split the first $\ell+1$ states into positive and negative parts. Together with $e=1$ they give a point of the cone in nonnegative coordinates defined by
\[
 A(y_t^+-y_t^-)+B(y_{t+1}^+-y_{t+1}^-)\ge e h^{(t)}\qquad(0\le t<\ell).
\]
There are at most $N_d=2d(3d+2)+1$ coordinates. Normalize their sum to one and use the vertices of this bounded section~\cite[Theorem~8.5]{schrijver}. Undoing normalization and eliminating dependent terms gives a nonnegative combination of at most $N_d$ integral extreme ray generators. Set $R=N_d!D^{N_d}$. Cofactors of independent active rows bound the generator entries by $R(1+\eta_0)$ since thresholds occupy just one column. On rays with $e=0$ the bound is $R$: include the active row $e=0$ and expand along it.

The coefficients of rays with $e>0$ sum to at most one. Among the others, those with nonzero initial split coordinates have coefficients summing to at most $\|Z\|_1$. Only rays with both $e=0$ and zero start remain. Taking differences of their split coordinates gives paths $r$ with
\[
 r_0=0,\qquad (H(S)r)_t\ge0\quad(0\le t<\ell),\qquad H(T)=A+TB.
\]
For each such ray we aim to reduce its coefficient $\alpha$ below $q_0R$ at the first successor. When $\ell=n$, subtract $q_0\lfloor\alpha/q_0\rfloor$ copies of $r$: the remaining combination is nonnegative and the residues are unchanged. For $\ell<n$, the next edge need not survive a cut at $\ell$. We use the extra $2d$ edges to identify the rows on which we must return to zero exactly, then to carry out the return.

\paragraph{Rows forced to equality.}
Set $R_0=d!(2D)^d+2$. Every minor of $H$ has coefficient $\ell_1$-norm at most $R_0-2$, so each nonzero minor has its leading sign on $(R_0-1,\infty)$. Use Lemma~\ref{real:minors} there, writing $I,J$ for $I_0,I_+$ and $p,w^j$ for the integral dependence and directions.

We claim $(H_I(S)r)_t=0$ for $0\le t<\ell-d=s+d$. For nonempty $I$ extend $r$ by zero at negative indices and arbitrarily after $\ell$. Then $u=H_I(S)r$ vanishes at negative times, including $-1$ since $r_0=0$. Put $e_i=\deg p_i$ and $e_*=\max_i e_i\le d$. Read $p(S)u=0$ successively at $t=-e_*,\ldots,\ell-1-e_*$. All lower-degree terms vanish by negative time or an earlier step. What remains is a positive combination of the nonnegative $u_{t+e_i,i}$, forcing each to vanish. This covers the claimed range.

\paragraph{Returning to zero.}
Each of $r_0,\ldots,r_s$ has $d$ further equality steps, so lies in the source space of Lemma~\ref{com:source} for $A_Ix+B_Iy=0$. In this space $r_s$ was reached from zero and hence lies in the controllable subspace. Lemma~\ref{lem:feedback} gives a rational return to zero in $d$ equality steps, padding with zeros if needed.

Solve just these steps with endpoints $r_s,0$ in the original equations. Cramer's rule on independent rows and columns, with nonbasic variables zero, gives a common denominator $1\le b_r\le R$: there are fewer than $N_d$ unknowns and the coefficient matrix has entries bounded in absolute value by $D$. Clearing it gives an integer sequence $c^r$ agreeing with $b_r r$ through state $s$, satisfying $H_I(S)c^r=0$ and vanishing from state $s+d$ on.

Subtract $q_0\lfloor\alpha/(q_0 b_r)\rfloor$ copies of $c^r$ for each ray under consideration. Through state $s$ a nonnegative combination remains with less than $q_0 b_r$ of each such ray. Rows of $I$ are unchanged everywhere. Thus only rows of $J$ at edges $s,\ldots,s+d-1$ may have deficits.

\paragraph{Repair without changing the first successor.}
Take $a_t=0$ for $t<s$, $a_t=R_0^{t-s}$ for $t\ge s$, and put $v=\sum_{j\in J}w^j(S)a$. The delay $s=d+1$ ensures $v_0=v_1=0$ since $\deg w^j\le d-1$. Also $H_I(S)v=0$. For each nonzero $f=H_i w^j$, a signed minor, $(f(S)a)_t$ either vanishes or uses a terminal segment of the coefficients of $f$ including its positive leading term. That term dominates by the choice of $R_0$; for $t\ge s$ the value is $R_0^{t-s}f(R_0)>0$. Hence $H(S)v\ge0$ everywhere and every $J$-row is strict from edge $s$ on. Adding a sufficiently large integer multiple of $q_0v$ repairs all deficits and preserves the start, first successor and residues.

\paragraph{From one successor to an infinite branch.}
In both cases the ray bounds give
\[
 \|X_1\|_1\le 2dR(1+\eta_0+\|Z\|_1+N_d q_0 R),\qquad K=2dR(1+N_d R).
\]
We can compute $K$ in polynomial bit time without enumerating rays. Repeating on successive suffixes fixes each earlier bound and proves~\eqref{eq:stepbound} with the truncated windows for finite paths.

For the prescribed infinite sequences use the \emph{full} windows even on finite prefixes. This only enlarges the bounds and makes them independent of the prefix length. Paths from $Z$ satisfying them and the prescribed residues form a finitely branching tree. Paths at all depths therefore give an infinite branch by K\H{o}nig's lemma. The converse is truncation. Taking the residues of any given infinite path gives its replacement, and $q_0=1$ removes the residue restriction.
\end{proof}

For constant threshold $mh$ the last term in the bound is $m\|h\|_\infty$. For fixed computable threshold and residue sequences, nontermination from a specified integer start belongs to $\Pi^0_1$: successive finite tests semidecide termination and give the exact maximum length when finite.

The integer hypothesis matters. From the rational state $(x,y,b)=(1,2,1)$ consider
\[
 x\ge1,\quad x'=y,\quad b'=0,\quad 0\le b\le1,\quad 0\le y'-4x+y\le2b.
\]
The first step gives $x_1=2$ and allows $2\le y_1\le4$. Thereafter~\eqref{eq:strip} at width zero forces $y_1=2r$ on an infinite execution, where $r=(\sqrt{17}-1)/2$. This irrational choice gives $x_t=2r^{t-1}>1$ for $t\ge1$. At each fixed depth these strict margins persist for a sufficiently close rational $y_1$ followed by the exact recurrence. Thus every finite depth is possible from this start but no infinite rational execution is.

\subsection{The Minimum Size of an Initial State}\label{sec:min-start}

Now allow the initial state to depend on the requested length $n\in\N$. For $P=P_h$ put
\[
 a_n(P)=\min\{\|x_0\|_1:x_0,\ldots,x_n\text{ form an integer path in }P\},
 \qquad \min\varnothing=+\infty.
\]
Only the initial state is charged. Each term is computable by integer linear optimization, and truncation makes the sequence nondecreasing. In fact
\[
 \sup_{n\in\N}a_n(P)=\min\{\|x_0\|_1:x\text{ is an infinite integer execution of }P\}.
\]
Prefixes give $\le$. If the supremum is finite, the ball of that radius contains finitely many integer starts, one of which supports arbitrarily long paths. Theorem~\ref{thm:fixed} gives an infinite execution from that very state.

Thus $h\in\mathcal I_{A,B}$ exactly when $a_n(P_h)$ stays bounded. Theorem~\ref{fin:periodic} decides whether some depth is infeasible. The remaining possibility is divergence through finite values. This can be exponential: $3x'=5x+1$ gives $3(2x'+1)=5(2x+1)$, so $3^n\mid 2x_0+1$ at depth $n$. This odd multiple is nonzero, and $x_t=(3^{n-t}5^t-1)/2$ attains the resulting lower bound $a_n=(3^n-1)/2$.

To describe the opposite extreme, define, for $m,j,n\in\N$,
\[
 g_0(m)=2m,\qquad g_{j+1}(m)=g_j^{\circ m}(1),\qquad
 \ell_j(n)=\min\{m\in\N:g_j(m)\ge n\},
\]
where the superscript denotes iteration. Thus $g_1(m)=2^m$ and $\ell_2(n)=\log^* n$ for $n\ge1$, counting base-two logarithms until the value is at most one. Each $g_i$ is strictly increasing and $g_i(v)\ge2v$ for $v\ge1$, inductively since $g_{i+1}(v)\ge2^v\ge2v$. Also $g_{i+1}(v)\ge g_i(v)$ there: the first $v-1$ iterations already give at least $v$.

\begin{proposition}\label{fin:inverse}
For every $j\ge2$ there is a single loop $Q_j$ of size polynomial in $j$ that terminates from every integer state and satisfies
\[
                \ell_j(n)-C_j\le a_n(Q_j)\le\ell_j(n)+1\qquad(n\ge1)
\]
for an effective constant $C_j$.
\end{proposition}
\begin{proof}
The intended computation turns $m$ units of one counter into $g_j(m)$ steps of waiting. For the lower bound we must also control starts inside this computation, with arbitrary auxiliary counters and early exits.

Use nonnegative counters $x,y,r_1,\ldots,r_j$, controls $L_i,R_i$ for $0\le i\le j$ and a final control $R_{j+1}$. The table lists all moves. Unmentioned counters stay unchanged; the only enabling condition is nonnegativity of the resulting counters.
\[
\begin{array}{ccl}
 \text{move}&\text{range}&\text{changes}\\ \hline
 L_0\to L_0 && \Delta x=-1,\ \Delta y=2\\
 L_0\to R_0 && \text{none}\\
 R_0\to R_0 && \Delta y=-1,\ \Delta x=1\\
 L_i\to L_i &1\le i\le j& \Delta x=-1,\ \Delta r_i=1\\
 L_i\to R_i &1\le i\le j& \Delta x=1\\
 R_i\to L_{i-1} &1\le i\le j& \Delta r_i=-1\\
 R_i\to R_{i+1} &0\le i\le j& \text{none}\\
 R_{j+1}\to R_{j+1} && \Delta x=-1
\end{array}
\]
Use the edge selectors of Section~\ref{int:budgetproof} without cost or budget. Every control has an outgoing label even if no move is enabled, so finite paths can always be labelled at the last state. The conjunction has polynomial size in $j$ and the selector costs exactly one unit of initial norm on every positive-length path.

The exit from level $i$ is $R_i\to R_{i+1}$. At level zero the self-loops consume first $x$, then $y$. At level $i>0$ the loop at $L_i$ consumes $x$ and each call $R_i\to L_{i-1}$ spends one unit of $r_i$ that lower levels cannot replenish. Inductively, a path starting anywhere at or below level $i$ must stop or exit level $i$ in finite time. At $R_{j+1}$ every move decreases $x$, proving termination from every start.

Enter $L_i$ with $x=m$ and $y,r_1,\ldots,r_i$ zero. Exhausting each transfer and making every available call gives $x=g_i(m)$ at exit with these auxiliaries again zero. Indeed level zero doubles $x$; level $i>0$ transfers $m$ units to $r_i$, sets $x$ to one and calls level $i-1$ exactly $m$ times. Higher counters are untouched. Starting at $L_j$ with $m=\ell_j(n)$ permits at least $n$ moves at the final control alone, giving the upper bound.

\paragraph{Bounding paths from arbitrary controls.}
Call the sum of $x,y,r_1,\ldots,r_i$ the mass at level $i$. For a path starting at level $i$ or below with mass $s$ at level $i$, we claim that up to and including the first exit from level $i$ this mass is at most $g_i(b)$, where
\[
 b=s\quad\text{for a start at }L_i,\qquad b=s+i\quad\text{for any other start}.
\]
The sharper bound at $L_i$ prevents paying an additive penalty on \emph{each} call. At level zero only the loop at $L_0$ increases mass, by one at most $s$ times.

Let $i>0$, $f=g_{i-1}$, and call the mass at level $i-1$ the lower mass. We reserve one iteration of $f$ for each unit of $r_i$. If $r_i=k$ on first reaching $R_i$, the lower mass there is at most $g_i(b-k)$:
\begin{itemize}
\item From $L_i$, loading preserves mass, even if stopped early. The increment on entering $R_i$ leaves lower mass $s-k+1\le2^{s-k}\le g_i(s-k)$.
\item Otherwise $r_i$ retains its initial value $k$. With $u=s-k$, induction bounds the lower mass all the way to $R_i$ by
\[
 f(u+i-1)\le f(g_i(u+i-1))=g_i(b-k).
\]
This includes a start at $R_i$ since $u\le f(u+i-1)$.
\end{itemize}
These bounds also control prefixes stopping before $R_i$. Each call spends one unit of $r_i$ and enters $L_{i-1}$, so by the sharp induction bound lower mass $v$ at entry stays at most $f(v)$ throughout the call. Since $f(g_i(t))=g_i(t+1)$, total mass after $a$ calls, and during call $a$ for $a\ge1$, is at most
\[
                    k-a+g_i(b-k+a)\le g_i(b)\qquad(0\le a\le k),
\]
using strict increase on the integers. This completes the induction.

The final control only decreases mass. For initial counter sum $s$ every counter therefore stays at most $g_j(s+j)$. No complete state can repeat by termination. Counting the $c_j$ move labels and $j+2$ counters bounds the length by
\[
                      c_j(1+g_j(s+j))^{j+2}.
\]
Increasing the argument by one absorbs this polynomial for large $s$: for $j\ge2$, $g_j(t+1)=g_{j-1}(g_j(t))\ge 2^{g_j(t)}$, and $2^v$ dominates $c_j(1+v)^{j+2}$ beyond an effective cutoff by successive ratios. Increasing the shift $j+1$ to cover the finitely many smaller $s$ gives a length bound $g_j(s+C_j)$ for all $s$. Thus $n$ steps require $s\ge\ell_j(n)-C_j$, as claimed.
\end{proof}

Each further level gives strictly slower divergence. For $j\ge2$ and $m=\ell_{j+1}(n)\ge2$ we have $n>g_{j+1}(m-1)=g_j(g_{j+1}(m-2))$. Hence $\ell_j(n)>g_{j+1}(m-2)\ge2^{m-2}$, so $\ell_{j+1}(n)=o(\ell_j(n))$. In particular $a_n(Q_3)=o(\log^* n)$.

\paragraph{Preserving the integer question with small starts.}
For loops $P^{(0)},P^{(1)}$ on disjoint coordinates $x,y$ with data $(A_i,B_i,h_i)$, add a frozen integer $e'=e$, $0\le e\le1$, and impose
\[
 A_0x+B_0x'\ge(1-e)h_0,\qquad A_1y+B_1y'\ge e h_1.
\]
For $e=i$ the $i$th block obeys its original rows throughout and the other block can stay at zero. Projection and extension by zero give nontermination exactly when either block admits an infinite integer execution. At every depth $n\ge1$ the minimum initial norm is exactly
\[
                       \min\{a_n(P^{(0)}),\ 1+a_n(P^{(1)})\},
\]
including the cost of $e$. For each fixed $j\ge2$, taking $P^{(0)}=Q_j$ from Proposition~\ref{fin:inverse} thus preserves integer nontermination of arbitrary $P^{(1)}$ in polynomial time while ensuring $a_n\le\ell_j(n)+1$ at every positive depth.

Even under this bound it is $\mathrm{EXPSPACE}$-hard to distinguish bounded $a_n$ from $a_n=\ell_j(n)+O_j(1)$, in particular from $\log^* n+O(1)$ when $j=2$. Use as $P^{(1)}$ the budgeted loop of Section~\ref{int:budgetproof} before isolating a denominator. If covering succeeds, one returning state suffices for all depths. Otherwise $a_n(P^{(1)})\ge n/3$ by the budget lower bound. Since $\ell_j(n)\le\ell_2(n)=\log^* n$, the displayed minimum then equals $a_n(Q_j)$ for all sufficiently large $n$, with a cutoff depending only on $j$.

\paragraph{No primitive recursive bound on the required depth.}
For a loop terminating from every integer start and a budget $s\in\N$, there is a first depth $n$ with $a_n>s$. No primitive recursive function of the binary description length and $s$ bounds this depth uniformly. In fact for every primitive recursive $p:\N^2\to\N$ there is a fixed $j\ge2$ such that
\[
                 a_{p(|Q_j|,s)}(Q_j)\le s
                 \qquad\text{for all sufficiently large }s,
\]
where $|Q_j|$ is the binary description length and $a_0=0$.

For this particular hierarchy each primitive recursive function is bounded by $g_i^{\circ c}(X)$ for fixed $i,c$, where $X$ is the maximum of two and all arguments. Indeed $g_0(X)$ bounds the initial functions. For composition raise the bounds to a common level and add the outer iteration count to the largest inner count. In primitive recursion a common bound for the base and step functions costs at most $c(X+1)$ iterations, since each successive bound dominates $X$ and the preceding value. One level increase suffices:
\[
 g_i^{\circ c(X+1)}(X)\le g_{i+1}(X+c(X+1))\le g_{i+1}^{\circ C}(X).
\]
Here $g_i^{\circ X}(1)\ge X$ and $2^{C-1}\ge1+2c$ suffices by doubling. This proves the bound by induction.

For the given $p$ take $j=i+2$. For $s\ge\max\{2,|Q_j|\}$ large enough that $2^{s-2}\ge s+c$,
\[
 p(|Q_j|,s)\le g_i^{\circ c}(s)\le g_{i+1}(s+c)\le g_{i+2}(s-1),
\]
since $g_{i+1}^{\circ(s-2)}(1)\ge2^{s-2}$. Starting at $L_j$ with $s-1$ units of $x$ and one selector unit realizes this depth. The argument does not exclude a recursive depth bound.

\subsection{The Least Growth Rate of an Infinite Execution}

We now minimize over genuine infinite executions, rather than over a new initial state at each depth. For an infinite sequence $x$ define
\[
 \underline g(x)=\liminf_{n\to\infty}(1+\|x_n\|_1)^{1/n},\qquad
 \overline g(x)=\limsup_{n\to\infty}(1+\|x_n\|_1)^{1/n}.
\]
A small lower rate only gives small states along a subsequence. We will obtain a bound at \emph{every} time, possibly from a different initial state.

Let a finite directed graph carry a threshold $h^e\in\Z^q$ on each edge $e$, with the same $A,B$ on all edges. Fix an integer modulus $q_0\ge1$. A word specifies an infinite walk $e_0,e_1,\ldots$ and a residue $\xi_n\in(\Z/q_0\Z)^d$ at every index. An integer \emph{lift} of that word is a sequence $x$ in $\Z^d$ satisfying
\[
           Ax_n+Bx_{n+1}\ge h^{e_n},\qquad x_n\equiv\xi_n\pmod{q_0}
           \qquad(n\in\N).
\]
Thus the initial representative is free. We allow any family of words, even a singleton or a family not effectively given. A single loop with unrestricted integer states corresponds to one edge and $q_0=1$.

The recurrence below also controls growth on blocks in Section~\ref{sec:semilinear}. Its crucial property is that its state can be recovered from one physical state and finitely many left-hand sides, without bounds on neighboring physical states.

\begin{lemma}\label{fin:companion}
Let $H(t)=H_0+tH_1$ be a rational pencil, $u=H(S)x$, and let $UHV$ be a Smith form over $\Q[t]$. Write its nonzero entries as $t^{e_i}f_i(t)$ with $f_i(0)\ne0$. Put $y=V^{-1}(S)x$ and let $Y_n$ concatenate the windows of $\deg f_i$ consecutive terms of the coordinate sequences $y_i$ starting at $n+e_i$, omitting empty windows. There are an invertible rational matrix $D$, a constant rational matrix $C$ and rational polynomial matrices $F,R$ such that
\begin{equation}\label{fin:window}
 \begin{aligned}
 Y_{n+1}&=D Y_n+(F(S)u)_n,\\
 Y_n&=CH_1x_n+(R(S)u)_n,\qquad -DCH_1=CH_0.
 \end{aligned}
\end{equation}
Over $\Q$ or $\R$, every $Y_0$ occurs with $u=0$. Thus $CH_1$ is onto and its row space lies in the intersection of the two row spaces of $H_0,H_1$. The polynomial $g=\prod_i f_i$, of degree $\dim Y$, divides every minor of $H$ of order $\operatorname{rank}_{\Q(t)}H$; its roots are exactly the eigenvalues of $D$.
\end{lemma}
\begin{proof}
The constrained coordinates satisfy $S^{e_i}f_i(S)y_i=(U(S)u)_i$. Solving for the last term gives the first equation with $D$ the direct sum of the invertible companion matrices of the nonconstant $f_i$. For $u=0$ prescribe the windows freely in the chosen field, continue by the recurrences, set unused entries to zero and apply $V(S)$. Up to a constant $g$ is the characteristic polynomial of $D$. By Cauchy--Binet the product of all nonzero Smith entries divides each maximal-rank minor of $H=U^{-1}(UHV)V^{-1}$.

To read the windows from a single state, write $Y=Q(S)x$. The update holds for arbitrary $x$, so $(t\mathrm{Id}-D)Q=FH$. Divide $F$ on the left by $t\mathrm{Id}-D$ to obtain $F=(t\mathrm{Id}-D)R+C$ with $C$ constant. Then
\[
                 (t\mathrm{Id}-D)(Q-RH)=CH.
\]
The right side has degree at most one, so $Q-RH$ is constant. Comparing coefficients gives $Q-RH=CH_1$ and $-DCH_1=CH_0$. Surjectivity follows from the arbitrary windows at $u=0$; invertibility of $D$ gives equality of the row spaces of $CH_1,CH_0$. This includes the zero-dimensional case.
\end{proof}

\paragraph{Rounding the free coordinates.}
The coordinates of $y$ beyond the nonzero Smith entries are free. Given integral $x$, let $L\ge1$ be an integer clearing the coefficients of $V$. Choose any real target streams for the free coordinates, then round each value into $y_i(n)+q_0L\Z$ with error at most $q_0L/2$. Leave the constrained coordinates unchanged. Under $V(S)$ the change is integral and divisible by $q_0$; the free columns are killed by $H(t)$. Thus rounding preserves both $H(S)x$ and all residues, here and in Section~\ref{sec:semilinear}.

\begin{theorem}\label{fin:growth}
Let $H(t)=A+tB$. Let $\mathcal A$ consist of $1$ and the moduli of all $\lambda\in\C$ with $|\lambda|>1$ for which
\[
      \operatorname{rank}_{\C} H_I(\lambda)<\operatorname{rank}_{\Q(t)} H_I(t)
      \qquad\text{for some } I\subseteq\{1,\ldots,q\}.
\]
This finite set is computable from $A,B$. For any family of words whose set $\mathcal X$ of integer lifts is nonempty, there is an $a_*\in\mathcal A$ such that
\[
        \min_{x\in\mathcal X}\underline g(x)
        =\min_{x\in\mathcal X}\overline g(x)=a_*.
\]
One lift $\widetilde x\in\mathcal X$ attains both minima and satisfies
\[
           \|\widetilde x_n\|_1\le C(1+n)^{\kappa+1}a_*^n\qquad(n\in\N)
\]
for some finite $C$, where $\kappa=\dim(\operatorname{row}A\cap\operatorname{row}B)$. If $a_*>1$ the exponent can be reduced to $\kappa$. If $\kappa=0$ there is a bounded lift.
\end{theorem}

\begin{proof}
For each nonzero row submatrix the rank drops exactly at the roots of the gcd of its nonzero maximal-rank minors. Isolate the complex roots~\cite[Theorem~5]{msw} and compare moduli exactly as in the proof of Proposition~\ref{rat:sound}, using the tensor square of the companion matrix for squared moduli. By~\eqref{real:shared} each nonzero root has degree at most $\kappa$ over $\Q$, since the rational coordinate change preserves the rank test. In particular $\mathcal A=\{1\}$ if $\kappa=0$.

\paragraph{Reduction to adjacent rates.}
Append $+\infty$ as a last endpoint. For consecutive endpoints $a<b$ we prove the following implication for every lift $x$ of a word:
\[
 \underline g(x)<b\quad\Longrightarrow\quad
 \exists\,\widetilde x\text{ lifting the same word}:\quad \|\widetilde x_n\|_1=O((1+n)^{k_*} a^n),
\]
with $k_*\le\kappa+\one_{\{a=1\}}$ and $k_*=0$ if $\kappa=0$. Fix a feasible word. Its thresholds are bounded, so~\eqref{eq:stepbound} gives a lift of finite rate. Take the first interval for which some lift has $\underline g(x)<b$. By minimality all lifts of this word have lower rate at least $a$, and the replacement has upper rate at most $a$. This proves both minima for one word. For a family take the least of the attained values, all in the same finite set $\mathcal A$.

Fix $x$ as in the implication. Choose $\max(a,\underline g(x))<r<b$ and $n_j\to\infty$ such that
\[
                          r^{-n_j}\|x_{n_j}\|_1\longrightarrow0.
\]
We use this same subsequence twice: first to bound certain left-hand sides, then to exclude fast components of the recurrence forced by them.

\paragraph{A common bound on three orders.}
No primitive circuit coefficient vanishes on $(a,b)$ by the rank-drop observation following~\eqref{real:shared}. Let $I$ be the union of the positive circuits there and $J$ its complement. Put $\tau$ equal to the largest order of vanishing at $a$ of a primitive coefficient of a positive circuit, zero for an empty family. Apply Lemma~\ref{fin:companion} to $H_I$ and $u=H_I(S)x$, with $g=\prod_i f_i$ and window dimension $\mu=\deg g$. The order $\tau$ will enter the estimate on $u$, and $\mu$ the estimate on the recurrence. We need to charge both against the degree available for correcting $J$.

Let $P$ be the change of coordinates in~\eqref{real:shared}. We can choose a row basis $B_*$ of $H_I$ over $\Q(t)$ so that every nonzero minor $\Delta$ of $H(t)P$ containing these rows satisfies
\begin{equation}\label{fin:orders}
                  g\mid\Delta,\qquad
                  \mu+\tau+\operatorname{ord}_a(\Delta/g)\le\kappa.
\end{equation}
For any row basis, expansion along its rows gives divisibility by $g$, since the maximal-rank minors of $H_IP$ are linear combinations of those of $H_I$. After removing the power of $t$ contributed by the selected columns, the degree is at most $\kappa$. Since $g(0)\ne0$ and $a>0$, this proves the bound with $\tau$ replaced by zero.

For $\tau>0$ choose a positive circuit attaining this order at row $i$ and a row $j$ of it with $\ell_j(a)\ne0$, using primitivity of its coefficients $\ell$. Extend the circuit minus $j$ to $B_*$. Replacing row $i$ by $j$ in $\Delta$ gives $-\ell_i\Delta/\ell_j$ by the circuit identity. This nonzero minor has gained order $\tau$ at $a$ but still contains a basis of $H_I$. Applying the preceding bound to it proves~\eqref{fin:orders}. In particular $\mu+\tau\le\kappa$, by a minor on $B_*$ alone (empty minor one).

\paragraph{First use of the subsequence: bounding the readings.}
Put $\beta=\tau+\one_{\{a=1\}}$. For nonempty $I$, sum the oriented primitive dependences of the positive circuits, extended by zeros, to get $pH_I=0$ with $p_i>0$ on $(a,b)$. Leading terms from the right at $a$ cannot cancel, so $\operatorname{ord}_a p_i\le\tau$. Let $h_*$ be the coordinatewise minimum of the $h_I^e$ and put $s_n=u_n-h_*\ge0$.

In~\eqref{real:partial} take $t=r$ and the terminal index $n_j$. The terminal term tends to zero. After subtracting the convergent contribution of $h_*$, the partial sums of $r^{-n}p(r)s_n$ are bounded along this subsequence and hence everywhere by nonnegativity. Thus $\Phi(z)=\sum_{n\ge0}s_n z^n$ converges at $1/r$, and~\eqref{real:series} gives
\begin{equation}\label{fin:series}
 p(1/z)\Phi(z)=-z^{-1}p(1/z)B_Ix_0-\frac{p(1/z)h_*}{1-z}.
\end{equation}
A least coordinate radius $\rho\in[1/r,1/a)$ is impossible by Lemma~\ref{lem:boundary}: the right side is analytic at $\rho$ and all weights are strictly positive there.

Fix $0<\eta<b-a$ and put $v=a+\eta/(1+n)$. In~\eqref{fin:series} at $z=1/v$ the right side is $O(1+n)$ if $a=1$ and $O(1)$ otherwise, while $p_i(v)\ge c(1+n)^{-\tau}$ for some $c>0$. Hence $\sum_{t\ge0}v^{-t}\|s_t\|_1=O((1+n)^\beta)$. Since $(v/a)^t\le e^{\eta/a}$ for $0\le t\le n$, restoring $h_*$ gives, also for empty $I$,
\begin{equation}\label{fin:readings}
                 \sum_{t=0}^n a^{-t}\|u_t\|_1=O((1+n)^\beta).
\end{equation}
This partial-sum estimate, rather than a pointwise bound, saves one power in the forward recurrence.

\paragraph{Second use: bounding the constrained coordinates.}
With $UH_IV$ the Smith form, we claim that the constrained coordinates of $y=V^{-1}(S)x$ are $O((1+n)^k a^n)$ for
\[
                  k=\beta+\max(0,\mu-1).
\]
Constant $f_i$ give only fixed combinations of shifts of $u$ after the delay, so~\eqref{fin:readings} suffices. If $\kappa=0$ take $k=0$ instead: there are no windows and $a=1$. For nonempty $I$, $p$ is then constant by~\eqref{real:shared}, so $pu_n=0$ and the lower bounds give uniform upper bounds.

For $\mu>0$, Lemma~\ref{fin:companion} and adjacency place every eigenvalue of $D$ at modulus at most $a$ or at least $b$. The small states $x_{n_j}$ alone need not bound later states in their windows. But the second identity of~\eqref{fin:window} and~\eqref{fin:readings} give
\[
           r^{-n_j}Y_{n_j}=r^{-n_j}\bigl(CB_Ix_{n_j}+(R(S)u)_{n_j}\bigr)\longrightarrow0
\]
since $a<r$. Write $D_-,D_+$ for the restrictions to the two spectral subspaces and $Y_n^-,Y_n^+$ for the corresponding projections of $Y_n$. The forcing $\gamma_n=(F(S)u)_n$ inherits~\eqref{fin:readings}, since fixed shifts change the upper limit by a constant and the weights by constant factors.

On the first space, forward summation with the Jordan bound $\|D_-^n\|=O((1+n)^{\mu-1}a^n)$ gives
\[
 a^{-n}\|Y_n^-\|_1\le C'(1+n)^{\mu-1}\Bigl(\|Y_0^-\|_1+\sum_{t=0}^{n-1}a^{-t}\|\gamma_t\|_1\Bigr)
             =O((1+n)^k).
\]
On the second, $\|D_+^{-n}\|=O(r^{-n})$ since $r<b$. Thus the limit of $D_+^{-n}Y_n^+$ in~\eqref{rec:reverse} is zero by the subsequence estimate. The tail bound there gives $Y_n^+=O((1+n)^\beta a^n)$. This proves the claim, absorbing the finitely many entries before the windows start into the constant.

\paragraph{Correcting the other rows and rounding once.}
Set the free coordinates provisionally to zero and apply $V(S)$. The resulting sequence $x^0$ has the same bound and the same $I$-readings. To cover its deficits on $J$ we can afford an additional degree of at most $\kappa-\mu-\tau$. If $J$ is empty, rounding the zero targets by the rule after Lemma~\ref{fin:companion} already gives the required lift.

Otherwise use Lemma~\ref{real:minors} for $H(t)P$ on a small interval just to the right of $a$ avoiding all zeros of nonzero minors. In each cofactor construction choose the independent active rows to include $B_*$. This is possible since all $I$-rows are active and restricting to columns spanning the image preserves row independence. Thus each nonzero cofactor is divisible by $g$ by~\eqref{fin:orders}. Divide the directions by $g$, orient them to keep outputs nonnegative there, sum and map back by $P$. The resulting polynomial column $w$ satisfies $H_Iw=0$. Each $b_i=H_iw$ for $i\in J$ is positive there and has order at $a$ at most $\kappa-\mu-\tau$: each nonzero summand is a signed minor divided by $g$ as in~\eqref{fin:orders}, and the leading terms cannot cancel.

Set $k_*=k+\kappa-\mu-\tau$. Under~\eqref{real:pole} the pole $(t-a)^{-k_*-1}$ gives $v_n=a^{n-k_*}\binom n{k_*}$. Each $b_i(S)v$ is $a^n$ times a polynomial of degree $k_*-\operatorname{ord}_a b_i\ge k$ with positive leading coefficient. After a common shift of $v$, the correction $w(S)v$ therefore contributes at least $c(1+n)^k a^n$ on every row in $J$ at every time for some $c>0$.

Since $H_Iw=0$, the constrained entries of $V^{-1}w$ vanish identically by the Smith form. Use the free entries of $M(V^{-1}w)(S)v$ as targets for rounding relative to the original integer lift $x$. This keeps its residues and exact $I$-readings while differing from $x^0+Mw(S)v$ by a uniformly bounded error independent of $M$. One large positive $M$ covers the deficits of $x^0$, the bounded thresholds and all rounding errors. The resulting lift has norm $O((1+n)^{k_*} a^n)$, where $k_*=0$ if $\kappa=0$ and otherwise
\[
                k_*=\kappa+\one_{\{a=1\}}-\min(1,\mu).
\]
This also bounds the degree when no correction was needed, and proves the adjacent-rate implication.
\end{proof}

In particular, by Theorem~\ref{fin:growth}, a lift of lower rate one implies a polynomially bounded lift. The theorem computes candidates, not a test for the minimum or even for nonemptiness of the set of lifts. Nor does it preserve a specified initial representative: for $x'=2x$ with modulus one the zero execution has rate one, whereas $x_0=1$ forces rate two.

\section{Semilinearity of Integer Threshold Sets}\label{sec:semilinear}

Section~\ref{sec:spectrum} describes membership of $nh$ in $\mathcal I_{A,B}$ for large $n$: this is the tail of $\levels(P_h)$. What if the thresholds are $g+nh$? Even a common translation into the feasible set gives little information on lines that run parallel to a face and miss the translated cone. We will obtain a common period and a starting index linear in $\|g\|_\infty$ if $d\le3$ or if the row spaces of $A$ and $B$ intersect in dimension at most two. The matrices $A,B\in\Z^{q\times d}$ are fixed; each threshold is constant along an execution.

\subsection{Periodicity on Affine Lines}

A set in $\Z^m$ is \emph{semilinear} if it is a finite union of sets $c+G\N^s$, where $c$ and the columns of $G$ are integral and $0\in\N$. We call $c$ a base point and the columns period vectors. We will often compute a finite list of possible monoids $G\N^s$ without computing the translates that occur, or even their number.

These are exactly the Presburger-definable sets. Ginsburg and Spanier prove the equivalence over $\N$~\cite[Theorem~1.3]{gs}. Over $\Z$ write each variable, quantified or free, as a difference of two natural numbers. The difference map sends the resulting semilinear set of pairs to a semilinear set; conversely $x=c+Gz$, $z\in\N^s$, is a Presburger description.

We need two uniformity properties of Presburger arithmetic. First, for fixed integral $D$, the solutions of $Dz=u$ in $\N^s$ form a finite union of translates of the monoid of nonnegative solutions of $Dz=0$, one translate per minimal solution~\cite[Sect.~4.1]{haase}. Splitting signs, adding slacks and projecting therefore give a computable period list for a conjunction of integer inequalities and congruences, independent of the right-hand sides. For given constants the minimal solutions are computable as well: their finite set is Presburger-definable, so one can test when enumeration is complete.

Second, Presburger formulas over $\Z$ admit effective quantifier elimination with congruences~\cite[Sect.~3.1]{haase}. For a translate $c+G\N^s$ the order of operations matters: eliminate the quantifiers for $G\N^s$ first, then substitute $x-c$. Only the constants in the resulting tests depend on $c$.

\begin{proposition}\label{semi:lines}
Let $X\subseteq\Z^m$ be arbitrary, $F=\one_X$, and use the maximum norm. The following are equivalent.
\begin{enumerate}
\item $X$ is semilinear.
\item There are positive integers $a,b,P$ such that, for every $g,h\in\Z^m$,
\begin{equation}\label{semi:onset}
 F(g+nh)=F(g+(n+P)h)\qquad(n\in\N,\ n\ge a\|g\|+b).
\end{equation}
\item There is a common positive integer $a$, but for each $h\ne0$ one may choose separate positive integers $b(h),P(h)$ in~\eqref{semi:onset}, valid for all $g$.
\end{enumerate}
A finite list of possible monoids in a semilinear representation of $X$ suffices to compute $a,P$ in the second assertion, without the base points.
\end{proposition}
\begin{proof}
In an atom $\ell x\ge c$ after translation, $\ell h$ is zero or has magnitude at least one. Thus the atom is constant along the line once $n\ge\|\ell\|_1\|g\|+|c|+1$. All congruences are periodic with any common multiple of their moduli. Only the intercept uses the translated constants. This proves the second assertion, which implies the third.

For the converse we must replace infinitely many directional periods by finitely many. We cover the space by cones narrow enough for one direction to work throughout each cone. Its period then reduces membership to slices of smaller dimension.

Assume the third assertion and induct on $m$, the case $m=0$ requiring one membership bit. Put $Q=2a$. In a sector $s=\ell x=\|x\|$ for a signed coordinate form $\ell$, use the finitely many closed rational cones given within the sector by
\[
 \|k x-s h\|\le s/Q,\qquad 1\le k\le Q^{m-1},\quad \ell h=\|h\|=k,\quad h\in\Z^m.
\]
They cover the sector. For $s>0$, omit the coordinate read by $\ell$ and put the fractional parts of the remaining coordinates of $i x/s$, $0\le i\le Q^{m-1}$, in the $Q^{m-1}$ half-open boxes of side $1/Q$ in the unit cube. A pair in one box gives a difference $k$ and a vector $h$ with $\|kx/s-h\|\le 1/Q$. The omitted coordinate is exact and no integral coordinate of $h$ can have magnitude above $k$.

In one cone take $n=\lfloor s/k\rfloor$ and $g=x-nh$. Then $\|g\|\le(n+1)/Q+k$, so $n\ge a\|g\|+b(h)$ for $n\ge 2(ak+b(h)+1)$. Cut all cones by $s\ge S_0$ for a sufficiently large common integer $S_0$. In each resulting polyhedron $D$, translation by $v=P(h)h$ stays in $D$, since $h$ belongs to its recession cone, and preserves membership in $X$ at integer points. Only a finite box is missed by the union.

Subtract $v$ until the next subtraction would leave $D$. This stops since $\ell v>0$. The possible last points $y$ satisfy $y\in D$, $y-v\notin D$. For at least one defining integral inequality $u x\ge c$ of $D$ they belong to a proper affine hyperplane
\[
                  u y=j,\qquad c\le j<c+u v .
\]
There are finitely many choices. Parametrize the integer points of each nonempty such slice of the lattice by $y=y_0+Wz$ with integral $W$ of column rank $m-1$, using integer Smith form. The inverse image of $X$ under this parametrization satisfies the third assertion: use slope $\max(1,a\|W\|_\infty)$ in the induced matrix norm, period $P(Ww)$ and intercept $b(Ww)+a\|y_0\|$ for direction $w\ne0$. Apply induction, impose $y\in D$, $y-v\notin D$, and add $\N v$. Taking the union over the slices and cones and adding the missed points of $X$ gives a semilinear description. Given the common slope, the construction needs only finitely many queries for the directional constants and for membership in $X$.
\end{proof}

\subsection{Threshold Sets for Finite Paths}

Alongside the set $\mathcal F_{A,B}$ of Section~\ref{sec:finite}, let $\mathcal P_{A,B}$ denote the thresholds admitting a positive-length integer path returning to its initial state. We have
\[
             \mathcal P_{A,B}\subseteq\mathcal I_{A,B}\subseteq\mathcal F_{A,B}.
\]
All three are additive monoids: add paths of like length, repeating returns to a common length when necessary. The outer two have a stronger finiteness property than the one we will prove for the middle set.

\begin{proposition}\label{semi:finite}
In every dimension $\mathcal F_{A,B}$ and $\mathcal P_{A,B}$ are finitely generated, also after intersection with any given rational polyhedral cone. In each case one can compute a finitely generated monoid of which the set is a finite union of translates. For either set, computing generators of the set itself, uniformly in $A,B$, is Turing equivalent to deciding whether a given loop admits an integer return. This holds both without a cone restriction and with the cone supplied as part of the input.
\end{proposition}
\begin{proof}
Both problems have the following form, for fixed integral matrices $D,E,L$ and a rational polyhedral cone $K$: take the set $S_K$ of $h\in K\cap\Z^q$ for which there is a periodic sequence of integer vectors $v_t$ satisfying
\begin{equation}\label{semi:periodic}
                    Dv_t+Ev_{t+1}+Lh\ge0 .
\end{equation}
For returns this is immediate. For $\mathcal F_{A,B}$ use Theorem~\ref{fin:periodic}. In~\eqref{fin:compatibility} the surviving rows, the polynomial identities and the modulus depend only on $A,B$. Store overlapping windows of the periodic integer sequences there in $v_t$, imposing agreement of all shared entries in successive windows. Pair opposite inequalities for equations. This gives~\eqref{semi:periodic}, since only the lower bounds on the surviving readings involve $h$. In particular the $h$-dependent finite alphabet used to find a cycle imposes no extra upper bounds in this formulation: the identities and congruences suffice for lifting over every finite interval. Periodicity here need not lift to a return of the original states.

Consider the cone
\[
 C=\{h\in K:\exists v\text{ real},\ (D+E)v+Lh\ge0\}.
\]
Averaging over a period puts $S_K$ in $C$. Compute a finite generating set for $C\cap\Z^q$ and choose a rational constant lift of each generator. Clearing their denominators simultaneously gives an effective $b\ge1$ with
\[
             b(C\cap\Z^q)\subseteq S_K\subseteq C\cap\Z^q.
\]
In particular $C$ is the conic hull of $S_K$.

Apply Lemma~\ref{spec:monoid} with $G$ the matrix of these $s$ generators and $Y=S_K$, using additivity. Since $S_K$ contains $bG\N^s$, the base points and the columns of $bG$ generate it.

For the assertion about computation, a return oracle suffices to find the minima. For each $r\in\{0,\ldots,b-1\}^s$ ask whether some vector in~\eqref{spec:minima} lies outside the upward closures found so far. This restriction on $k$ is a finite union of boxes: for each proposed minimum choose a coordinate strictly smaller than its corresponding entry. In each box freeze $k$ by $k'=k$, impose its bounds, substitute $G(r+bk)$ for $h$ in~\eqref{semi:periodic} and impose $h\in K$. This is a return question for one larger loop per box. On success enumerate a witness and minimize within its finite lower box; Dickson's lemma ensures termination.

Conversely, generators of $\mathcal P_{A,B}$ decide return by membership. For $\mathcal F_{A,B}$ append the source rows $x,-x$ and ask, using the generators, whether the original subvector can be $h$ and all appended thresholds $-R$ for a single integer $R\ge0$. A return supplies such a box. A sufficiently long path in one source box repeats a source and so yields a return. Both converses take $K$ to be the full threshold space.
\end{proof}

\subsection{Polyhedral Cones and Expanding Rotations}

We will prove semilinearity under either of two conditions. The first concerns a cone of coefficients of expanding modes. In its relative interior we can change an integer execution to obtain large margins on selected rows. Each facet will give a new linear observation of the state whose growth is restricted, so we can repeat the argument in smaller dimension. The second condition treats an expanding rotation directly, without requiring the cone to have facets.

Our first sufficient condition concerns the growth of row readings rather than states along an integer execution. For a positive block length $p$ put $X_n=(x_{pn},\ldots,x_{pn+p-1})$. Write the $p$ copies of the inequalities as
\[
           (H(S)X)_n\ge\widehat h,\qquad H(t)=H_0+tH_1,
\]
where $S$ is the forward shift and $\widehat h$ repeats $h$. The last phase includes the transition to $x_{p(n+1)}$; this is the only state of $X_{n+1}$ used. As in Section~\ref{sec:real}, subexponential growth means a bound $O_\epsilon((1+\epsilon)^n)$ for every $\epsilon>0$.

\begin{lemma}\label{semi:margin}
Fix a partition $I,J$ of the blocked rows and let $a=\kappa(H_I)$. Let $\mathcal B_{p,I}$ consist of the thresholds admitting an integer execution with subexponential $I$-readings and
\[
             \frac{(H_j(S)X)_n}{(1+n)^a}\longrightarrow+\infty
                         \qquad (j\in J).
\]
Then $\mathcal B_{p,I}$ is a finite union of translates of one computable finitely generated monoid. The same conclusion holds if the limit condition is replaced by an eventual lower bound $c r^n$ on every $J$-reading for some $c>0$, $r>1$. Either $I$ or $J$ may be empty.
\end{lemma}
\begin{proof}
Every form common to the row spaces of $(H_0)_I$ and $(H_1)_I$ is supported on the first state of the block, where the two matrices act through $A$ and $B$, respectively. Thus $a\le\kappa$. By Lemma~\ref{spec:polynomial} every threshold in either set lies in the rational polyhedral cone $C$ defined by existence of a real polynomial block sequence $Z$ of degree at most $a$ with nonnegative binomial coefficients in $H_I(S)Z-\widehat h_I$.

For each generator $g$ of $C\cap\Z^q$ choose a rational polynomial witness. Clearing denominators simultaneously gives an integer $b\ge1$ and integral polynomials $Z_g$ with $H_I(S)Z_g\ge b\widehat g_I$. Given a witness $X$ at $h$, take
\[
                 X'_n=X_{n+T}+Z_g(n).
\]
This meets the $I$-thresholds at $h+bg$ and preserves subexponential growth. On $J$ the required correction $b\widehat g_J-H_J(S)Z_g$ is $O((1+n)^a)$. For large enough $T$ the surplus of $X_{n+T}$ dominates this correction for every $n$, since $(1+n+T)^a\ge(1+n)^a$. Subtracting a polynomial of degree at most $a$ preserves either growth condition, with a possibly smaller $c$ in the exponential case. Thus both sets are closed under addition of $b(C\cap\Z^q)$. Lemma~\ref{spec:monoid} applies to each.
\end{proof}

A reading can fail to be subexponential without tending to infinity. To apply Lemma~\ref{semi:margin} we will change the execution or refine the blocks. We describe a finite tree, constructed without $h$. A node uses a block length $p$ and, in addition to all the original inequalities, requires that
\begin{equation}\label{semi:obs}
             GX_n\text{ be subexponential},\qquad
             G=\operatorname{diag}(G_0,\ldots,G_{p-1}).
\end{equation}
Here $G_i$ have real algebraic entries. This is a property of the executions under consideration, not an extra integer guard. The root has $p=1$ and no observations.

\paragraph{Separating the rows over the reals.}
Apply Lemma~\ref{real:cut} at the node, stopping just before $1$ on the stack $H,G,-G$. The opposite observations cannot be removed. Let $J$ be the removed positions of $H$, and $I$ the rest. For every execution at the node the negative parts of this stack are subexponential: the $H$-readings are bounded below by the fixed thresholds, and~\eqref{semi:obs} controls both signs of $G$. Thus all $I$-readings are subexponential by~\eqref{real:rate}. After shifting and scaling, the sum of modes given by the lemma satisfies
\begin{equation}\label{semi:fast}
          H_I(S)v=0,\qquad Gv=0,\qquad (H_J(S)v)_n\ge s_0^n\one
                      \quad(n\ge0),\qquad s_0>1 .
\end{equation}
The issue is whether its margins can be obtained while keeping all states integral.

\paragraph{The expanding component of the recurrence.}
Apply Lemma~\ref{fin:companion} to the blocked pencil $H_I$ and $u=H_I(S)X$. Use its Smith form $UH_I V$ with nonzero entries $t^{e_i}f_i(t)$. In $z=V^{-1}(S)X$ call the corresponding coordinates constrained and the others free. Write $Y=Q(S)X$ for the recurrence windows of the lemma, so $Y_{n+1}=DY_n+(F(S)u)_n$ with $D$ invertible.

Only the first physical state of the next block enters the pencil. Thus $C(H_1)_I$ in~\eqref{fin:window} has the form $(T,0,\ldots,0)$, with $T$ onto, and
\begin{equation}\label{semi:cut}
              Y_n=T x_{pn}+(R(S)u)_n .
\end{equation}
By Lemma~\ref{fin:companion} these readout rows belong to the intersection just used in Lemma~\ref{semi:margin}. In particular $\operatorname{row}T\subseteq U_*$ and $\dim Y=\operatorname{rank}T\le\kappa$, independently of the block length.

Write $V_+$ for the real expanding spectral space of $D$ (moduli greater than one), $P_+$ for the corresponding projection, and $D_+=D|_{V_+}$. For subexponential $u$ the \emph{expanding coefficient} $\xi$ of $X$ satisfies
\begin{equation}\label{semi:exp}
      \xi=\lim_{n\to\infty}D_+^{-n}P_+Y_n,\qquad
      Y_n-D_+^n\xi\text{ subexponential}.
\end{equation}
Indeed, apply~\eqref{rec:reverse} to the expanding part with forcing $P_+F(S)u$, bounded at rates arbitrarily close to one below every expanding modulus. On the remaining space the forward sum is subexponential since powers grow at most polynomially. The coefficient of a suffix starting at $n$ is $D_+^n\xi$.

There is a sequence $w(\xi)$ with $H_I(S)w(\xi)=0$, $Y_n=D_+^n\xi$ and zero free coordinates: extend each homogeneous recurrence backwards through the initial delay, using $f_i(0)\ne0$, and set the streams for constant $f_i$ to zero. In particular $w(\xi)$ is a sum of polynomial terms times powers of expanding eigenvalues. The constrained coordinates of $X$ differ from those of $w(\xi)$ by subexponential sequences, by~\eqref{semi:exp} and the degree-zero equations. We maintain at every node the property
\begin{equation}\label{semi:free}
              G V_{\rm free}(t)=0,
\end{equation}
where the indicated columns of $V$ correspond to free coordinates. It holds initially. Consequently~\eqref{semi:obs} implies $G w(\xi)=0$: the difference after applying $G$ is subexponential, and a nonzero pure expanding sum has a generating-function pole inside the unit disk.

\paragraph{A real cone and the changes allowed by integer states.}
Let $\mathcal K\subseteq V_+$ consist of the coefficients of real block sequences satisfying
\begin{equation}\label{semi:weak}
                  H_I(S)X=0,\qquad GX=0,\qquad H_J(S)X\ge0.
\end{equation}
Set
\[
          \mathcal C=\overline{\bigcup_{j\ge0}D_+^{-j}\mathcal K},
          \qquad \mathcal L=\operatorname{span}\mathcal C .
\]
Forward shift gives $D_+\mathcal K\subseteq\mathcal K$, so the union is an increasing union of convex cones, $D_+\mathcal C=\mathcal C$, and $\mathcal L=\operatorname{span}\mathcal K$ by invertibility. Every actual node execution has $\xi\in\mathcal C$. In fact replace its constrained coordinates by those of $w(\xi)$ and keep its free coordinates. The resulting real sequence has zero $I$ and $G$ by~\eqref{semi:free}, and loses only subexponential amounts on $J$. Add $\epsilon v$ from~\eqref{semi:fast} and take a suffix. Pulling the coefficient back by the inverse shift puts $\xi+\epsilon\xi_v$ in the union, where $\xi_v$ is the coefficient of $v$. Now let $\epsilon\downarrow0$.

To allow changes of the initial state, let $W$ be the real span of the coefficients in $\mathcal L$ of integer sequences satisfying just $H_I(S)X=0$. Shifting shows $D_+W=W$. Write
\[
 \pi:\mathcal L\longrightarrow\mathcal L/W,\qquad
 \mathcal C_0=\overline{\pi\mathcal C},\qquad D_0\pi=\pi D_+ .
\]
The closure is taken \emph{after} projection. All interiors and facets below are relative to the indicated spans.

\begin{lemma}\label{semi:cone}
One can compute $\mathcal L$ over the real algebraic numbers. Given a real algebraic basis of a $D_+$-invariant subspace $W\subseteq\mathcal L$, one can compute the lineality space $\mathcal N=\mathcal C_0\cap(-\mathcal C_0)$. On $(\mathcal L/W)/\mathcal N$ the induced action is semisimple, and for every eigenvalue $\lambda$ of this action, $|\lambda|$ is also an eigenvalue. The cone $\mathcal C_0$ is polyhedral if and only if the phase $\lambda/|\lambda|$ of each eigenvalue $\lambda$ of this last action is a root of unity. In this case the relative facet forms $b$ of $\mathcal C_0$ can be computed with algebraic entries and satisfy
\[
            b D_0^{m_\kappa}=s b\quad(s>1),\qquad
            m_\kappa=\operatorname{lcm}\{j\ge1:\varphi(j)\le\kappa(\kappa-1)\},
\]
where $\varphi$ denotes Euler's totient and an empty lcm is one.
\end{lemma}

Appendix~\ref{semi:proofs} proves the lemma by extracting leading coefficients from convergent series of readings. The spectral test applies after quotienting out both the available changes and the lineality.

To compute $W$, apply Proposition~\ref{prop:lattice} to the equations $H_I(S)X=0$ alone. Let $Z$ consist of the first physical states of the resulting lattice basis, written as $s$ columns. By~\eqref{semi:cut}, $Y_0=Tx_0$ on these paths. Hence the possible changes in $\mathcal L$ are exactly
\begin{equation}\label{semi:rational}
             \{P_+TZb:b\in\Z^s,\ P_+TZb\in\mathcal L\}.
\end{equation}
Expand the membership equations in a number field basis and take an integer kernel basis for $b$. Its images span $W$ and each comes with an integer continuation by~\eqref{eq:integer-chart}.

\begin{lemma}\label{semi:inside}
If an execution at the node has $\pi\xi\in\operatorname{relint}\mathcal C_0$, its threshold belongs to $\mathcal B_{p,I}$.
\end{lemma}
\begin{proof}
There is $w\in W$ with $\xi+w\in\operatorname{relint}\mathcal C$. Indeed a convex set contains the relative interior of its closure: surround an interior point by a small simplex and approximate its vertices within the set. A linear projection takes relative interior onto the relative interior of the closure of the image. One inclusion follows from openness on the spans. For the other, extend the segment from the projection of an interior point slightly beyond the desired interior target within the relative interior of the closure, lift the far endpoint and take a convex combination with positive weight on the interior point.

Choose a basis of $W$ from~\eqref{semi:rational}. Round $D_+^n w$ in this basis to an integral combination $w_n$, at bounded error. Then $D_+^{-n}w_n\to w$, since $D_+^{-n}\to0$. On a sufficiently late suffix add the corresponding combination of whole integer sequences. This keeps the $I$-readings exactly and puts the new coefficient $\zeta=D_+^n\xi+w_n$ in $\operatorname{relint}\mathcal C$ by invariance. The $J$-inequalities need not hold at this stage.

For small $\epsilon>0$, $\zeta-\epsilon\xi_v$ is still interior and hence belongs to the increasing union defining $\mathcal C$. On some further suffix starting at $j$ there is thus a real sequence satisfying~\eqref{semi:weak} with coefficient $D_+^j(\zeta-\epsilon\xi_v)$. Add $\epsilon S^j v$. This gives a real target with coefficient $D_+^j\zeta$ and exponential margins on every $J$-row. Its constrained coordinates differ from the adjusted integer sequence on that suffix by subexponential amounts, since the coefficients agree.

Apply the rounding rule after Lemma~\ref{fin:companion} with $q_0=1$, taking the adjusted integer sequence as the starting sequence and the real target for its free coordinates. All $I$-readings remain exact. The differences from the target are bounded in the free coordinates and subexponential in the others, so the fixed filters $H_J(S)V(S)$ incur only subexponential errors. The exponential margins therefore persist on a common suffix, and Lemma~\ref{semi:margin} applies.
\end{proof}

\paragraph{Passing to a face at the first state of a block.}
If $\mathcal C_0$ is polyhedral, each projected coefficient $\pi\xi$ not covered by Lemma~\ref{semi:inside} satisfies $b\pi\xi=0$ for some facet form $b$ of Lemma~\ref{semi:cone}. For each such form extend $b\pi$ from $\mathcal L$ to an algebraic form $a$ on $V_+$ and put $g=aP_+T$. By~\eqref{semi:cut} and~\eqref{semi:exp} the sequence $g x_{p m_\kappa n}-s^n b\pi\xi$ is subexponential in $n$. Form a child of block length $p m_\kappa$ with all the old observations repeated in each of the $m_\kappa$ copies and $g$ added at the first physical state only. The executions at this child are exactly those parent executions with $b\pi\xi=0$: a sequence is subexponential if and only if its subsequences on all phases of a fixed period are. All original inequalities are still required.

We verify~\eqref{semi:free} at the child, where the sets of rows are computed anew. Every copy of an old $I$-position is in the new $I$. Otherwise the new sequence~\eqref{semi:fast}, unpacked into old blocks, has zero old observations and nonnegative readings but is exponentially positive on an old $I$-position along one progression. This contradicts~\eqref{real:rate} at the parent. Now take a bilateral sequence of finite support in one new free coordinate, with the others zero, and reconstruct by the new $V(S)$. Unpacking gives a finitely supported zero-$I$ sequence for the old blocks. Its old constrained coordinates vanish, since a nonzero scalar polynomial in the shift kills no nonzero finitely supported bilateral sequence. Thus all old observations vanish by~\eqref{semi:free}, and its old companion is zero. Equation~\eqref{semi:cut} gives zero on $g$ as well. These filter identities hold bilaterally by applying the one-sided identities from any starting index. Testing the single-entry pulses proves~\eqref{semi:free} for the new polynomial columns.

All rows of $G_0$ lie in $U_*$: the root has none and each new $g$ is a combination of rows of $T$. At time zero,~\eqref{semi:weak} and~\eqref{semi:cut} give $\mathcal K\subseteq P_+T(\ker G_0)$. Hence
\begin{equation}\label{semi:dimension}
       \mathcal L\subseteq P_+T(\ker G_0),\qquad
       \dim\mathcal L\le\kappa-\operatorname{rank}G_0,
\end{equation}
since restriction to $\ker G_0$ kills the row space of $G_0$ in $U_*$. As $b\pi$ is nonzero on $\mathcal L$, $g=aP_+T$ is nonzero on $\ker G_0$. Thus every refinement increases the rank by one, and the depth is at most $\kappa$.

\begin{proposition}\label{semi:poly}
Construct the tree above, stopping a branch at a nonpolyhedral cone or when there are no facets. This is an effective finite construction depending only on $A,B$. If every $\mathcal C_0$ encountered is polyhedral, then
\[
                  \mathcal I_{A,B}=\bigcup_{\text{nodes}}\mathcal B_{p,I} .
\]
In particular $\mathcal I_{A,B}$ is a finite union of translates of monoids from a computable finite list.
\end{proposition}
\begin{proof}
Construct all formal children, whether or not a particular threshold can be met there. The depth bound and Lemma~\ref{semi:cone} ensure termination. Start with an integer execution at the root. At each polyhedral node either Lemma~\ref{semi:inside} applies or the execution belongs to a child. A cone equal to its span, including the zero cone in dimension zero, has no relative boundary. This proves coverage. Conversely, membership in any $\mathcal B_{p,I}$ requires an integer execution of the original loop, even though the observations are not imposed.
\end{proof}

\paragraph{An expanding rotation with bounded residuals.}
The next case does not require polyhedrality. Suppose the original rows, after permutation, have the form
\begin{equation}\label{semi:rotation}
       L(x'-Mx)\ge b,\qquad A_J x+B_J x'\ge f,\qquad h=(b,f),
\end{equation}
where $M\in\Q^{d\times d}$, $L$ and $LM$ are integral, and $J$ is nonempty. Call the second stack the guards and put $G=A_J+B_J M$. The residual $x'-Mx$ will be bounded for each fixed $b$, but its possible range can grow as $b$ varies.

\begin{proposition}\label{semi:rotate}
Suppose the following hold in~\eqref{semi:rotation}.
\begin{enumerate}
\item $M$ is semisimple and all its eigenvalues have the same modulus $\rho>1$. The number $\rho$ is a simple eigenvalue. Let $U$ be its real line and $V$ the real spectral complement.
\item $\{r:Lr\ge0\}=\{0\}$, and some $e\in U$ satisfies $Ge>0$ entrywise.
\item For each subset $T$ of the residual rows with $K=\ker L_T\ne0$, the subspace $R=\sum_{i=0}^{d-1}M^iK$ contains $U$ or contains $V$.
\end{enumerate}
Then $\mathcal I_{A,B}$ is a finite union of translates of monoids from a computable finite list.
\end{proposition}
\begin{proof}
All paths in this proof are infinite. Write $r_t(x)=x_{t+1}-Mx_t$ and $P_b^{\rm res}=\{r\in\R^d:Lr\ge b\}$. We can discard empty residual sets; all others are compact by the recession condition. On every path satisfying the residual rows,~\eqref{rec:reverse} with $D=M$ and $u_t=r_t(x)$ gives $x_t=M^t\xi+O_b(1)$ uniformly in the path. One can bound the tail effectively by grouping the inverse powers into blocks of length $j$ with $\|M^{-j}\|<1$. The guards read $GM^t\xi+O_b(1)$. Put $D=M/\rho$; by diagonalization its powers are bounded and there are integers $n_j\to\infty$ with $D^{n_j}\to\mathrm{Id}$. Indeed take differences of far apart indices with nearby powers on the product of the eigenvalue circles. For a path meeting both stacks, divide the guard inequalities at $t+n_j$ by $\rho^{n_j}$ and pass to the limit. Thus
\begin{equation}\label{semi:guard}
                         G D^t\xi\ge0\qquad(t\ge0).
\end{equation}

\emph{Rounding a change of path.}
For a rational subspace $K$ and $R=\sum_{i<d}M^iK$, there is a computable rational bound $D_K\ge0$ with the following property. Every real sequence $v$ in $R$ with $r_t(v)\in K$ has an integer approximation $u$ in $R$ satisfying
\begin{equation}\label{semi:approx}
            r_t(u)\in K,\qquad \|u_t-v_t\|_\infty\le D_K\quad(t\ge0).
\end{equation}
Indeed, on $R$ the equations $v'\in Mv+K$ have controllable space $R$ and zero forced quotient. By Proposition~\ref{prop:lattice} the viable lattice spans $R$ and its integer update also parametrizes all real edges there. In these coordinates Corollary~\ref{track:exact} applies to every start, since the controllable space is still the whole space. Returning to the original coordinates gives~\eqref{semi:approx}.

\emph{Finitely many ranges of residuals.}
Translating each state by $x_t\mapsto x_t-a$, $a\in\Z^d$, subtracts $L(\mathrm{Id}-M)a$ from $b$ and $(A_J+B_J)a$ from $f$. In the following finite cover we use $b,f$ for the translated parameters. Each piece specifies a subset $T$ of the residual rows, fixed $b_T$, and an integer $N\ge0$. Set $K=\ker L_T$ and take a rational linear section $s_T$ of $L_T$ on its image. We require two properties:
\begin{enumerate}
\item Every $r\in P_b^{\rm res}$ satisfies $b_T\le w=L_T r\le b_T+N\one$.
\item For every $w\in\im L_T$ with $b_T\le w\le b_T+N\one$, every $r$ with $L_T r=w$ and
\begin{equation}\label{semi:width}
            \|r-s_T(w)\|_\infty\le(1+\|M\|_\infty)D_K
\end{equation}
belongs to $P_b^{\rm res}$.
\end{enumerate}
Here and below matrix norms in error bounds are induced maximum norms.

To construct the cover, let $s$ be the number of residual rows, and $m_i=\max_{r\in P_b^{\rm res}}(L_i r-b_i)$, unchanged by translation. The average $r_*$ of one maximizer for each row has slack at least $m_i/s$ on row $i$. As $\mathrm{Id}-M$ is invertible, rounding $(\mathrm{Id}-M)^{-1}r_*$ gives a translation after which this point has norm at most $C=1+\|\mathrm{Id}-M\|_\infty$. Require existence of such a point with these lower slack bounds. All these conditions, including the maxima, are expressible by rational linear conditions on real variables with quantifiers; linear elimination leaves Boolean combinations of rational inequalities on the thresholds and the integer translation.

Choose integers $0=N_0<N_1<\cdots<N_{s+1}$. Some interval $(N_j,N_{j+1}]$ contains no $m_i$. Set $N=N_j$ and $T=\{i:m_i\le N\}$. Property 1 holds, and the translated $|b_i|$ for $i\in T$ are at most $C\|L_i\|_1+N$, so we fix them by finite enumeration. From $N_j,L,C$ compute a bound $E_j$ for $\|s_T(w)\|_\infty$ over these choices and boxes, taking the zero section for $T=\varnothing$. Choose $N_{j+1}$ recursively so large that for every subset and every row
\[
      N_{j+1}/s>\|L_i\|_1\big(C+E_j+(1+\|M\|_\infty)D_K\big).
\]
Outside $T$ the translated $b_i$ are strictly below $C\|L_i\|_1-N_{j+1}/s$, proving property 2. This gives finitely many descriptions with fixed linear parts. The choice of a piece and translation need not be unique.

\emph{Changing the expanding coefficient.}
On a fixed piece consider an arbitrary integer path $z$ satisfying just
\begin{equation}\label{semi:tight}
          b_T\le w_t=L_T r_t(z)\le b_T+N\one .
\end{equation}
Write $\pi$ for the quotient by $R=\sum_{i<d}M^iK$, and $\bar M$ for the induced action. Then $\pi r_t(z)=\pi s_T(w_t)$ is bounded. Thus $\bar\xi=\lim_t\bar M^{-t}\pi z_t$ exists. For \emph{every} lift $\xi$ of $\bar\xi$ there is an integer path with the full residual constraints, these same $w_t$ and projected states, and $x_t=M^t\xi+O(1)$. Indeed let
\[
              y_t=M^t\xi-\sum_{j\ge0}M^{-j-1}s_T(w_{t+j}).
\]
Then $r_t(y)=s_T(w_t)$ and $\pi y_t=\pi z_t$ by~\eqref{rec:reverse} in the quotient. Apply~\eqref{semi:approx} to $v=y-z$, whose values lie in $R$ and whose residuals lie in $K$. Set $x=z+u$. Its residuals have readings $w_t$ on $T$ and satisfy~\eqref{semi:width}, so property 2 applies. The bound on $x_t-M^t\xi$ depends only on the piece.

\emph{The guards.}
We distinguish three cases on these pieces.

If $K=0$, the residual polytope is fixed by the box in~\eqref{semi:tight}, by the two properties and injectivity of $L_T$. Take a common integer $C_0$ bounding the absolute errors in the guard readings relative to $GM^t\xi$ by~\eqref{rec:reverse}. By~\eqref{semi:guard} every successful path has guard readings at least $-C_0\one$. We may therefore replace $f$ by $\max(f,-C_0\one)$ componentwise. Within this shifted orthant the unsuccessful guard thresholds are upward closed. They have finitely many minimal elements by Dickson's lemma. Each such failure $c$ imposes on the original, unclipped $f$ the condition
\[
                     \bigvee_{i:\,c_i>-C_0} f_i<c_i
\]
for success, an empty disjunction being false. Distributing the conjunction over the minimal failures gives a finite union of boxes, with at most one upper bound per guard in each box. Neither the number nor the constants of these boxes need be known.

If $K\ne0$ and $U\subseteq R$, existence of an integer path for~\eqref{semi:tight} alone is necessary and sufficient on the whole piece. For sufficiency take any lift of its projected coefficient and add a sufficiently large positive multiple of $e$. Since $D^t$ is bounded and $GD^t e=Ge>0$, this makes the normalized guard values uniformly positive. The change of coefficient just proved gives an integer path meeting all guards on a suffix, for any $f$.

In the remaining case $K\ne0$ and $U\not\subseteq R$, so $R=V$. Let $\ell$ have kernel $V$ and $\ell e=1$. We may take $e,\ell$ rational after rescaling: $R$ is rational and the scalar action on the rational quotient is $\rho$, so $\rho$ is rational. On~\eqref{semi:tight} the radial residuals $\ell r_t(z)=\ell s_T(w_t)$ are bounded. Thus
\[
       \gamma=\lim_t\rho^{-t}\ell z_t,\qquad
       |\ell z_t-\rho^t\gamma|\le C_1
\]
for a fixed rational upper bound $C_1$ by~\eqref{rec:reverse}. Existence of an integer path satisfying~\eqref{semi:tight} with $\gamma>0$ reduces to a single fixed nontermination question: add the guard $\ell z_t\ge C_1+1$. Use a suffix for necessity and time zero for sufficiency. A positive answer supplies all thresholds on the piece by lifting the projected coefficient to $\gamma e$ and taking a suffix.

For any actual path on this last piece, averaging~\eqref{semi:guard} gives $\gamma Ge\ge0$, since the Ces\`aro averages of every other eigenphase tend to zero. Hence $\gamma\ge0$. If $\gamma=0$, every component of $GD^t\xi$ is bounded, nonnegative and has zero mean, hence zero mean square. For a sum $\sum_\omega a_\omega\omega^t$ over distinct unit phases, the mean of its squared modulus is $\sum_\omega|a_\omega|^2$ by geometric summation. Thus $GD^t\xi$ vanishes identically. The actual guard readings are bounded by~\eqref{rec:reverse}; the residual readings are bounded too. Undoing a constant translation preserves boundedness. Include globally $\mathcal B_{1,I}$ with $I$ the entire original row set. By Lemma~\ref{semi:margin} this covers all these zero cases and includes only feasible thresholds.

\emph{Dependence on the thresholds.}
For fixed $A,B$ and the given row partition, the residual rows determine $M$ uniquely since $L$ is injective. Thus the subspaces, rounding bounds, cutoffs $N_j$ and possible triples $(T,b_T,N)$ are computable before the thresholds are supplied. What remains undetermined on each piece depends on $K$:
\begin{itemize}
\item If $K=0$, the minimal failures in the clipped orthant exist by Dickson's lemma. Their values and number need not be computed. Each resulting box uses at most one upper bound per guard, so only the constants and the choice of guards are unknown.
\item If $K\ne0$, the test of~\eqref{semi:tight}, with the extra radial guard when $R=V$ and $U\not\subseteq R$, contributes one truth value independent of the varying thresholds. We need not decide it.
\end{itemize}
To compute a list of possible monoids, consider every piece and every subset of guard bounds, without deciding which ones occur. Combining their descriptions with the translation equations and eliminating the real auxiliaries gives finitely many possible left matrices after splitting disjunctions and clearing denominators. The unknown box bounds enter only on the right. The integer-system argument of Section~\ref{sec:semilinear} therefore computes a list of possible monoids after projection. Add the monoid from Lemma~\ref{semi:margin} for the all-row case.
\end{proof}

\subsection{Low State Dimension or Small Row-Space Intersection}

\begin{theorem}\label{thm:three}
Suppose $d\le3$ or $\dim(\operatorname{row} A\cap\operatorname{row} B)\le2$. Then $\mathcal I_{A,B}$ and $\mathcal F_{A,B}\setminus\mathcal I_{A,B}$ are semilinear. From $A,B$ one can compute a finite list of finitely generated monoids of which $\mathcal I_{A,B}$ is a finite union of translates. For both sets one can compute a common slope $a$ and period $P$ in~\eqref{semi:onset}. No computation of the base points or the common intercept $b$ is asserted.
\end{theorem}
\begin{proof}
By Proposition~\ref{semi:poly} it remains to consider a nonpolyhedral node. By Lemma~\ref{semi:cone} its pointed quotient has an eigenvalue $\lambda$ of infinite phase order, hence three distinct eigenvalues $\lambda,\bar\lambda,|\lambda|$. Thus
\[
          3\le\dim((\mathcal L/W)/\mathcal N)\le\dim\mathcal L
             \le\kappa-\operatorname{rank}G_0\le d
\]
by~\eqref{semi:dimension}. This excludes $\kappa\le2$. If $d\le3$, all inequalities are equalities, so we are at the root, $W=\mathcal N=0$, and the companion space, expanding space and $\mathcal L$ coincide. The action $D$ is semisimple with precisely those three eigenvalues, of common modulus $\rho=|\lambda|>1$.

At this root $p=1$ and $T$ in~\eqref{semi:cut} is an isomorphism. Every initial companion value occurs on a real sequence satisfying $H_I(S)X=0$, so every physical state starts such a sequence. Its successor must be $Mx$ for the rational matrix $M=T^{-1}DT$, by~\eqref{fin:window}. Thus $A_I=-LM$ with $L=B_I$. Moreover $L$ is injective: any successor satisfying the zero-$I$ equation can be continued, and the successor is unique. All eigenvalues of $M$ expand.

For $t>1$ sufficiently close to one, $(A_I+tB_I)y\ge0$ implies equality. Otherwise add $t^n y$ to~\eqref{semi:fast}, taking $t<s_0$. The resulting real path has eventually nonnegative readings and exponential growth on an $I$-row, contradicting~\eqref{real:rate}. Since $t\,\mathrm{Id}-M$ is invertible near one, $\{r:Lr\ge0\}=\{0\}$. The guard stack $J$ cannot be empty: otherwise all coefficients occur in~\eqref{semi:weak}.

The orbit in~\eqref{semi:fast} is nonzero since $J\ne\varnothing$ and uses only positive real bases. The only such eigenvalue of $M$ is the simple eigenvalue $\rho$. Hence the orbit is $\rho^n e$ and $(A_J+B_JM)e>0$. Every nonzero real invariant subspace contains the positive eigenline or the entire conjugate plane, by spectral projection and irreducibility on that plane. Proposition~\ref{semi:rotate} now applies.

Both sufficient conditions are effective in any dimension. For Proposition~\ref{semi:rotate}, enumerate the row partitions $I,J$ with $J\ne\varnothing$. Set $L=B_I$; the residual cone condition forces $L$ to be injective. Thus $A_I=-LM$ determines at most one rational $M$. For each consistent partition with injective $L$, test the cone, spectral and guard conditions and the subspace condition for every subset of $I$.
The finite list for $\mathcal I_{A,B}$ now follows from Proposition~\ref{semi:poly} or~\ref{semi:rotate}. Proposition~\ref{semi:finite} and Boolean closure give semilinearity of the difference. In Proposition~\ref{semi:lines} use the larger slope and a common multiple of the periods for $\mathcal F_{A,B}$ and $\mathcal I_{A,B}$. These work for both sets and their difference, with the larger of the two existential intercepts.
\end{proof}

\section{Conclusion and Open Problems}

Theorem~\ref{thm:grids} gives a way to choose a denominator without testing the smallest admissible one. Theorem~\ref{thm:unit} explains why this distinction matters in arbitrary dimension. For the one-variable loop below, every denominator $m\ge2$ is admissible, but the status of $m=1$ is open. Its spectrum is therefore one of the following:
\[
                 \levels(P)=\{1,2,3,\ldots\}
        \qquad\text{or}\qquad
                 \levels(P)=\{2,3,4,\ldots\}.
\]

Consider the loop $x\ge3$, $1\le4x-3x'\le2$ of Carelli~\cite[Example~19]{carelli}. For any $m\ge2$ start with an integer numerator $X\ge3m$ and choose $u\in[m,2m]\cap\Z$ congruent to $4X$ modulo three. The interval contains at least three consecutive integers. Then $X'=(4X-u)/3$ is integral and strictly larger than $X$, so the construction continues indefinitely. At $m=1$ the only possible update is $x'=\lfloor4x/3\rfloor$, disabled exactly at multiples of three. Does any integer $x\ge3$ avoid these multiples forever?

Every finite depth is possible. By~\eqref{rec:residue} with $(p,b)=(4,3)$, each word in $\{1,2\}^n$ determines one residue class of starts modulo $3^n$, and the $2^n$ classes are disjoint. Every representative $x_0\ge3$ works for its word, since all the steps increase the state. The fraction of surviving classes is $(2/3)^n$. Its convergence to zero does not exclude a single integer surviving at every depth. Both candidate spectra are semilinear.

For general loops, is $\NT_{\Z}$ decidable? By Theorem~\ref{thm:fixed}, this amounts to deciding whether the minimum initial norm $a_n(P)$ remains bounded. Each term is computable. The difficulty is to distinguish boundedness from divergence even when all terms are finite and the growth is extremely slow. The domination argument in Section~\ref{sec:min-start} rules out a uniform primitive recursive depth bound for detecting that a given initial budget is insufficient.

Is $\mathcal I_{A,B}$ always semilinear? By Theorem~\ref{thm:three}, a counterexample would require at least four state variables and at least three independent linear forms common to the row spaces of $A$ and $B$. The proof leaves open the case of a nonpolyhedral cone that cannot be treated by a single expanding rotation. Even in low dimension, the computable period and slope on affine lines do not give the tail values or a test for an individual threshold. Can one compute the full semilinear description? Finally, the exact complexities of the three problems in Theorem~\ref{thm:endpoints} remain to be determined.

\par\clearpage
\appendix
\section{Checking Rational Certificates}\label{app:certs}
\paragraph{Restricting the seed space.}
An equivalent verifier can take a rational chart~\eqref{eq:chart} as part of the certificate. It need not check that the chart represents all executions. Check invertibility of $T$ and verify by substitution the identities and marked outputs, including the unit. Keep the local tests~\eqref{rat:cancel} and~\eqref{rat:positive}, but require joint cancellation for \emph{every} seed:
\[
                 \im A_\xi\subseteq\im B_\xi\qquad(\xi\in\Xi).
\]
This is exactly the case $V=\R^p$ of~\eqref{rat:kernel}, so Proposition~\ref{rat:sound} applies with the same projector checks.

For completeness, express the original chart on a rational basis of $V$. Invariance lets us restrict $T$ and its primary projectors; every basis vector has joint lifts and every local seed belongs to $V$. Keep the original degree bound $H$: restricting the seed space need not lower the degree needed for the free input. The verifier may allow any bound from the new seed dimension through $3(d+1)(d+3)$, which includes $H$. By Lemma~\ref{com:minor} the unit is a $T$-invariant linear form on the seed space, nonzero by the marker test. A further rational basis change makes it the first coordinate. Both changes have polynomial bit cost.

For a fixed set of forbidden pairs $(i,j)$ the image inclusion transfers to conjugate roots by field embeddings. Within each irreducible factor of the characteristic polynomial, a root of largest modulus forbids every coefficient forbidden at any conjugate. Thus testing the inclusion at one such root suffices for the factor. For a companion matrix $M$ of the factor, the squared maximum modulus is the largest real eigenvalue of $M\otimes M$: it occurs as a conjugate product and bounds all products in modulus. Signs in~\eqref{rat:positive} still require the designated embeddings.

\paragraph{One free input for two rows.}
Take $r,s$ as in~\eqref{eq:strip} at width zero. Keep $x'=y$, $y'=4x-y$ and leave $z$ free. On $(x_n,y_n,z_n)=(r^n,r^{n+1},0)$ the guards $x+z\ge1$ and $y+z'\ge1$ both have rate $r$. Perturb $(x_n,y_n)$ by $s^n(1,s)$ and $z_n$ by $s^n w(n)$ for a polynomial $w$. To cancel the faster mode, the first row forces $w=-1$ identically. The second then has coefficient $s+s w(n+1)=0$. Replacing only the second guard by $x+z'\ge1$ instead requires $1+s w(n+1)=0$, incompatible with $w=-1$. Each row alone allows cancellation. The joint test excludes this perturbation, although $(0,0,1)$ is a constant rational execution of the modified loop.

\paragraph{A repeated factor.}
Ties also occur at nonreal roots and positive polynomial degree. Put $f(X)=X^3-2$ and impose $f(S)^2x=0$, $f(S)x\ge1$, $x\ge1$ on six delay coordinates. The integer sequence
\[
 x_n=(n+1)2^{\lfloor n/3\rfloor},\qquad
 (f(S)x)_n=6\cdot 2^{\lfloor n/3\rfloor}
\]
satisfies all rows. The three roots have equal modulus. Dividing $x_n$ by $(\sqrt[3]{2})^n$ leaves $n+1$ times a positive periodic sequence. Its positive mean gives a nonzero degree-one term at the positive root, so declaring degree zero at that rate for this $x$ would violate~\eqref{rat:cancel}.

\section{Recurrent Sets of Integer States}\label{app:recurrent}

\paragraph{Limits of integer points.}
For $E\subseteq\Z^d$ consider the limits of $\epsilon_j x_j$ with $x_j\in E$ and $\epsilon_j>0$ tending to zero. If $E$ is the integer trace of a finite union of $D$-polyhedra, these limits form a finite union of closed polyhedral cones over $D$. This assertion concerns the trace, which may span much less than the real polyhedron.

Indeed, for each constituent $F$ separate its integer points according to the exact set of tight inequalities. Fix a nonempty class, take $a$ in it and let $V$ be the real span of the differences of points of the class. This is a rational space. The limits from this class form precisely $V\cap\operatorname{rec} F$, where $\operatorname{rec} F$ denotes the recession cone. One inclusion follows by scaling the inequalities and the affine space $a+V$. Conversely, for $v$ in this cone take integers $k_j\to\infty$ and vectors $t_j\in V\cap\Z^d$ such that $t_j-k_jv\to0$. Such approximations follow by taking differences, with gaps tending to infinity, in a convergent subsequence of the multiples of $v$ modulo the full lattice $V\cap\Z^d$. All tight rows annihilate $V$. Every other row has strict slack at $a$ and does not lose slack in direction $v$. Hence $a+t_j$ lies in the class for all large $j$ and $(a+t_j)/k_j\to v$. A sequence from finitely many classes has a subsequence in one class.

In particular, if $E$ is infinite and at bounded distance from a line $\R v$, that line contains a nonzero vector in $D^d$. Normalizing an unbounded sequence gives a nonzero limit, and all limits lie on the line. In a constituent cone containing a nonzero limit, fix one nonzero coordinate to $1$ or $-1$ by scaling. Linear elimination and back-substitution over the ordered field $D$ give a point over $D$.

\begin{proof}[Proof of Theorem~\ref{thm:coefficients}]
For rational $\alpha$ take $x\ge1$, $x'=2x$. Otherwise use $b,\sigma,\lambda,T,v$ and the rational guard of Proposition~\ref{fld:detector}. Write $a$ for the last row of $T$.

With $e_d$ the last coordinate vector, use
\[
     X'=TX+e_d u,\qquad |u|\le C=(1+\|a\|_1)/2.
\]
The residual $u=X'_d-aX$ does not add a state variable. The first coordinate strictly increases. For sufficiently large rational $t_0$, consider
\[
    F=\{X:\exists t\in\R,\ t\ge t_0,\ \|X-tv\|_\infty\le1/2\}.
\]
Eliminating $t$ gives one polyhedron over $\Q(\alpha)$. The section ratios converge uniformly to $v$ as $t$ increases, so $t_0$ can be chosen effectively to enforce the guard. The trace is nonempty by rounding. Shift the first $d-1$ entries of the next state from the old window and round $t\lambda^d$ to obtain its last entry. The new window witnesses membership at $\lambda t$, and $av=\lambda^d$ gives the bound $C$. This proves recurrence. In particular the rounded values of $t_0\lambda^n$ give an infinite integer execution.

Conversely, every viable integer start lies at uniformly bounded distance from $\R v$ by~\eqref{fld:transverse}, regardless of the choices of $u$. Every recurrent set is infinite by strict increase. If it is the trace of finitely many $D$-polyhedra, the preceding limit argument gives a nonzero $w\in D^d\cap\R v$. Hence $\lambda=w_2/w_1\in D$ and $\alpha=b+\lambda/\sigma\in D$.
\end{proof}

\paragraph{When even real coefficients do not suffice.}
An irrational rotation can obstruct invariant polygons in orbit separation~\cite[Example~1]{fijalkow}. The obstruction persists even when a recurrent set can be chosen anywhere in the integer state space. Consider the deterministic loop
\[
 (x',y',t')=(3x-4y-1,\ 4x+3y-2,\ 5t),\qquad t\ge1,\quad x-1/2\le t.
\]
With $z=(x-1/2,y)^\top$ one has $z'=5Rz$, where $R$ is rotation by an angle $\theta$ with cosine $3/5$ and sine $4/5$. Since $2\cos\theta=6/5$ is not an algebraic integer, $e^{i\theta}$ is not a root of unity. The powers of $R$ are dense among planar rotations. The guard at every time is therefore equivalent to $t\ge1$ and $\|z\|_2\le t$, a quadratic description of the full viable set containing $(0,0,1)$.

Suppose a recurrent subset were the integer trace of a finite union of real polyhedra. Its cone of limits is invariant under $\operatorname{diag}(5R,5)$ in the forward direction, since the affine translation disappears on scaling. The slice at last coordinate one is a finite union of compact polytopes in the unit disk and maps into itself under $R$. Following an orbit and dividing by its last coordinate gives an accumulation point of positive radius, since no integer point has $z=0$. The largest radius on the slice is therefore positive. Strict convexity of the squared norm makes every maximizer a vertex of one of the polytopes. Its infinitely many distinct rotations would all be maximizers, a contradiction.

\paragraph{Recognizability in a positional base.}
Fix an integer $k\ge2$. Read a sign for each coordinate (positive for zero), then the base-$k$ magnitudes of all coordinates synchronously, most significant digit first, padding on the left to equal length and excluding unnecessary initial zero columns. The zero vector has one zero digit column. A set is recognizable if these words form a regular language. For an infinite such set, fix a sign pattern admitting arbitrarily long words. With the signs fixed, pump an accepting path after the first digit column to obtain digit strings $uv^nw$, with $|v|>0$ and the first column of $u$ nonzero. After division by $k^{n|v|}$ the magnitudes converge to the nonzero rational vector
\[
     k^{|w|}\left([u]_k+\frac{[v]_k}{k^{|v|}-1}\right),
\]
where brackets evaluate the digit columns coordinatewise. Restoring signs gives a nonzero rational limit direction. No such direction is parallel to $(1,r)$ in the width-two example of Section~\ref{sec:fields}. Thus no recurrent subset there is recognizable in any integer base.

\begin{theorem}
For a loop on one integer variable, a recurrent set recognizable in some integer base exists if and only if there is a recurrent set of one of the following forms, with $a\in\Z$:
\[
 \{a\},\quad\{a,a+1\},\quad [a,\infty)\cap\Z,\quad
 (-\infty,a]\cap\Z,\quad \Z .
\]
The existence question is decidable in polynomial bit time, independently of the base. The same test decides existence of a Presburger-definable recurrent set.
\end{theorem}
\begin{proof}
We test for a fixed point, a two-cycle on adjacent states, an increasing successor at every integer on some right tail, a decreasing successor at every integer on some left tail, or a successor at every integer. Each test suffices in every base and in Presburger arithmetic. If there is an integer cycle, there is one of length at most two by~\cite[Theorem~14]{carelli}. The segment between $(i,j)$ and $(j,i)$ in a two-cycle gives a diagonal integer point or an adjacent two-cycle by convexity.

Suppose there is no cycle. We first exclude any recurrent recognizable set for a relation contained in a band $p x-b y\in J$, with $y$ the successor, $b>1$, $\gcd(p,b)=1$, and $J$ an interval of $0<j<b$ consecutive integers. For a word $u_0,\ldots,u_{n-1}$ in $J$, the integer equations $px_t-bx_{t+1}=u_t$ are solvable from $x_0$ exactly when
\begin{equation}\label{rec:residue}
       p^nx_0\equiv\sum_{t=0}^{n-1} b^t p^{n-1-t}u_t\pmod{b^n}.
\end{equation}
Iteration gives necessity. Modulo $b$ this gives the first step by coprimality; substitute $px_0=bx_1+u_0$ and cancel $b$ to continue. Each word therefore gives one class, and different words give disjoint classes since $J$ contains no repeated residue modulo $b$. The band alone allows exactly $j^n$ classes; additional guards can only remove starts. Hence the possible infinite starts have upper density zero on each tail. This excludes an infinite Presburger set by semilinearity.

For a recognizable set, take an infinite execution inside it. It cannot be bounded because there is no cycle. Forward geometric summation excludes $|p|<b$; equality is impossible. Equation~\eqref{rec:reverse} with bounded digits gives $x_n=C(p/b)^n+O(1)$ with $C\ne0$. For either fixed parity the sign is eventually fixed and the fractional parts of $\log_k|x_n|$ are dense modulo one: $\log_k(|p|/b)$ is irrational by coprimality, and the error in the logarithm tends to zero. Each canonical nonzero leading word of digits therefore occurs at arbitrarily large magnitudes on that tail, by choosing an interval strictly inside its logarithmic interval. With $s$ automaton states, each such prefix admits an accepted completion of length less than $s$ by a shortest path. For each prefix length $\ell\ge1$ this gives at least $(k-1)k^{\ell-1}$ accepted magnitudes below $k^{\ell+s}$, contradicting zero density.

It remains to see why a band of this form is forced if none of the tests succeeds. A recurrent set unbounded in both directions makes the real source projection the whole line. If upper and lower affine bounds on $y$ both occur, they must all be parallel, since each lower bound lies below every upper bound on the entire line. Otherwise all integers have successors. For parallel bounds of slope $p/b$ in lowest terms, the residual interval is $[\lceil-b\beta_+\rceil,\lfloor-b\beta_-\rfloor]\cap\Z$, where $\beta_-,\beta_+$ are the tight intercepts of the lower and upper bounds. If it contains at least $b$ integers every residue is available; if fewer, the preceding argument applies. An empty interval is impossible.

Otherwise reflect if necessary so the recurrent set is bounded below. A path in it cannot repeat a state, so tends to positive infinity and has increasing steps from arbitrarily large sources. Add $y\ge x+1$ temporarily. On the right tail the active lower bound is a single affine function; so is the upper bound if present. An absent upper bound or a gap growing without bound gives the right-tail test. A shrinking gap is impossible. For parallel bounds the same residue count applies. In the thin case $b>1$, so the active lower bound cannot be the added line of slope one. Both bounds thus constrain every original edge, and not just the increasing ones. This proves necessity.

The finite tests reduce to intersection of rational intervals with $\Z$. Tail tests select extreme slopes, breaking ties by intercept; a cut beyond all pairwise crossings and all source thresholds has polynomial bit length. For a widening gap increase the cut to make the width at least one. Parallel bounds require only two roundings and a count, not enumeration of residue classes. For the full line check the source rows and, when both types of bound occur, parallelism and the same count. These rational operations take polynomial bit time.
\end{proof}

\section{PSPACE-Hardness for Bounded Transition Polyhedra}\label{app:bounded}

We reduce from truth of quantified Boolean formulas, a $\mathrm{PSPACE}$-complete problem~\cite[Theorem~4.11]{ab}. Two features of the encoding matter: the tape must fit in a fixed number of coordinates, and no choice of initial state may bypass the computation. We represent the tape relative to the head and force every infinite integer execution to reset to the same initialized state.

Fix a deterministic one-tape polynomial-space decider for this problem with a marked left end that it never crosses. Complete missing nonhalting rules by transitions to rejection. Number the controls in $Q$ from zero, with initial control $p_0$, and the tape symbols from $0$ to $b-1$, with $b\ge2$ and blank zero. For input $w$ take a known polynomial bound $s=s(|w|)\ge2$ strictly larger than the number of cells used, including the initialized tape. Put $R=b^s$ and $K=|Q|R+1$. The $s$ base-$b$ digits of $0\le X<R$, read from least to most significant, start at the head and proceed to the right in cyclic order. Let $X_w$ encode the initialized tape, including the end marker, input and padding. The initialized computation never crosses the join between the last and first cells. Since $(p,X)$ alone determines the next control and tape, a repeated pair before halting would contradict termination. Thus a clock starting at $K$ suffices.

\paragraph{Unique integer encoding.}
Besides control $p$, tape $X$ and clock $k$, use digits $\alpha,\beta$, a quotient $u$ and a selector $\theta_{ij}$ for each control $i$ and symbol $j$. At both endpoints require
\[
 \begin{gathered}
 0\le X,u\le R-1,\qquad X=bu+\alpha,\qquad 0\le\alpha,\beta\le b-1,\\
 0\le X-b^{s-1}\beta\le b^{s-1}-1,\qquad 0\le k\le K,\\
 \theta_{ij}\ge0,\qquad \sum_{i,j}\theta_{ij}=1,\qquad
 p=\sum_{i,j}i\theta_{ij},\qquad \alpha=\sum_{i,j}j\theta_{ij} .
 \end{gathered}
\]
These bounds include $0\le p\le |Q|-1$ and $0\le\theta_{ij}\le1$ even over the reals. At integer endpoints $X$ fixes $u$ and the lowest and highest digits $\alpha,\beta$ by division. Thus $(p,X,k)$ fixes every auxiliary coordinate: the unique nonzero selector is $\theta_{p,\alpha}=1$.

\paragraph{One conjunction for all steps.}
For an ordinary rule at $(i,j)$ writing $v$ and entering control $i'$, the source selector $\theta_{ij}=1$ requires $p'=i'$, $k'=k-1$ and
\[
 X'=\begin{cases}
 u+v b^{s-1} & \text{move right},\\
 b(X-\alpha+v)-(R-1)\beta & \text{move left},\\
 X-\alpha+v & \text{stay}.
 \end{cases}
\]
The right move rotates the written digit to the high end. The left move replaces the shifted contribution $R\beta$ by $\beta$; writing leaves this high digit unchanged since $s\ge2$.

Forbid rejecting selectors at the source. Each accepting selector requires the reset $(p',X',k')=(p_0,X_w,K)$. For every equation $F=0$ selected by $\theta$ impose $-M_F(1-\theta)\le F\le M_F(1-\theta)$, taking $M_F$ to be the absolute constant term plus the sum of absolute coefficients times the respective endpoint bounds. Inactive selectors thus impose no restriction. The constants $R,K,X_w,M_F$ have polynomial bit length and are computable in polynomial time. Only the fixed machine determines the numbers of rows and coordinates. The real relation is bounded, and the unique integer encoding at the target gives at most one integer successor even for tapes unrelated to $w$.

\paragraph{Why a free start cannot change the answer.}
At most $K$ ordinary steps can occur in succession. Even an integer execution starting in an accepting control must, to run forever, reset and complete the initialized computation. Rejection then stops it; acceptance resets it again and gives a cycle. Every integer cycle contains the same initialized tuple, including the auxiliary coordinates. Since the integer successor is unique when defined, there is at most one simple cycle up to cyclic shift. This proves the lower bound in Theorem~\ref{thm:bounded}.

\section{The Cone of Expanding Coefficients}\label{semi:proofs}

We prove Lemma~\ref{semi:cone}. At each modulus we retain one leading coefficient per relevant row and phase. Bounds in terms of the coefficients at phase $1$ will determine the lineality. For phases of finite order we can also test positivity by a finite Fourier sum.

Use the notation of Section~\ref{sec:semilinear}. In particular set
\[
 E(t)=\begin{pmatrix}H_I(t)\\G\end{pmatrix},\qquad Q_+(t)=P_+Q(t).
\]
On a sequence with $E(S)X=0$, the output of $Q_+(S)$ evolves by $D_+$. The union whose closure defines $\mathcal C$ consists exactly of the $\xi\in V_+$ for which a real sequence has, for all sufficiently large $n$,
\begin{equation}\label{semi:eventual}
  (E(S)X)_n=0,\qquad (H_J(S)X)_n\ge0,\qquad
                      (Q_+(S)X)_n=D_+^n\xi .
\end{equation}
Indeed, take a suffix in one direction and prepend finitely many zero blocks in the other. All spectral spaces and linear maps will be complexified when taking an individual frequency; conjugate spaces are paired to recover real data. If $V_+=0$ the lemma is immediate.

The following lemma lets us extract a principal part from limiting data without continuing a generating function beyond its disk of convergence.

\begin{lemma}\label{semi:liftlimit}
Let $A(\epsilon)$ and $b(\epsilon)$ be a matrix and a column over $\C(\epsilon)$. Suppose that for a sequence of nonzero $\epsilon_j\to0$ at which the data are defined there are solutions
\[
 A(\epsilon_j)a_j=b(\epsilon_j),\qquad a_j\longrightarrow a^*.
\]
Then $A(\epsilon)a(\epsilon)=b(\epsilon)$ has a rational-function solution regular at zero with $a(0)=a^*$.
\end{lemma}
\begin{proof}
Clear denominators, discarding finitely many terms if necessary, and take a polynomial Smith form $UAV=\Delta$ of the cleared matrix. Write $c=Ub$ for the transformed right side. The vectors $V(\epsilon_j)^{-1}a_j$ converge to $V(0)^{-1}a^*$ since $V$ is unimodular. A zero row of $\Delta$ forces the corresponding polynomial $c_i$ to vanish at infinitely many points, hence identically. For each nonzero diagonal entry $\Delta_{ii}$ the quotient $c_i/\Delta_{ii}$ converges along this sequence. Thus $c_i$ vanishes to at least the order of $\Delta_{ii}$ at zero, and the quotient extends regularly with the prescribed transformed limit. Set the free coordinates equal to their transformed limits and multiply by $V$.
\end{proof}

\paragraph{Orders at one modulus.}
Fix a modulus $r>1$ of an eigenvalue of $D_+$. Apply Lemma~\ref{real:cut} to the stack $E,-E,H_J$. Just before $r$ write $J_{>r}$ for the deleted rows of $J$ and $M$ for the others. We have a sum of faster modes, zero on $E,M$, whose outputs on $J_{>r}$ eventually dominate $r^n$ times every polynomial.

Use the endpoint orders $k_i$ of the lemma for $i\in M$ and put $P=\{i\in M:k_i\ge0\}$. By~\eqref{real:pole} and the simultaneous attainment proved there, one mode at $r$ has zero outputs on $E$ and $M\setminus P$, and outputs $r^n p_i(n)$ of degrees exactly $k_i$ with positive leading coefficients on $P$. Use zero if $P$ is empty.

For a sequence in~\eqref{semi:eventual}, replace any negative initial $M$-outputs by zero and denote the resulting generating functions by $f_i$. They converge for $|z|<1/r$ by~\eqref{real:rate} and satisfy~\eqref{real:critical} since the changes have finite support.

\paragraph{Linear data at a frequency.}
For a phase $\omega\in\C$ with $|\omega|=1$ set $\lambda=r\omega$. In the generalized eigenspace of $D_+$ at $\lambda$ (zero if absent), consider vectors $v$ for which a complex sequence $X_n=\lambda^n p(n)$ with polynomial $p$ satisfies
\begin{equation}\label{semi:mode}
 \begin{split}
 E(S)X&=0,\qquad (Q_+(S)X)_n=D_+^n v,\\
 (H_i(S)X)_n&=\lambda^n p_i(n),\qquad \deg p_i\le k_i\quad(i\in M).
 \end{split}
\end{equation}
A degree bound $-1$ means the zero polynomial. Let $E_\omega$ be the linear space of pairs $(v,u)$ so obtained, where $u_i=[n^{k_i}]p_i$ for $i\in P$. The dependence on $r$ is understood. For algebraic $\omega$ this space is computable without guessing a degree for $p$. By the Smith form argument in the proof of Theorem~\ref{fin:periodic}, the prescribed outputs lift to a mode at $\lambda$ exactly when they are annihilated by the polynomial left kernel of the matrix stacking $E,H_M,Q_+$. The output degrees are bounded, so impose the identities for a kernel basis and eliminate the unrecorded coefficients.

We now establish the necessary restrictions on these pairs for a sequence in~\eqref{semi:eventual}. For any finite conjugation-closed set of phases containing $1$, take a common subsequence $\epsilon\downarrow0$ so that all the following limits exist:
\[
   u_i(\omega)=\lim\frac{\epsilon^{k_i+1}}{k_i!}
                       f_i\left(\frac{1-\epsilon}{r\omega}\right)
                      \qquad(i\in P).
\]
The bounds follow from nonnegativity and~\eqref{real:critical}. If $v_\omega$ denotes the spectral component of $\xi$ at $r\omega$, we claim
\begin{equation}\label{semi:pairs}
       (v_\omega,u(\omega))\in E_\omega,\qquad
                     |u_i(\omega)|\le u_i(1).
\end{equation}
The inequality is immediate. If the set consists of all $m$th roots of unity, we also have
\begin{equation}\label{semi:fourier}
          \sum_{\omega^m=1}\omega^a u_i(\omega)\ge0
                                \qquad(0\le a<m).
\end{equation}
Indeed before the limit the sum selects the nonnegative series coefficients with indices congruent to $a$ modulo $m$, with a positive common weight at each selected index.

For the linear assertion in~\eqref{semi:pairs}, let the rows of $(N_E,N_M,N_Q)$ form a basis of this polynomial left kernel. Applied to the actual sequence, they give
\[
 N_M(1/z)f(z)+N_Q(1/z)(\mathrm{Id}-zD_+)^{-1}\xi=R(z),
\]
where $R$ is a Laurent polynomial: the $E$-outputs, corrections and deviations of the last output from $D_+^n\xi$ have finite support, and shifts add only initial terms. This identity holds as a meromorphic identity in $0<|z|<1/r$ by agreement near zero. In particular we can approach $1/\lambda$ along $z=(1-\epsilon)/\lambda$ even if the rational term had apparent poles of smaller modulus.

\paragraph{From radial limits to a mode.}
Substitute $z=(1-\epsilon)/\lambda$. For all $i\in M$, including $k_i=-1$, use $a_i=\epsilon^{k_i+1}f_i(z)$ as unknowns in this identity. The system has rational functions of $\epsilon$ as data. By nonnegativity and~\eqref{real:critical} the unknowns are bounded; on a further subsequence they converge, with limits $k_i!\,u_i(\omega)$ for $i\in P$. Lemma~\ref{semi:liftlimit} supplies a rational-function solution regular at zero with these same limits. It need not coincide with the original series away from the limit.

In this solution undo the powers of $\epsilon$ and put $z=1/t$, so $\epsilon=(t-\lambda)/t$. Divide the identity by $t$ and use the conversion~\eqref{real:pole} at $t=\lambda$, which works over $\C$ by the same shift identity. The Laurent polynomial $R(1/t)/t$ is regular there. The resolvent becomes $(t\mathrm{Id}-D_+)^{-1}\xi$, whose principal part gives $D_+^n v_\omega$ by the binomial formula on the primary space. In the resulting rational substitute for $f_i(1/t)/t$ the pole order is at most $k_i+1$. For $i\in P$ the term of highest allowed order comes from
\[
       k_i!\,u_i(\omega)\,t^{k_i}(t-\lambda)^{-k_i-1},
\]
so the coefficient of $n^{k_i}$ after removal of $\lambda^n$ is precisely $u_i(\omega)$. Thus the prescribed outputs satisfy all the kernel identities. Lifting as in~\eqref{semi:mode} proves~\eqref{semi:pairs} without any analytic continuation of the original $f_i$ across the circle of convergence.

\paragraph{The span.}
The complexification of $\mathcal L$ is the direct sum, over the expanding eigenvalues, of the first-coordinate projections of $E_\omega$ at their respective moduli. Necessity follows from~\eqref{semi:pairs} on the union in~\eqref{semi:eventual} and closedness of these finite-dimensional spaces. Conversely take either the real or the imaginary part of a mode in~\eqref{semi:mode}. Both signs of its $M$-outputs are eventually dominated by the same sufficiently large multiple of the positive mode at $r$ just described, with exact zeros off $P$ in $M$. Add the faster sum on $J_{>r}$ to cover all remaining rows. Both resulting sequences satisfy~\eqref{semi:eventual}; subtracting their coefficients gives twice the chosen real or imaginary component. This proves the span formula and its effectiveness.

\paragraph{Projection and lineality.}
Consider any surjective linear map $\sigma:\mathcal L\to Z$ with real algebraic entries intertwining $D_+$ with an action $D_Z$ on $Z$. Write $C_Z=\overline{\sigma\mathcal C}$. At each modulus replace the pair spaces by
\[
                  \widehat E_\omega=\{(\sigma v,u):(v,u)\in E_\omega\}.
\]
All the first components before projection belong to the complexified span just computed, and projection respects the spectral decomposition. At the identity phase let $U$ be the union of the supports of the real $u\ge0$ with $(0,u)\in\widehat E_1$. There is one such $u^0$ positive on all of $U$, by addition. Set $T=P\setminus U$ and let $E'_\omega$ retain just the projected coefficient and $u_T$. Then
\begin{equation}\label{semi:nozero}
             (0,z)\in E'_1,\quad z\ge0\quad\Longrightarrow\quad z=0.
\end{equation}
Indeed a real lift can be made nonnegative also on $U$ by adding a multiple of $u^0$. Consequently $\|z\|\le c\|v\|$ for real $(v,z)\in E'_1$ with $z\ge0$: otherwise normalize $\|z\|=1$ and pass to a limit. For algebraic frequencies the deletion and these spaces require only linear tests over algebraic numbers.

For each $y\in C_Z$ and any finite family of phases as above, the projected versions of~\eqref{semi:pairs} and, for a finite cyclic group,~\eqref{semi:fourier} are necessary with $y_\omega$ in place of $v_\omega$, $E'_\omega$ in place of $E_\omega$ and only the indices in $T$. They include conjugate symmetry. Indeed approximate $y$ by projections of coefficients from~\eqref{semi:eventual}. The retained entries at phase one are bounded in terms of the projected coefficient by~\eqref{semi:nozero}, and all the other retained entries by those at one. Pass to a converging subsequence. The unprojected coefficients need not be bounded.

We give a converse for finite sums. At a fixed $r$, suppose finitely many conjugate-symmetric pairs $(y_\omega,z(\omega))\in E'_\omega$ have
\begin{equation}\label{semi:tops}
                  \sum_\omega\omega^n z_i(\omega)\ge0
                              \qquad(i\in T,\ n\ge0).
\end{equation}
Then $\sum_\omega y_\omega\in C_Z$. Lift the pairs to the full modes~\eqref{semi:mode}, using conjugate choices and real lifts at real phases. On $T$ the leading trigonometric sums are nonnegative by~\eqref{semi:tops}, and on $U$ they are bounded. Add a sufficiently large multiple of a mode lifting $(0,u^0)$ in $\widehat E_1$ to make the top sums nonnegative everywhere on $P$. This costs zero in the projected coefficient. Now add an arbitrarily small positive multiple of the simultaneous positive mode at $r$. The top sums on $P$ become uniformly positive, so all lower powers of $n$ are dominated eventually. On $M\setminus P$ the outputs vanish. An arbitrarily small positive multiple of the faster sum covers $J_{>r}$ eventually. All $E$-outputs are zero. Taking the two small multiples to zero in the projected coefficients of~\eqref{semi:eventual} proves the assertion. Contributions at different moduli may be added in the closed convex cone $C_Z$.

It follows that the lineality of $C_Z$ is given by the finite linear tests
\begin{equation}\label{semi:lin}
              (y_\omega,0)\in E'_\omega
               \qquad\text{at every eigenvalue }r\omega\text{ of }D_Z.
\end{equation}
Indeed for $y,-y\in C_Z$ use the necessary tests at the eigenphases and the identity. Adding the two pairs at phase one and using~\eqref{semi:nozero} forces both nonnegative retained parts to vanish there. The bounds in~\eqref{semi:pairs} force them to vanish at every tested phase. Conversely both signs in~\eqref{semi:lin} satisfy~\eqref{semi:tops} with zero sums. This computes the lineality without quantifying over infinitely many frequencies.

Moreover for every complex generalized eigenvector $y$ at $\lambda=r\omega$, the vector $(D_Z-\lambda\mathrm{Id})y$ belongs to the complexified lineality. By the span formula and spectral projection, $y=\sigma v$ for some $(v,u)\in E_\omega$. Apply $S-\lambda$ to its mode. This replaces $v$ by $(D_+-\lambda\mathrm{Id})v$ and makes every recorded leading coefficient zero by polynomial differencing. Use~\eqref{semi:lin}, taking conjugate pairs for the real and imaginary parts. Thus the induced action modulo lineality is semisimple.

\paragraph{The pointed quotient and its phases.}
Take $\sigma=\pi$ to compute $\mathcal N$ and then compose $\pi$ with the quotient by $\mathcal N$, recomputing the deleted indices. The new cone is the quotient of $\mathcal C_0$ by $\mathcal N$, closed by taking a complementary section. It is pointed and spans its space.

Each modulus $r$ in the quotient spectrum must itself be an eigenvalue. Otherwise $y_1=0$ at that modulus for every point of the cone. By~\eqref{semi:nozero} the retained entries at phase one vanish, hence so do those at all eigenphases of modulus $r$ by~\eqref{semi:pairs}. By~\eqref{semi:lin} the sum of the spectral components at this modulus belongs to the lineality and is therefore zero. This contradicts spanning.

If all remaining phases have finite order, choose a common multiple $m$ of their orders. At each modulus use all $m$th roots of unity, setting the coefficient at absent eigenvalues to zero. The projected linear pair conditions with conjugate symmetry and~\eqref{semi:fourier} on the retained indices are necessary. They suffice by~\eqref{semi:tops}, since the sums are periodic and all components of the prescribed coefficient have been included. These are finite real linear systems with algebraic entries. Project them to the coefficient and pull the resulting polyhedral cone back through the lineality quotient.

Conversely, if the pointed spanning cone is polyhedral, its automorphism permutes finitely many extreme rays. A power fixes them all and acts by positive scalars on a spanning set, so every eigenphase has finite order. For a nontrivial phase $\omega=\lambda/|\lambda|$, both $\lambda$ and $|\lambda|$ are roots of the characteristic polynomial of the rational matrix $D$, of degree at most $\kappa$. They are distinct. After adjoining $\lambda$ the second is a root of the quotient by $X-\lambda$, so $[\Q(\lambda,|\lambda|):\Q]\le\kappa(\kappa-1)$. If $\omega$ has order $j$, the cyclotomic degree formula gives $\varphi(j)\le\kappa(\kappa-1)$. Thus $\omega^{m_\kappa}=1$ for every phase, with $m_\kappa$ as in Lemma~\ref{semi:cone}. This is an effective finite bound since $\varphi(j)^2\ge j/2$ by the prime power formula. Finally a power of the automorphism fixes each facet and hence its normal ray under pullback. On the pointed quotient $D_Z^{m_\kappa}$ is semisimple with positive eigenvalues greater than one. A form that is an eigenvector for some positive power of this action is already an eigenvector for the action itself, since distinct positive eigenvalues remain distinct. Applying this to the facet forms and pulling back gives $bD_0^{m_\kappa}=s b$ with $s>1$. This completes the proof of Lemma~\ref{semi:cone}.

\section*{Disclosure of AI assistance}
Generative AI helped us develop the mathematical arguments, identify and close gaps in the proofs, check references, and edit the manuscript.

\small
\bibliographystyle{plain}
\bibliography{references}
\end{document}